\documentclass[twocolumn,apj,numberedappendix,twocolappendix]{openjournal}

\usepackage{xcolor}
\usepackage{textgreek}
\usepackage{enumitem}
\usepackage[utf8]{inputenc}
\usepackage[english]{babel}

\usepackage{hyperref}
\hypersetup{
    unicode, 
    colorlinks=true,
    linkcolor=linkcolor,
    citecolor=linkcolor,
    filecolor=linkcolor,
    urlcolor=linkcolor,
}
\usepackage{color}
\definecolor{linkcolor}{rgb}{0.0,0.3,0.5}
\usepackage{tensind}
\tensordelimiter{?}
\DeclareGraphicsExtensions{.bmp,.png,.jpg,.pdf}
\usepackage{verbatim}
\usepackage[normalem]{ulem}
\usepackage{orcidlink}
\usepackage{soul}
\usepackage{multirow}

\graphicspath{{Figures/}{./}}
\newcommand{\sevn}{\textsc{sevn}\xspace}
\newcommand{\mesa}{\textsc{mesa}\xspace}
\newcommand{\msun}{\ensuremath{\mathrm{M}_{\odot}}\xspace}
\newcommand{\kms}{\ensuremath{\mathrm{km\,s^{-1}}}\xspace}

\providecommand{\aap}{A\&A}

\providecommand{\apjl}{ApJL}
\providecommand{\apjs}{ApJS}

\usepackage{newtxtext,newtxmath}

\usepackage{booktabs}

\usepackage[T1]{fontenc}

\usepackage{graphicx}	
\usepackage{amsmath, amssymb, graphicx, color}

\usepackage{xspace}

\definecolor{revgreen}{rgb}{0.0,0.55,0.0}

\defcitealias{Lopez2026}{BeXRBs Paper}
\defcitealias{Sana2012}{S12}
\defcitealias{Sana13}{S13}
\defcitealias{Moe_DiStefano2017}{MDS17}

\shorttitle{Circular orbits despite strong kicks}
\shortauthors{L\'opez Oller et al.}

\hypersetup{pdftitle={Circular orbits despite strong kicks: tidal and mass-transfer evolution of OB-star--black-hole binaries},pdfauthor={Victor Lopez Oller et al.}}

\begin{document}

\title{Circular orbits despite strong kicks: tidal and mass-transfer evolution of OB-star--black-hole binaries}

\author{V\'ictor L\'opez Oller\orcidlink{0009-0009-8472-6872}\textsuperscript{*}}
\affiliation{Instituto de F\'isica Te\'orica (IFT) UAM-CSIC, C/ Nicol\'as Cabrera 13-15, Campus de Cantoblanco UAM, 28049 Madrid, Spain}
\affiliation{Universit\"at Heidelberg, Zentrum f\"ur Astronomie (ZAH), Institut f\"ur Theoretische Astrophysik, Albert-Ueberle-Str. 2, 69120 Heidelberg, Germany}
\author{Boyuan Liu\orcidlink{0000-0002-4966-7450}}
\affiliation{Universit\"at Heidelberg, Zentrum f\"ur Astronomie (ZAH), Institut f\"ur Theoretische Astrophysik, Albert-Ueberle-Str. 2, 69120 Heidelberg, Germany}
\author{Michela Mapelli\orcidlink{0000-0001-8799-2548}}
\affiliation{Universit\"at Heidelberg, Zentrum f\"ur Astronomie (ZAH), Institut f\"ur Theoretische Astrophysik, Albert-Ueberle-Str. 2, 69120 Heidelberg, Germany}
\affiliation{Physics and Astronomy Department Galileo Galilei, University of Padova, Vicolo dell'Osservatorio 3, I-35122 Padova, Italy}
\affiliation{Gran Sasso Science Institute (GSSI), Viale Francesco Crispi 7, 67100 L'Aquila, Italy}
\affiliation{Universit\"at Heidelberg, Interdisziplin\"ares Zentrum f\"ur Wissenschaftliches Rechnen, Heidelberg, Germany}
\affiliation{INFN, Sezione di Padova, Via Marzolo 8, I-35131 Padova, Italy}
\author{Johanna M\"uller-Horn\orcidlink{0000-0001-9590-3170}}
\affiliation{Max-Planck-Institut f\"ur Astronomie, K\"onigstuhl 17, 69117 Heidelberg, Germany}
\affiliation{Fakult\"at f\"ur Physik und Astronomie, Universit\"at Heidelberg, Im Neuenheimer Feld 226, 69120 Heidelberg, Germany}
\author{Giuliano Iorio\orcidlink{0000-0003-0293-503X}}
\affiliation{Institut de Ciències del Cosmos (ICCUB), Universitat de Barcelona (UB), c. Martí i Franquès 1, 08028 Barcelona, Spain}
\altaffiltext{*}{Corresponding author: \href{mailto:victor.lopez.physics@gmail.com}{victor.lopez.physics@gmail.com}}

\begin{abstract}
Binaries composed of an O- or B-type star and a stellar-mass black hole (OB+BH binaries) record how mass and angular momentum were redistributed before black hole (BH) formation and are possible progenitors of binary compact object systems. 
We use rapid binary population synthesis to model OB+BH populations in the Milky Way and the Magellanic Clouds, exploring the parameter space of initial orbital properties, mass-transfer efficiency, angular-momentum loss, angular-momentum feedback from a critically rotating accretor, common-envelope ejection efficiency, and black-hole natal kicks. We compare our populations with the three confirmed and two best candidate OB+BHs in the Milky Way and in the Large Magellanic Cloud, by calculating a joint likelihood based on orbital periods, component masses, and orbital eccentricities. 
We find a strong preference for stable, moderately non-conservative mass transfer ($f_{\rm MT}\approx0.6$), without a contribution from common-envelope survivors. Low natal kicks, modulated by fallback, are disfavored because they cannot reproduce the two eccentric BH candidates. They also produce too many OB+BHs compared to observations. 
Strong natal kicks, drawn from the same distribution as Galactic young pulsars, 
produce two subpopulations of observable OB+BHs: (i) a population of circular systems with an orbital period of a few days; (ii) a population of eccentric systems with periods of several tens of days. The tight circular systems are the result of efficient tidal forces and further mass-transfer episodes after BH formation. Nearly circular orbits therefore do not require low natal kicks in general. Nevertheless, the rotation and kinematics of VFTS~243 and Cygnus~X-1 independently favor small kicks for these two BHs, suggesting that a broad or mixed natal-kick distribution may reproduce both the properties and the number of observed OB+BHs. 
Different models of angular-momentum loss and angular-momentum feedback reproduce the observations comparably well, which constrain the net orbital response rather than either mechanism separately. 
\end{abstract}


\maketitle

\section{Introduction}
\label{sec:introduction}

Most massive stars interact with a companion before they die. More than $70\%$ of Galactic O-type stars are expected to exchange mass, and $20$--$30\%$ to merge with their companion \citep{Sana2012,deMink2013}. The exchange and loss of mass and angular momentum modify core growth, rotation, and orbital separation, and therefore set the conditions under which neutron stars (NSs) and black holes (BHs) form \citep{Postnov2014,Schneider2021,Marchant2024}. Uncertainties in these processes propagate into predictions for the masses, spins, and merger rates of binary BHs \citep{Mapelli2021,Mandel2022,Bavera2021,Santoliquido2021}, whose observed population continues to grow \citep{Abac2025}. Because a gravitational-wave merger reflects the combined effect of several interaction episodes, constraining the individual episodes requires systems observed at intermediate evolutionary stages \citep{Kruckow2018,Marchant2024}.

Binaries containing a BH and an O- or B-type star, hereafter OB+BH binaries, occupy such a stage. They are observed after the initially more massive star has 
collapsed, but before the companion has left the main sequence \citep{Langer2020,Marchant2024}. Their measurable properties therefore probe successive steps of the preceding evolution. The mass of the OB star depends on whether the system underwent mass transfer and how much transferred material is retained, which also sets its remaining lifetime \citep{Wellstein2001,Petrovic2005a}. The orbital period reflects the angular momentum carried away by matter leaving the system and exchanged with the stellar spins \citep{Soberman1997,Vinciguerra2020}. The BH mass and the eccentricity carry the imprint of the mass lost at collapse and of the natal kick \citep{Hills1983,Kalogera1996,Tauris1998}. Accretion also spins up the OB star, linking its rotation to the mass-transfer history \citep{Packet1981,deMink2013}.

Each of these signatures depends on poorly constrained physics. Inferred mass-transfer efficiencies range from strongly non-conservative to nearly conservative and differ between populations and calibration methods \citep{Petrovic2005a,deMink2007,Vinciguerra2020,Lechien2025,Schurmann2025}. Matter that is not accreted can leave from the vicinity of either star or through a circumbinary outflow, removing very different amounts of orbital angular momentum per unit mass \citep{Soberman1997,Scherbak2025}. A main-sequence accretor reaches critical rotation after accreting a small fraction of its mass, so continued accretion requires a sink for surplus spin angular momentum, which may leave the system or be returned to the orbit \citep{Packet1981,Popham1991,Paczynski1991}. Together, these processes decide whether the orbit contracts or widens during the first interaction. If mass transfer instead becomes unstable, the binary enters a common envelope (CE), from which a survivor might emerge at a much smaller separation \citep{Paczynski1976,Ivanova2013}.

BH formation adds a further source of uncertainty. Instantaneous mass loss reduces the binding energy of the orbit, while a natal kick changes the relative velocity of the components; together they can disrupt the binary or leave it on an eccentric orbit \citep{Blaauw1961,Hills1983,Brandt1995,Kalogera1996}. Whether a given kick disrupts the system depends on its magnitude and direction relative to the pre-collapse orbital velocity, and therefore on how compact the first interaction left the orbit. The kicks received by stellar-mass BHs remain uncertain. Fallback may reduce them, whereas asymmetric mass ejection, rotation, or neutrino emission can impart substantial velocities, and the kinematics of BH X-ray binaries suggest that some BHs receive strong kicks and others almost none \citep{Atri2019,MandelMuller2020,Nagarajan2025,Vigna2025,Li2026b,Mapelli2026}. Peculiar velocities of compact-object binaries, reconstructed from \textit{Gaia} and radio astrometry, anticorrelate with the binary mass \citep{Zhao2023} and differ between Be and supergiant X-ray binaries \citep{Nuchvanichakul2025}; modeling them system by system, \citet{DashwoodBrown2026} find that BHs and NSs in binaries share similar natal-kick distributions.

The orbit observed today is not necessarily the same as the orbit at collapse. As the OB star evolves and expands on the main sequence, tides exchange angular momentum between its rotation and the orbit and damp the eccentricity, with an efficiency that rises steeply with the ratio of stellar radius to orbital separation \citep{Zahn1975,Zahn1977,Hut1981}. The OB star may also fill its Roche lobe and begin a second episode of mass transfer, now onto the BH, which further changes the masses and orbit \citep{Hurley2002,Langer2020,Romero2023}. The present eccentricity therefore combines the perturbation at collapse with the subsequent tidal and mass-transfer history. These later stages also decide the fate of the system: if the binary remains bound and the OB star also forms a BH, it can become a binary BH that may further merge 
\citep{Kruckow2018,Bavera2021,vandenHeuvel2017,Marchant2021,Mapelli2021}, although population-synthesis models of wind-fed high-mass X-ray binaries in Milky Way-like galaxies find that only about $0.2$--$3\%$ of those with a BH merge within a Hubble time, with CE evolution and natal kicks largely deciding the outcome \citep{VivancoCadiz2026}.

The observed sample of OB+BH binaries is small and assembled through different 
observational methods. A system is X-ray bright only when the OB star supplies enough matter, with enough angular momentum, to form a luminous accretion flow, which depends on the wind properties and on how closely the star fills its Roche lobe \citep{ElMellah2019,Hirai2021,Romero2023}. Long-studied bright systems such as Cygnus~X-1 and LMC~X-1 therefore represent only part of the population \citep{Orosz2009,Ramachandran2025,Fornasini2023}. Most OB+BH binaries are instead expected to be X-ray quiet \citep{Langer2020}. They can be identified, either spectroscopically \citep{Shenar2022b,Mahy2022} or astrometrically \citep{Janssens2022}, from the orbital motion of the OB star and the absence of light from a companion that would be detectable if it were a non-degenerate star of the inferred mass. \textit{Gaia} DR4 has recently increased the number of known dormant BHs in binaries by about an order of magnitude \citep{GaiaMazeh2026} and has provided the first catalogue of astrometric OB+BH candidates \citep{janssens2026candidatesobbh}, which still require confirmation. 
Several earlier claims of such systems were later explained by stripped-star companions \citep{Bodensteiner2020,ElBadry2021}, and VFTS~243 remains the clearest short-period X-ray-quiet example \citep{Shenar2022}. Combining X-ray-bright and X-ray-quiet systems samples a broader range of evolutionary configurations, provided that their different selection is taken into account.

Population models have shown what OB+BH binaries can reveal. \citet{Langer2020} constructed a fiducial population for the Large Magellanic Cloud (LMC) from a large grid of detailed binary-evolution calculations with \mesa \citep{Paxton2011,Paxton2013,Paxton2015}. Their calculations followed many initial binaries under one adopted set of interaction and BH-formation assumptions and predicted that about $3\%$ of late O and early B stars in binaries have a BH companion. This study provides a physically detailed reference population rather than a comparison of alternative interaction prescriptions. Following this work and using multi-epoch spectroscopy from the SDSS-V Milky Way Mapper, \citet{MullerHorn2026} recently placed an empirical upper limit on the corresponding fraction in the Galaxy: at most about $3\%$ of OB stars of at least $10\,\msun$ have a BH companion with $P_{\rm orb}\lesssim3$~yr, at $95\%$ credibility. This limit approaches, but does not yet exclude, the expectation of about $2.5\%$ that they derived from the models of \citet{Langer2020} for the masses of their sample. Their detection probabilities assume the period distribution of those models, circular orbits, and no natal kicks, so the empirical limit itself depends on the predicted orbital properties (see Section~\ref{subsec:caveats}). Using rapid population synthesis, \citet{Schurmann2025} found that no single constant mass-transfer efficiency reproduces all evolved massive-binary populations of the Small Magellanic Cloud (SMC), and that their predicted OB+BH abundance depends on the BH kicks; the companion detailed binary-evolution models of \citet{Xu2025} predict about $200$ OB+BH binaries in the SMC, most of them with orbital periods above $20$~d. With several systems characterized in more than one galaxy, it becomes possible to ask which combinations of uncertain prescriptions reproduce the measured systems simultaneously, including the correlations between their properties, and which combinations remain degenerate.

Comparing environments strengthens this test. Metallicity-dependent winds change the mass lost before and after interaction, the BH masses, and the separation before collapse, so one set of interaction prescriptions can produce different observable populations in the Milky Way (MW) and the Magellanic Clouds \citep{Vink2001,Heger2003,Sander2020}. 
Within the LMC, 30~Doradus is a major star-forming subregion that hosts a rich massive-star population and contributes a significant fraction of the galaxy's present star formation \citep{Harris2009,Doran2013}. Its O stars have been monitored spectroscopically by the VLT-FLAMES Tarantula Survey and its follow-up programs \citep{Evans2011,Sana13,Almeida2017,Shenar2022b}, which makes it the region where the number of detected OB+BH binaries can best be compared with a model prediction.

Here we study populations of OB+BH systems by using \sevn \citep[\emph{Stellar EVolution for N-body};][]{Spera2017,Spera2019,Mapelli2020,Iorio2023}, a rapid population-synthesis code that interpolates precomputed stellar-evolution tracks and couples them to semi-analytic prescriptions for binary interaction. Because a binary is evolved in well under a second of computing time, complete populations can be recomputed under alternative assumptions. We exploit this to vary the mass-transfer efficiency, angular-momentum loss and feedback, CE ejection, and BH natal kicks, for three sets of initial binary distributions and four environments. We ask whether any combination within the explored prescriptions reproduces the available OB+BH observations across environments and metallicities, comparing the joint distributions of orbital period, component masses, and eccentricity. We then follow the evolutionary histories behind the preferred populations to identify the stage that sets each observable, and compare the resulting constraints with those from Be X-ray binaries (BeXRBs), which probe the first interaction at lower progenitor masses \citep[hereafter \citetalias{Lopez2026}]{Lopez2026}.

This paper is structured as follows. Section~\ref{sec:methods} describes the population synthesis, population weighting, observed sample, selection effects, and statistical comparison. Section~\ref{sec:results} presents the main results: the model ranking, the preferred populations, and the natal kicks of their BHs. Section~\ref{sec:discussion} interprets these results along the evolutionary sequence from the initial binary to the observed system, compares them with earlier predictions and with BeXRBs, and summarizes the main limitations. Section~\ref{sec:conclusions} presents our conclusions.

\section{Methods}
\label{sec:methods}

\subsection{Population synthesis}
\label{subsec:population-synthesis}

We evolve the synthetic binaries with \sevn \citep{Spera2017,Spera2019,Mapelli2020,Iorio2023}. Stellar properties are interpolated from precomputed evolutionary tracks, while semi-analytic prescriptions for 
tides, mass transfer, CE evolution, and compact-object formation update the stars and the orbit \citep{Hurley2002}. When accretion or stripping changes the mass or evolutionary state of a star, the code moves it to an appropriate track, so that mass gainers and stripped stars continue to evolve with a consistent structure \citep{Iorio2023}. We adopt \textsc{PARSEC}-based tracks for hydrogen-rich and pure-helium stars \citep{Bressan2012,Costa2025}.

Each binary star is followed through the first mass-transfer episode, BH formation, and the subsequent evolution of the OB companion, including tides and renewed Roche-lobe overflow (RLOF). Following the post-collapse evolution is essential because the measured period and eccentricity can differ substantially from those established at collapse. Table~\ref{tab:model-grid} summarizes the explored prescriptions, which we introduce below. We vary them jointly rather than one at a time around a reference model, so that compensating effects and degeneracies can be identified. The grid contains $84$ distinct physical combinations for each initial population, or $252$ in total, each evaluated at every metallicity considered.


\begin{deluxetable*}{ll}
\tablewidth{0pt}
\tablecaption{Summary of physical prescriptions explored in the OB+BH model grid. $f_{\rm MT}=1$ corresponds to conservative mass transfer, for which the angular-momentum loss geometry is irrelevant (see Section~\ref{subsubsec:mass-transfer}).\label{tab:model-grid}}
\tablehead{\colhead{Parameter} & \colhead{Adopted values or prescriptions}}
\startdata
Initial binary distributions & \citet[\citetalias{Sana2012}]{Sana2012}; \citet[\citetalias{Sana13}]{Sana13}; \citet[\citetalias{Moe_DiStefano2017}]{Moe_DiStefano2017} \\
Mass-transfer efficiency, $f_{\rm MT}$ & $0.2$, $0.6$, $1.0$ \\
Angular-momentum loss with non-accreted matter & Jeans mode; isotropic re-emission (ISO); circumbinary ring (CIRC) \\
Angular-momentum feedback from a critically rotating accretor & Recycling to the orbit (RAM); elimination from the system (EAM) \\
CE ejection efficiency, $\alpha_{\rm CE}$ & $10^{-20}$, $1$, $5$ \\
BH natal kicks & Lognormal \citep[DM25;][]{Disberg2025}; \\
 & the same distribution reduced by fallback (DM25fb)
\enddata
\end{deluxetable*}

\subsubsection{Initial binary populations}
\label{subsubsec:initial-conditions}

The initial binary distributions determine which binaries interact, at which evolutionary stage, and how tightly bound they are when the primary collapses. We adopt three alternatives: the distributions inferred for Galactic O-star binaries by \citet{Sana2012} (hereafter \citetalias{Sana2012}), those inferred for O-star binaries in 30~Doradus by \citet{Sana13} (hereafter \citetalias{Sana13}), and the correlated distributions compiled by \citet{Moe_DiStefano2017} (hereafter \citetalias{Moe_DiStefano2017}). \citetalias{Sana2012} and \citetalias{Sana13} describe the orbital period, mass ratio, and eccentricity with independent power laws fitted to spectroscopic samples; compared with \citetalias{Sana2012}, \citetalias{Sana13} have a smaller close-binary fraction and favor less massive companions. \citetalias{Moe_DiStefano2017} instead allow these distributions to vary with primary mass and orbital period. Repeating the analysis for the three sets tests whether a preference for an interaction prescription depends on the assumed birth population.

For each physical configuration we evolve $10^6$ binaries. Primary masses, $M_{1,\rm ini}$, are drawn from the \citet{Kroupa2001} initial mass function between $5$ and $100\,\msun$, and only secondaries with $M_{2,\rm ini}\geq2\,\msun$ are retained. Throughout, we define the initial mass ratio as $q_{\rm ini}\equiv M_{1,\rm ini}/M_{2,\rm ini}\geq1$. For \citetalias{Sana2012} and \citetalias{Sana13} we sample $0.15\leq\log_{10}(P_{\rm orb,ini}/{\rm d})\leq3.5$, the range of the original fits, whereas \citetalias{Moe_DiStefano2017} retains its correlated period and mass-ratio prescription. 
Extending the \citetalias{Sana2012} and \citetalias{Sana13} period range to $\log_{10}(P_{\rm orb,ini}/{\rm d})=5.5$, as in the \citetalias{Lopez2026}, makes no appreciable difference to the observable population under the preferred kick prescription: the additional wide binaries are either disrupted at BH formation or merge after unstable RLOF. 
Initial stellar spins follow the mass-dependent prescription of \citet{Hurley2000}, which is based on main-sequence observations compiled by \citet{Lang1992}.

\subsubsection{The first mass-transfer episode}
\label{subsubsec:mass-transfer}

The first RLOF episode, from the initially more massive primary to the secondary, sets both the mass of the future OB star and the orbit in which the primary collapses. We describe it with three ingredients, which affect different observables.

The mass-transfer efficiency, $f_{\rm MT}$, is the fraction of the mass lost by the donor during stable RLOF that is retained by the accretor. We adopt $f_{\rm MT}=0.2$, $0.6$, and $1.0$, spanning strongly non-conservative, moderately non-conservative, and conservative transfer. A higher efficiency produces a more massive OB companion, which affects both the companion masses and the duration of the observable phase. It also changes the orbital response. In conservative transfer, the orbit shrinks until the mass ratio reverses and widens thereafter; in non-conservative transfer, the outcome also depends on the angular momentum carried away by the expelled matter \citep{Soberman1997,Petrovic2005a,Vinciguerra2020}. The efficiency therefore links the companion masses to the orbital periods of the observed systems. 

The angular momentum removed with non-accreted matter is described by three limiting geometries \citep{Soberman1997,Vinciguerra2020,Tauris2023}. In Jeans-mode loss, matter leaves with the specific orbital angular momentum of the donor. In isotropic re-emission (ISO), matter first reaches the vicinity of the accretor and leaves with the specific orbital angular momentum of the accretor. In circumbinary-ring loss (CIRC), matter is deposited in a ring at twice the binary separation \citep{Artymowicz1994}. The specific orbital angular momentum of a star scales with the square of its distance from the center of mass, so the ratio between the accretor and donor values equals $q_{\rm d}^2$, where $q_{\rm d}\equiv M_{\rm d}/M_{\rm a}$ is the donor-to-accretor mass ratio. Before mass-ratio reversal ($q_{\rm d}>1$), isotropic re-emission therefore removes more angular momentum per unit mass than Jeans-mode loss. A Keplerian ring at $2\,a$ carries $\sqrt{2}\,a^2\Omega$ per unit mass, where $a$ is the separation and $\Omega$ the orbital angular frequency. This exceeds the specific orbital angular momentum of either star, so circumbinary loss produces the strongest shrinking for a given expelled mass. At $f_{\rm MT}=1$ no mass is expelled, so the three geometries are equivalent.

Mass transfer also deposits spin angular momentum on the accretor. In our treatment, accreted matter carries the specific angular momentum of a Keplerian flow at the stellar surface, so a main-sequence accretor reaches critical rotation after accreting only a small fraction of its mass \citep{Packet1981,deMink2013}. We do not limit accretion beyond the imposed $f_{\rm MT}$ when this occurs. Instead, we assume that viscous stresses transport the surplus angular momentum from the star back into the surrounding disk \citep{Paczynski1991,Popham1991}, and consider two limits for its subsequent fate. In the limit of recycling of angular momentum (RAM), tidal coupling between the outer disk or transfer stream and the binary returns the surplus to the orbit, exerting a positive torque that offsets part of the contraction \citep{Papaloizou1977,Liu2023}. In the limit of elimination of angular momentum (EAM), the surplus leaves the system without exchanging angular momentum with the orbit. The two limits bracket efficient and inefficient feedback of the surplus angular momentum.

\subsubsection{Interaction stability and CE evolution}
\label{subsubsec:stability-tides}

The stability of mass transfer determines which progenitors can supply mass to the future OB star through stable RLOF and which instead enter a CE phase. 
We decide whether mass transfer is unstable based on critical donor-to-accretor mass ratios ($q_{\rm d}$). We use the same formalism as \citet{Hurley2002} with one exception: mass transfer from main-sequence and Hertzsprung-gap donors is assumed to be always stable (as in the QCRS model by \citealt{Iorio2023}, their Table 3). 
Mass transfer is also unstable when both stars fill their Roche lobes or when the periastron distance of the two stars is smaller than the sum of their radii. 

Binaries entering a CE phase are treated with the energy formalism, in which a fraction $\alpha_{\rm CE}$ of the orbital energy released during the inspiral is used to unbind the envelope \citep{Webbink1984,Ivanova2013}. We adopt CE ejection efficiency parameters $\alpha_{\rm CE}=1$ and $5$, 
the larger value mimicking additional energy sources, and an effectively vanishing $\alpha_{\rm CE}=10^{-20}$, with which every CE phase triggers a stellar merger. The finite values open an additional route to compact OB+BH systems: the survivor emerges at a much smaller separation, but its companion has gained little mass during the brief CE phase. The vanishing efficiency tests whether the observed systems can be produced entirely through stable transfer. With the RLOF stability criterion fixed, varying $\alpha_{\rm CE}$ therefore measures the contribution of CE survivors rather than the location of the stability boundary.

\subsubsection{BH formation and natal kicks}
\label{subsubsec:kicks}

Compact-remnant masses and fallback fractions follow the rapid supernova prescription of \citet{Fryer2012}. We use this as a toy model in the absence of robust predictions for them (see, e.g., \citealt{Janka2013,Ertl2020,Burrows2021,Maltsev2025} for a detailed discussion of the problem). 
We randomly sample natal kick magnitudes following the analysis by \citet{Disberg2025}. Specifically, \citet{Disberg2025} fit the proper motions of young Galactic pulsars with a lognormal distribution with parameters $\mu_{\ln}=5.60$ and $\sigma_{\ln}=0.68$, for which the mode and median are approximately $170$ and $270\,\kms$. Kick directions are assumed to be isotropic.

We compare two models for the kick magnitude distribution (hereafter, DM25 and DM25fb). In the DM25 model, BH natal kicks are drawn from the lognormal distribution by \citet{Disberg2025}. In the DM25fb model, BH natal kicks are drawn from the same distribution but then reduced by a factor $(1-f_{\rm fb})$, where $f_{\rm fb}$ is the fallback fraction, to account for fallback material. 
Fallback-reduced kicks therefore disrupt fewer binaries and leave smaller post-collapse eccentricities. The two models bracket strong and weak BH kicks and test both the abundance of surviving binaries and the range of eccentricities available for subsequent tidal evolution.

\subsubsection{Evolution after BH formation}
\label{subsubsec:post-collapse}

After the collapse of the primary star, the companion continues to evolve on the main sequence. Tides follow the formalism of \citet{Hut1981}, with structure-dependent dissipation as implemented by \citet{Hurley2002} and \citet{Iorio2023}, and act continuously before and after BH formation. For stars with radiative envelopes, the dynamical tide damps the eccentricity on a timescale proportional to $(a/R)^{21/2}$, where $R$ is the stellar radius \citep{Zahn1975,Zahn1977}. An eccentric orbit can therefore persist while the OB star is compact relative to its orbit, and then circularizes rapidly as the star expands. If the angular momentum exchanged with the stellar spin is small, circularization conserves $a\,(1-e^2)$ and reduces the period to $P_{\rm orb}(1-e^2)^{3/2}$; an orbit with $e=0.7$, for example, circularizes at about one third of its initial period. Expansion can also lead to a second RLOF episode, from the OB star onto the BH, which is followed in the simulations. Both processes can change the period and eccentricity between collapse and observation. The efficiency of tides in massive main-sequence stars is uncertain; we discuss its effect on our results in Section~\ref{subsec:caveats}.

\subsection{Environments and population weights}
\label{subsec:weights}

We compare our models against observations in environments with different metallicity, specifically the Milky Way (MW, $Z=0.015$), the Large Magellanic Cloud (LMC) and the region of 30~Doradus inside it ($Z=0.008$), and predict the Small Magellanic Cloud (SMC, $Z=0.0035$) population, as summarized in Table~\ref{tab:environments}. Metallicity affects both wind mass loss and stellar structure, and therefore the stripping of the primary, the BH mass, and the separation before collapse \citep{Vink2001,Heger2003,Giacobbo2018}. All environments are evolved with the same interaction prescriptions (Table~\ref{tab:model-grid}); only the metallicity and the star-formation history change between them. The metallicity-dependent ingredients are themselves uncertain, and in a single environment an error in them could be compensated by the interaction parameters. For example, if wind mass loss were overestimated at one metallicity, the resulting orbital widening could be offset by a stronger angular-momentum sink during mass transfer, and the model would still reproduce the observed orbital periods. Because such an error changes with metallicity while the interaction prescriptions do not, the same compensation is unlikely to work in both galaxies. A model that reproduces the MW and LMC systems simultaneously is therefore less likely to owe its agreement to a metallicity-specific deficiency, although this test cannot reveal errors that affect both metallicities in the same way.

Metallicity enters our treatment of binary interaction only through the stellar tracks, which set the radius, envelope structure, and evolutionary stage of each star when RLOF begins. The response of the donor and of the orbit to mass transfer, described by the parameters of Table~\ref{tab:model-grid} and by the stability criterion, is the same at all metallicities, although detailed binary models indicate that it depends on metallicity. Massive stars expand later at lower metallicity: already at about one fifth of solar metallicity, close to the SMC value, they remain relatively compact during the Hertzsprung gap and expand mostly during core-helium burning \citep{Klencki2020}. At LMC and SMC metallicities, most post-main-sequence models with donors of at least $17\,\msun$ then transfer mass on the nuclear timescale or detach with a partially stripped donor, instead of losing almost the entire envelope on the thermal timescale, with consequences for both the accreted mass and the pre-collapse structure of the donor \citep{Klencki2022}. The critical mass ratios for dynamically unstable transfer also differ between metal-poor and solar-metallicity donors at the same evolutionary stage \citep{Ge2024}, and the envelope binding energies that determine the outcome of CE evolution depend strongly, if indirectly, on metallicity through the expansion of the donor \citep{Klencki2021}. Empirically, massive binaries that transfer mass while both stars are on the main sequence suggest less efficient transfer in the SMC than in the LMC and the MW, unless this difference reflects observational selection effects \citep{Sen2026}. Holding the interaction prescriptions fixed is therefore an assumption of our cross-environment test: a model that fails in one galaxy may indicate a metallicity dependence of the interaction rather than an inadequate prescription, and the preferred parameters should be read as effective values over the metallicities of the MW and the LMC. Our SMC predictions, at the lowest metallicity considered, are the most sensitive to this assumption.

The present-day population depends on recent star formation and on the duration of the OB+BH phase. For the LMC and SMC, we use the time-dependent star-formation histories reconstructed by \citet{Harris2009} and \citet{Rubele2015}, respectively. We also weight the LMC-metallicity calculations with the star formation history reconstructed for the 30~Doradus region by \citet{Harris2009}. This region contributes substantially to current massive-star formation in the LMC \citep{Doran2013}, but its recent history need not have the same shape as the galaxy-wide average; treating it separately is relevant for the two VFTS systems located there.

For the MW, we adopt a constant star-formation rate (SFR) of $1.65\,\msun\,{\rm yr}^{-1}$ \citep{Licquia2015,Cecilia2023}. The observable systems sample only the recent star formation traced by their short-lived OB companions, over which a constant rate is a reasonable average. A spatially and temporally resolved Galactic history would mainly change the predicted normalization rather than the distributions of binary properties. Because the Galactic census is incomplete, we interpret the predicted MW abundance only as an order-of-magnitude estimate and do not use it to reject models; the MW comparison relies on the measured properties of the two Galactic systems.

Each phase $i$ of a synthetic binary that satisfies the population definition receives the present-day weight
\begin{equation}
 w_i=\frac{\Delta t_i\,{\rm SFR}(t_i)}{M_{\rm tot}},
 \qquad M_{\rm tot}=\frac{M_{\rm BPS}}{f_{\rm imf}},
 \label{eq:weights}
\end{equation}
where $\Delta t_i$ is the duration of the phase, $t_i$ the corresponding stellar age, and ${\rm SFR}(t)$ the SFR of the environment at the corresponding look-back time $t$. Longer-lived phases, and phases of stars born during more intense star formation, therefore contribute more to the present population. Here $M_{\rm BPS}$ is the total initial mass of the simulated binaries, and $f_{\rm imf}$ is the fraction of the total stellar mass, including single stars and stars outside the sampled mass range that they represent, computed following \citet{Bavera2020}: 
\begin{align}
    \begin{split}
    &f_{\rm imf}=\frac{\int_{5\ \rm M_\odot}^{100\ \rm M_\odot}f_{\rm B}(m_1) [\bar{q}(m_1,q_{\rm min,\rm SEVN})+1]m_1\Phi(m_1) d m_1}{\int_{0.01\ \rm M_\odot}^{100\ \rm M_\odot}[1+f_{\rm B}(m_1)\bar{q}(m_1,0.1)]m_1\Phi(m_1)d m_1}\ , \\
    &\bar{q}(m_1,q_{\min})\equiv\int_{q_{\min}}^{1} \mathcal{P}(q|m_1)qdq\ ,\\
    &q_{\min,\rm SEVN}(m_1)= \max( 0.1,2\ {\rm M_\odot}/m_1)\ ,\notag
    \end{split}
\end{align}
where $f_{\rm B}(m_1)$ is the binary fraction, $\mathcal{P}(q|m_1)$ is the mass ratio distribution, and $\Phi(m_1)$ is the initial mass function. We obtain $f_{\rm imf}\simeq0.20$, $0.15$, and $0.24$ for \citetalias{Sana2012}, \citetalias{Sana13}, and \citetalias{Moe_DiStefano2017}, respectively.


\begin{deluxetable}{lcl}
\tablewidth{0pt}
\tablecaption{Environments and star-formation histories. The LMC and 30~Doradus share the same metallicity, $Z$, but are weighted with different star-formation histories.\label{tab:environments}}
\tablehead{\colhead{Environment} & \colhead{$Z$} & \colhead{SFR prescription}}
\startdata
MW & $0.015$ & $1.65\,\msun\,{\rm yr}^{-1}$ \citep[see, e.g.,][]{Cecilia2023} \\
SMC & $0.0035$ & Fig.~16 of \citet{Rubele2015} \\
LMC & $0.008$ & Fig.~11 of \citet{Harris2009} \\
30~Doradus & $0.008$ & Fig.~17 of \citet{Harris2009}
\enddata
\end{deluxetable}

\subsection{Observed systems and selection}
\label{subsec:observations}

\subsubsection{Adopted systems}
\label{subsubsec:systems}

The adopted sample consists of three X-ray-quiet systems or candidates and two dynamically established X-ray-bright binaries, summarized in Table~\ref{tab:observations}. Their properties are complementary: three are nearly circular with periods of $3.9$--$10.4$~d, whereas the two candidates are eccentric with periods of $15$--$17$~d.

VFTS~243 is a confirmed X-ray-quiet OB+BH binary in 30~Doradus with a $10.4$~d period and a nearly circular orbit. We adopt the solution of \citet{Shenar2022}, comprising a $25\,\msun$ OB star and a $10.1\,\msun$ BH. VFTS~812, also in 30~Doradus, is an eccentric single-lined binary and BH candidate: its $17$~d orbit has $e=0.624$, and only a lower limit is available for the mass of the unseen companion \citep{Shenar2022b}. We adopt the spectroscopic OB-star mass of $40\,\msun$ from the same analysis; the alternative single-star evolutionary estimate of approximately $53\,\msun$ \citep{Deshmukh2026} is discussed in Section~\ref{subsec:discussion-mt}. LMC~X-1 is a confirmed X-ray-bright binary with a much shorter, $3.9$~d, nearly circular orbit, for which we use the dynamical solution of \citet{Orosz2009}.

In the MW, HD~130298 is an eccentric X-ray-quiet candidate with $P_{\rm orb}=14.6$~d and $e=0.457$ \citep{Mahy2022}; as for VFTS~812, there is only a lower limit on the mass of the dark companion. Cygnus~X-1 is a nearly circular, X-ray-bright system, with $P_{\rm orb}\simeq5.6$~d. We use the star and BH masses of $29$ and $17.5\,\msun$ reported by \citet{Ramachandran2025}; earlier dynamical analyses obtained different BH masses \citep{Orosz2011,MillerJones2021}. 
Our fiducial analysis treats both candidates as genuine OB+BH binaries. No strong candidates are known in the SMC, for which we therefore present only population predictions. 

After this analysis was completed, a catalogue of 23 Galactic OB+BH candidates with orbital periods longer than 55\,d was identified from \textit{Gaia} DR4 astrometry \citep{janssens2026candidatesobbh}. Their nature and orbital parameters still require confirmation, and they were found with a different selection (see Section~\ref{subsubsec:selection}), so we do not include them here. Once confirmed, they will be of particular interest for extending the comparison developed in this work to longer periods, which requires modeling the astrometric selection.


\begin{deluxetable*}{lllcccccl}
\tablewidth{0pt}
\tablecaption{Observed systems adopted for the statistical comparison. Masses are in \msun and periods in days. XQ and XB denote X-ray quiet and X-ray bright. The comparison is 4-dimensional where both masses are measured and 3-dimensional for the two candidates with lower limits on the BH mass (see Section~\ref{subsec:statistics}).\label{tab:observations}}
\tablehead{\colhead{System} & \colhead{Environment} & \colhead{Status} & \colhead{$P_{\rm orb}\ [\rm day]$} & \colhead{$M_{\star}\ [\rm M_\odot]$} & \colhead{$M_{\rm BH}\ [\rm M_\odot]$} & \colhead{$e$} & \colhead{Dim.} & \colhead{Reference}}
\startdata
VFTS~243 & LMC/30~Dor & Confirmed, XQ & $10.4$ & $25.00$ & $10.10$ & $0.017$ & 4 & \citet{Shenar2022} \\
VFTS~812 & LMC/30~Dor & Candidate, XQ & $17.0$ & $40.00$ & $>5.1$ & $0.624$ & 3 & \citet{Shenar2022b} \\
LMC~X-1 & LMC & Confirmed, XB & $3.91$ & $31.79$ & $10.91$ & $0.025$ & 4 & \citet{Orosz2009} \\
HD~130298 & MW & Candidate, XQ & $14.6$ & $24.20$ & $>7.7$ & $0.457$ & 3 & \citet{Mahy2022} \\
Cygnus~X-1 & MW & Confirmed, XB & $5.6$ & $29.00$ & $17.50$ & $0.018$ & 4 & \citet{Ramachandran2025}
\enddata
\end{deluxetable*}

\subsubsection{Intrinsic population and observational selection effects}
\label{subsubsec:selection}

We classify a synthetic binary phase as an OB+BH when one component is a BH and the other is a main-sequence star with $T_{\rm eff}>10^4\,{\rm K}$, following the definition of \citet{Langer2020}. 
For comparison with the observed sample, we additionally require
\begin{equation}
 M_{\star}>10\,\msun,\quad K_{\star}>50\,\kms,\quad
 q_{\star}\equiv\frac{M_{\rm BH}}{M_{\star}}>\frac{1}{3}.
 \label{eq:selection}
\end{equation}
The first condition is a choice rather than a selection effect: it restricts the comparison to massive stars, which are the focus of this work and the regime of all five reference systems, whose OB stars have $24$--$40\,\msun$ (see Table~\ref{tab:observations}). BH companions of lower-mass stars would, if anything, be easier to identify, because they induce larger radial-velocity amplitudes and larger mass ratios. The other two conditions approximate the selection of spectroscopic BH searches: a large radial-velocity semi-amplitude is needed to identify a binary as a promising candidate, and $q_\star>1/3$ roughly marks the mass ratio down to which a luminous main-sequence companion would contribute visibly to the spectrum, so that the companion can be considered to be dark \citep{Langer2020,Shenar2022b,Mahy2022}. None of these conditions is a physical requirement for the existence of an OB+BH binary. We refer to the systems passing them as the observable population. Appendix~\ref{app:intrinsic} shows the corresponding intrinsic populations, without these cuts, for comparison with surveys with a different selection.

For each synthetic binary, we draw one inclination uniformly in $\cos i\in[0,1]$, corresponding to isotropic orientations, and compute the radial-velocity semi-amplitude of the OB star,
\begin{equation}
 K_{\star}=\left(\frac{2\pi G}{P_{\rm orb}}\right)^{1/3}
 \frac{M_{\rm BH}\sin i}{(M_{\star}+M_{\rm BH})^{2/3}\sqrt{1-e^2}}.
 \label{eq:radial-velocity}
\end{equation}
The velocity cut therefore favors short periods and massive BHs, with additional dependence on eccentricity and inclination. For example, an edge-on circular binary with a $25\,\msun$ OB star and a $10\,\msun$ BH passes the threshold only for periods below approximately $63$~d. All predicted number-counts and statistical comparisons below refer to the observable population. We focus on spectroscopic detection because all five adopted systems have spectroscopic orbits with periods of $3.9$--$17$~d. Astrometry probes a complementary regime: \textit{Gaia} DR4 is most sensitive to periods of months to years \citep{GaiaMazeh2026,janssens2026candidatesobbh}, where the velocity cut removes most systems. The intrinsic populations of Appendix~\ref{app:intrinsic} include this long-period regime.

These deliberately simple cuts do not reproduce the detailed selection of each survey, which depends on the observing cadence and baseline, line broadening, luminosity contrast, and the analysis used to exclude a luminous companion. Modeling these effects would require synthetic spectra and the actual observing strategies, which we do not compute. Nor do we classify synthetic systems as X-ray bright or quiet. Whether captured gas produces a detectable source depends on whether it forms a disk and on the radiative efficiency of the flow, both of which are uncertain for wind-fed BHs \citep{Edgar2004,Hirai2021}; for a \sevn-based model of wind-fed BH high-mass X-ray binaries in MW-like galaxies, see \citet{VivancoCadiz2026}. 
We therefore compare the component and orbital properties of both X-ray-bright and X-ray-quiet systems with the same observable population, without imposing an uncertain luminosity boundary.

\subsection{Statistical comparison}
\label{subsec:statistics}

We compare each observable synthetic population with the observations in the joint 4-dimensional space of orbital period, OB-star mass, BH mass, and eccentricity, $\mathbf{y}=(\log_{10}[P_{\rm orb}/{\rm d}],\,M_{\star},\,M_{\rm BH},\,e)$. Considering the joint 4-dimensional space is important because these quantities are correlated as a consequence of binary evolution processes. 

For each model and environment, we construct a Gaussian kernel density estimate (KDE) of the observable population in this space, weighting each synthetic phase by $w_i$ from Equation~\eqref{eq:weights} \citep{Silverman1986}. The density evaluated at the measured properties of an observed system is the likelihood of that system under the model. VFTS~243, LMC~X-1, and Cygnus~X-1 enter the full 4-dimensional comparison. For VFTS~812 and HD~130298, we use the 3-dimensional density of period, OB-star mass, and eccentricity, obtained by marginalizing the 4-dimensional density over the BH mass. Their lower mass limits are therefore not treated as measured BH masses.

A likelihood value alone does not indicate whether an observed system is a typical realization of a model, because the density also depends on the dimension of the comparison and on the intrinsic spread of the population. We therefore calibrate it separately for each model. We evaluate the same 3- or 4-dimensional KDE at the position of every observable synthetic phase; the population-weighted distribution of these values describes the likelihoods expected for a system drawn from the model. The empirical $p$-value of an observed system is the fraction of this distribution beyond its observed likelihood, taken in the smaller of the two tails. We retain a model only if every observed system lies within the central $98\%$ of its expected distribution, corresponding to $p\geq0.01$ for all five systems. Because the test is imposed system by system, a close match to one binary cannot compensate for an inconsistent match to another.

The $p$-values and likelihoods answer different questions. The $p$-values determine which models are consistent with every observed system, and the likelihoods rank the consistent models by how well they reproduce the measured properties. The combined likelihood is the product of the five individual likelihoods, and we rank models by their logarithm,
\begin{equation}
 \tilde{\ell}_{\rm comb}\equiv\ln\mathcal{L}_{\rm comb}=\ln\mathcal L_{\rm MW}+\ln\mathcal L_{\rm LMC},
 \label{eq:combined-likelihood}
\end{equation}
where the MW term contains HD~130298 and Cygnus~X-1 and the LMC term contains VFTS~243, VFTS~812, and LMC~X-1, so that
\begin{equation}
 \begin{split}
 \tilde{\ell}_{\rm comb}={}&\tilde{\ell}^{(3)}_{\rm HD\,130298,MW}+\tilde{\ell}^{(4)}_{\rm Cyg\,X\text{-}1,MW}+\tilde{\ell}^{(4)}_{\rm VFTS\,243,LMC}\\
 &+\tilde{\ell}^{(3)}_{\rm VFTS\,812,LMC}+\tilde{\ell}^{(4)}_{\rm LMC\,X\text{-}1,LMC}.
 \end{split}
 \label{eq:combined-likelihood-complete}
\end{equation}
Here $\tilde{\ell}^{(d)}_{s,\mathcal{E}}$ is the logarithm of the KDE density of system $s$ evaluated against the observable population of environment $\mathcal{E}$, and the superscript $d$ gives the dimension of that density: $d=4$ for the systems with both masses measured, and $d=3$ for the two candidates, whose density is marginalized over the BH mass. Every model is evaluated with the same coordinates and the same combination of 3- and 4-dimensional terms, so the units of the densities shift $\tilde{\ell}_{\rm comb}$ equally for all models and do not affect their relative ranking. The two VFTS systems are also evaluated against the population weighted with the 30~Doradus history, but their likelihoods enter Equation~\eqref{eq:combined-likelihood-complete} only once, through the LMC term. Neither the consistency test nor the ranking assigns posterior probabilities to the models: a higher $\tilde{\ell}_{\rm comb}$ indicates better agreement relative to other models of the grid, not the probability that a model is correct.


The comparison above uses the shapes of the predicted distributions, not their normalization. The number of systems supplies a complementary constraint where the observable census can be assumed to be effectively complete. We apply it only to 30~Doradus, where spectroscopic monitoring of the O-star population is most extensive \citep{Evans2011,Almeida2017,Shenar2022b} and the adopted sample contains two systems if VFTS~812 is a genuine OB+BH binary. We assign the model expectation a $20\%$ relative uncertainty as an approximate allowance for the uncertainty in the regional SFR \citep{Harris2009}. Requiring the observed number to lie no more than three such standard deviations below the prediction, $(N_{\rm pred,30Dor}-2)/(0.2\,N_{\rm pred,30Dor})\leq3$, gives
\begin{equation}
 N_{\rm pred,30Dor}\leq5.
 \label{eq:count-cut}
\end{equation}
This constraint is applied as an additional filter: no number-count likelihood is added to Equation~\eqref{eq:combined-likelihood-complete}, and models that satisfy the constraint retain their ordering by $\tilde{\ell}_{\rm comb}$. Because the constraint relies on effective completeness and on the simplified selection cuts, and because the $20\%$ uncertainty describes the model expectation rather than Poisson fluctuations in the observed count, we report the preferred models both with and without it. Galactic counts do not enter this constraint (see Section~\ref{subsec:weights}).

\section{Results}
\label{sec:results}

\subsection{Model classification and ranking}\label{subsec:model-classification}

\begin{figure*}[!t]
\centering
\includegraphics[width=0.96\textwidth,height=0.83\textheight,keepaspectratio]{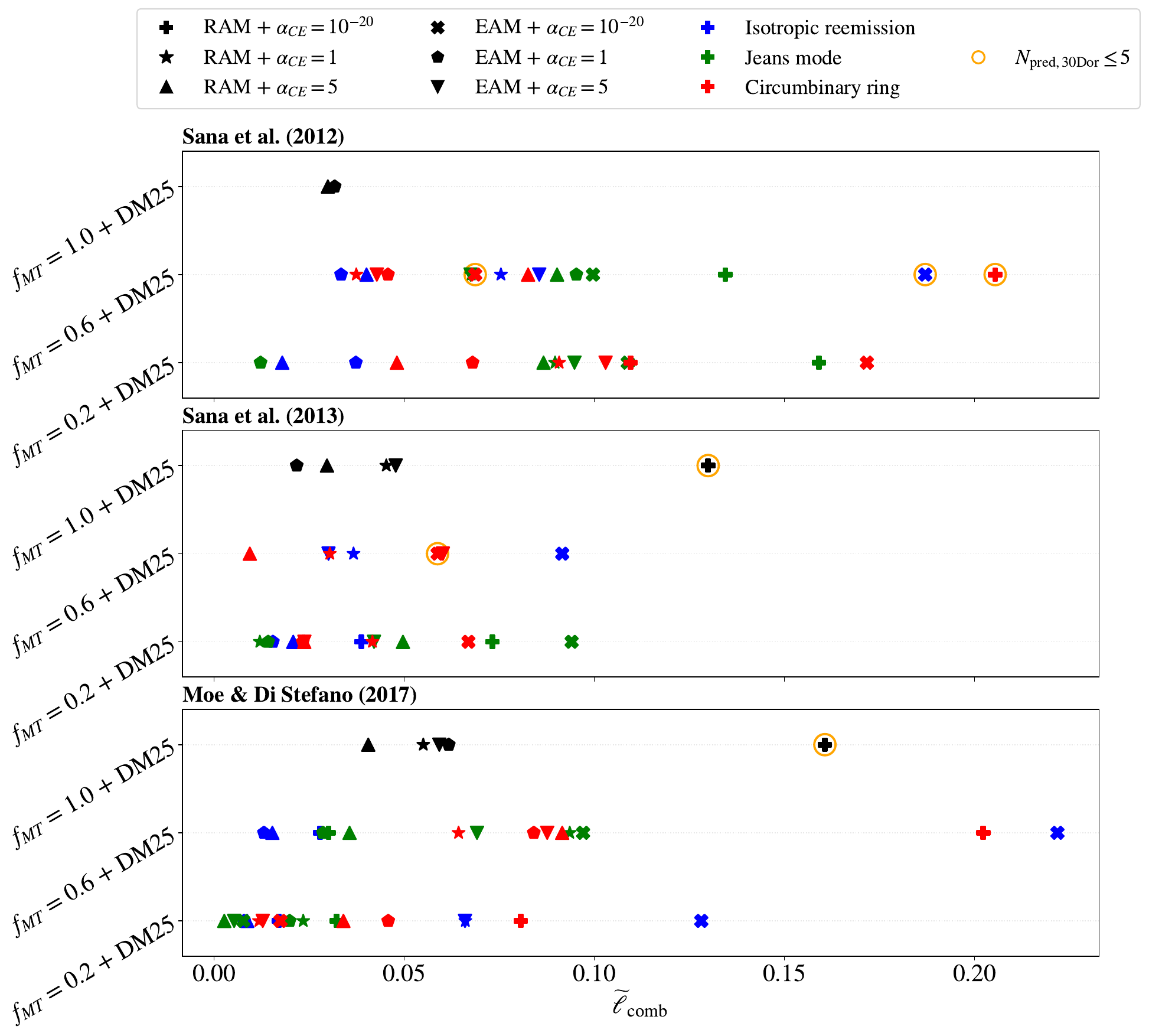}
\caption{Combined log-likelihood, $\tilde{\ell}_{\rm comb}$ (Equation~\ref{eq:combined-likelihood-complete}), of all models satisfying $p\geq0.01$ for each of the five observed systems. From top to bottom: initial conditions taken from  \citetalias{Sana2012}, \citetalias{Sana13}, and \citetalias{Moe_DiStefano2017}. Rows correspond to the mass-transfer efficiency $f_{\rm MT}$. All models shown use the lognormal natal-kick distribution of \citet{Disberg2025} (DM25), because no model with its fallback-reduced version (DM25fb) passes all five consistency tests. The central marker shapes encode the spin angular-momentum feedback prescription, recycling (RAM) or elimination (EAM) of the surplus accretor angular momentum, together with $\alpha_{\rm CE}$ (see Sections~\ref{subsubsec:mass-transfer} and~\ref{subsubsec:stability-tides}). The colors encode the loss geometry of non-accreted matter: isotropic re-emission (blue), Jeans mode (green), and circumbinary ring (red); black symbols denote conservative transfer, for which the geometry is irrelevant. Orange circular outlines mark models with $N_{\rm pred,30Dor}\leq5$.}
\label{fig:ranking}
\end{figure*}

Figure~\ref{fig:ranking} shows the combined log-likelihood $\tilde{\ell}_{\rm comb}$ for all models that satisfy $p\geq0.01$ for each of the five observed systems. The three panels correspond, from top to bottom, to the initial conditions by \citetalias{Sana2012}, \citetalias{Sana13}, and \citetalias{Moe_DiStefano2017}. 

First and most importantly, no model with fallback-reduced natal kicks (DM25fb) passes the five consistency tests, for any initial conditions or combination of the other prescriptions, and such models are therefore not shown in Figure~\ref{fig:ranking}. This indicates a marked preference for strong natal kicks over fallback-reduced. Second, the highest-ranked model of each panel has $\alpha_{\rm CE}=10^{-20}$ (i.e., all systems for which mass transfer becomes unstable merge), and only this value remains within the upper ${\approx}5\%$ of the ranking; models with $\alpha_{\rm CE}=1$ or $5$ can pass the individual tests but rank lower. Third, 
the ranking of models with different angular-momentum treatments depends on the initial conditions and on the other parameters assumed. In both \citetalias{Sana2012} and \citetalias{Moe_DiStefano2017}, the two highest-ranked models have $f_{\rm MT}=0.6$ and $\alpha_{\rm CE}=10^{-20}$ and differ only in their angular-momentum treatment: one combines circumbinary-ring loss with recycling of the surplus accretor angular momentum, and the other isotropic re-emission with its elimination. Their order is reversed between \citetalias{Sana2012} and \citetalias{Moe_DiStefano2017}. The Jeans-mode loss also yields consistent models, but none ranks among the two highest in either population.

The preferred mass-transfer efficiency depends more on the initial conditions. With \citetalias{Sana2012} and \citetalias{Moe_DiStefano2017}, the highest-ranked models use $f_{\rm MT}=0.6$. With \citetalias{Sana13}, which favors less massive initial companions, the highest-ranked model is instead conservative, with recycling of surplus angular momentum, while the best models at $f_{\rm MT}=0.2$ and $0.6$ rank comparably below it. With \citetalias{Sana2012}, the best $f_{\rm MT}=0.2$ models follow immediately after the two leading models but exceed the number-count constraint.

The 30~Doradus number-count constraint of Equation~\eqref{eq:count-cut} is considerably more restrictive than the consistency tests. 
Most models in Figure~\ref{fig:ranking}, including the two highest-ranked models with MDS17, predict more than five observable OB+BH binaries in 30~Doradus and are therefore excluded by it. With S12, instead, the two highest-ranked models satisfy the constraint (orange circular outlines) and rank second and fourth among all models in the figure. Both adopt $f_{\rm MT}=0.6$ and $\alpha_{\rm CE}=10^{-20}$ and correspond to the two angular-momentum treatments identified above: circumbinary-ring loss with recycling (CIRC+RAM), which has the highest $\tilde{\ell}_{\rm comb}$ of all models that satisfy the number-count constraint, and isotropic re-emission with elimination (ISO+EAM). The next models that satisfy the constraint are conservative ($f_{\rm MT}=1$) with recycling, first with MDS17 and then with S13. Table~\ref{tab:preferred-models} therefore lists two preferred models: the highest-likelihood model when the number-count constraint is not considered (MDS17, ISO+EAM), described in Section~\ref{subsec:without-count}, and the highest-ranked model among those that satisfy the constraint (S12, CIRC+RAM), described in Section~\ref{subsec:with-count}.


\begin{deluxetable}{lcc}
\tablewidth{0pt}
\tablecaption{Preferred models without and with the number-count constraint of observable systems in the 30~Doradus region. Labels follow Table~\ref{tab:model-grid}; both models adopt the lognormal natal-kick distribution of \citet{Disberg2025}.\label{tab:preferred-models}}
\tablehead{\colhead{Property} & \colhead{Highest likelihood} & \colhead{Overall best fit}}
\startdata
Number-count constraint satisfied & No & Yes \\
Initial conditions & \citetalias{Moe_DiStefano2017} & \citetalias{Sana2012} \\
Mass-transfer efficiency, $f_{\rm MT}$ & $0.6$ & $0.6$ \\
Angular-momentum loss & ISO & CIRC \\
Angular-momentum feedback & EAM & RAM \\
CE ejection efficiency, $\alpha_{\rm CE}$ & $10^{-20}$ & $10^{-20}$ \\
Natal kicks distribution & DM25 & DM25 \\
\cutinhead{Predicted number of observable OB+BHs}
$N_{\rm pred,MW}$ & $\sim153$ & $\sim68$ \\
$N_{\rm pred,LMC}$ & $\sim45$ & $\sim19$ \\
$N_{\rm pred,SMC}$ & $\sim10$ & $\sim7$ \\
$N_{\rm pred,30Dor}$ & $\sim9$ & $\sim4$
\enddata
\end{deluxetable}

\subsection{Preferred model from the binary properties}
\label{subsec:without-count}

If we do not apply the 30~Doradus number-count constraint, 
the highest-ranked model adopts \citetalias{Moe_DiStefano2017} initial conditions, $f_{\rm MT}=0.6$, isotropic re-emission, elimination of the surplus accretor angular momentum, $\alpha_{\rm CE}=10^{-20}$, and DM25 natal kicks. We refer to it as the highest-likelihood model. Its observable MW and LMC populations, shown in Appendix~\ref{app:without-count}, contain approximately $153$ and $45$ observable systems, respectively, and it predicts approximately $10$ observable systems in the SMC and $9$ in the 30~Doradus region. The latter exceeds the number-count constraint of Equation~\eqref{eq:count-cut}. The highest-likelihood model is therefore consistent with each observed binary but overpredicts the regional census if that census is effectively complete. Because this conclusion depends on completeness and on the simplified selection, we retain the distinction between the two models below.

\subsection{Overall best-fitting model}
\label{subsec:with-count}

After excluding models with $N_{\rm pred,30Dor}>5$, the highest-ranked model assumes \citetalias{Sana2012} initial conditions, $f_{\rm MT}=0.6$, circumbinary-ring angular momentum loss, recycling of the surplus accretor angular momentum to the orbit, $\alpha_{\rm CE}=10^{-20}$, and DM25 kicks. We refer to it as the overall best-fitting model. It predicts approximately $68$ observable systems in the MW, $19$ in the LMC, $4$ in 30~Doradus, and $7$ in the SMC. 

\begin{figure*}[!htbp]
\centering
\includegraphics[width=0.91\textwidth,height=0.82\textheight,keepaspectratio]{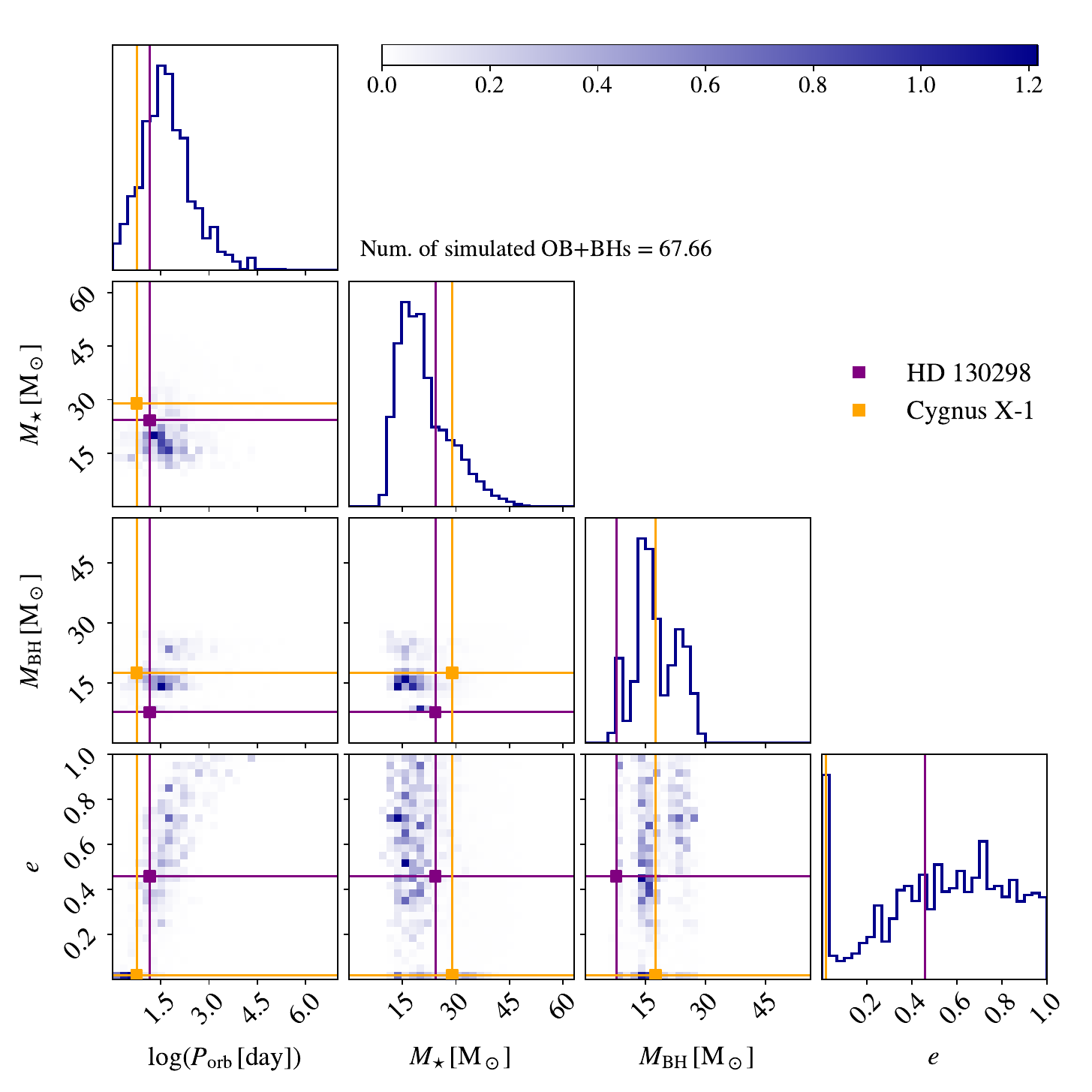}
\caption{Observable MW population of the overall best-fitting model in the space of orbital period, OB-star mass, BH mass, and eccentricity. Diagonal panels show population-weighted one-dimensional histograms, and off-diagonal panels the corresponding two-dimensional distributions. Colored lines and square markers 
show the observed systems. The HD~130298 BH-mass marker is a lower limit and 
we do not consider it in the calculation of the likelihood. The expected number of observable systems, $67.66$, includes the population weights and the selection cuts of Equation~\eqref{eq:selection}.}
\label{fig:count-mw}
\end{figure*}

\begin{figure*}[!htbp]
\centering
\includegraphics[width=0.91\textwidth,height=0.82\textheight,keepaspectratio]{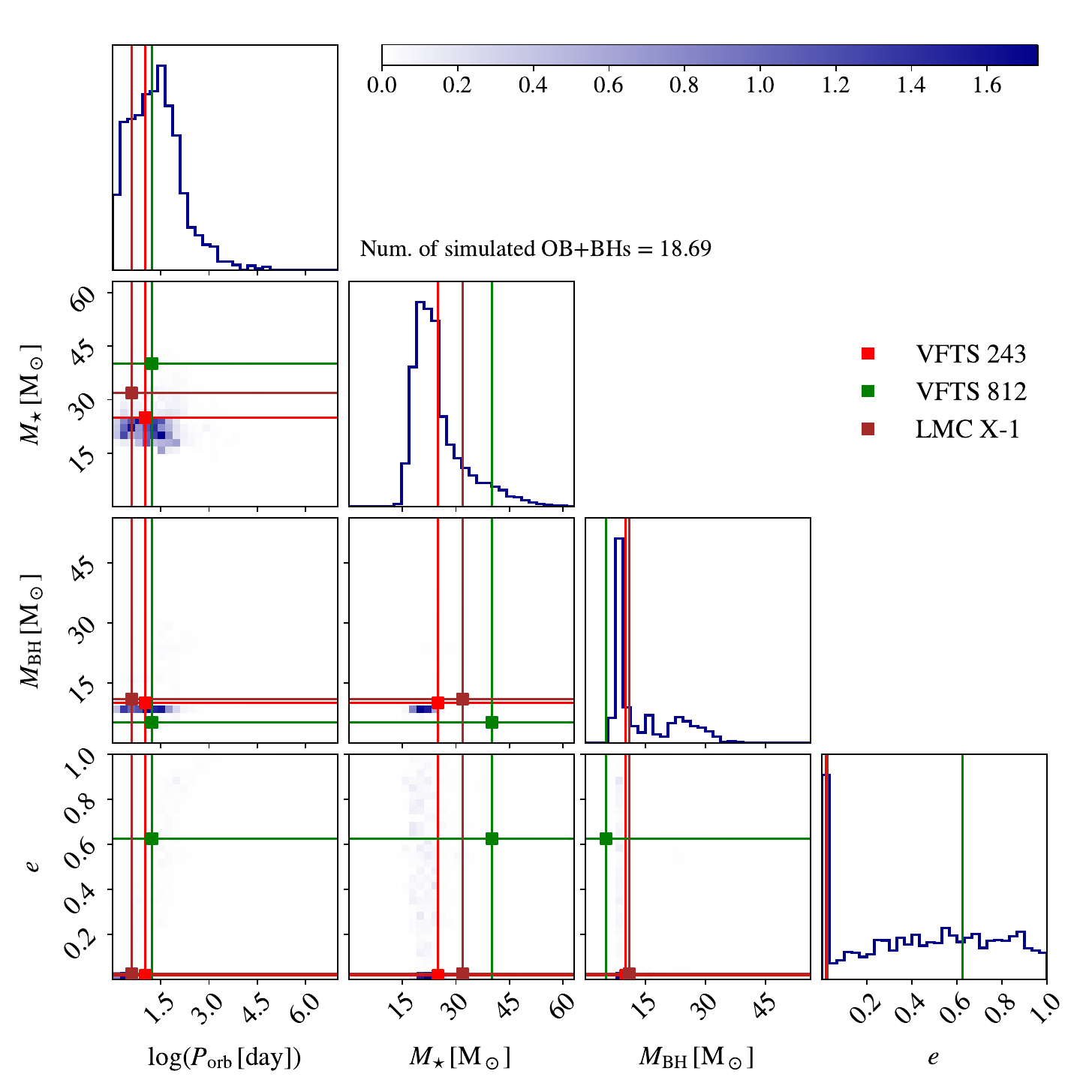}
\caption{Same as Figure~\ref{fig:count-mw}, but for the observable LMC population of the overall best-fitting model. The VFTS~812 BH-mass marker is a lower limit and we do not account for it in the likelihood calculation. 
The expected number of observable systems is $18.69$.}
\label{fig:count-lmc}
\end{figure*}

Figures~\ref{fig:count-mw} and \ref{fig:count-lmc} show 
the population properties of observable OB+BH systems according to the overall best-fitting model in the MW and LMC, respectively. In both galaxies, the eccentricity distribution has two subpopulations. Nearly circular systems, with $e\lesssim0.03$, form a narrow concentration at periods of a few days, with a median of about $3$~d; they constitute approximately $15$--$20\%$ of the observable LMC population and $9\%$ of the MW population. Most other systems are substantially eccentric: approximately $57\%$ of the LMC and $70\%$ of the MW observable population have $e>0.4$, typically at periods of tens of days. The median period of the observable population is therefore about $20$~d in the LMC and $43$~d in the MW, and approximately $80\%$ and $70\%$ of the respective systems have $P_{\rm orb}<100$~d. The OB-star masses peak near $20\,\msun$ in the LMC and $15\,\msun$ in the MW, with medians of approximately $23$ and $19\,\msun$. The BH masses of the observable LMC population are concentrated near $8$--$10\,\msun$, with about two-thirds below $15\,\msun$, whereas the MW observable population contains more massive BHs, with a median of approximately $17\,\msun$.

The observed systems occupy different parts of these distributions. The two X-ray binaries LMC~X-1 and Cygnus~X-1 lie within the concentration of nearly circular short-period systems, whereas the other three systems have longer orbital periods. Among the longer-period systems, only VFTS~243 is nearly circular and lies in the long-period tail of the distribution of simulated circular systems: only about $5\%$ of the nearly circular observable LMC systems have $P_{\rm orb}>10$~d. The two eccentric candidates (HD~130298 and VFTS~812), at $15$--$17$~d, lie on the short-period side of the eccentric component, most of whose systems have longer periods. 

The measured BH masses, $10$--$11\,\msun$ in the LMC and $17.5\,\msun$ for Cygnus~X-1, fall near the respective model medians. In contrast, all five OB stars are more massive than the median synthetic companion: approximately $20\%$ of the observable LMC systems have $M_{\star}>30\,\msun$, and about $6\%$ exceed the $40\,\msun$ adopted for VFTS~812.

\subsection{Natal kicks of the observable BHs}
\label{subsec:kick-results}

\begin{figure}[!htbp]
\centering
\includegraphics[width=\columnwidth]{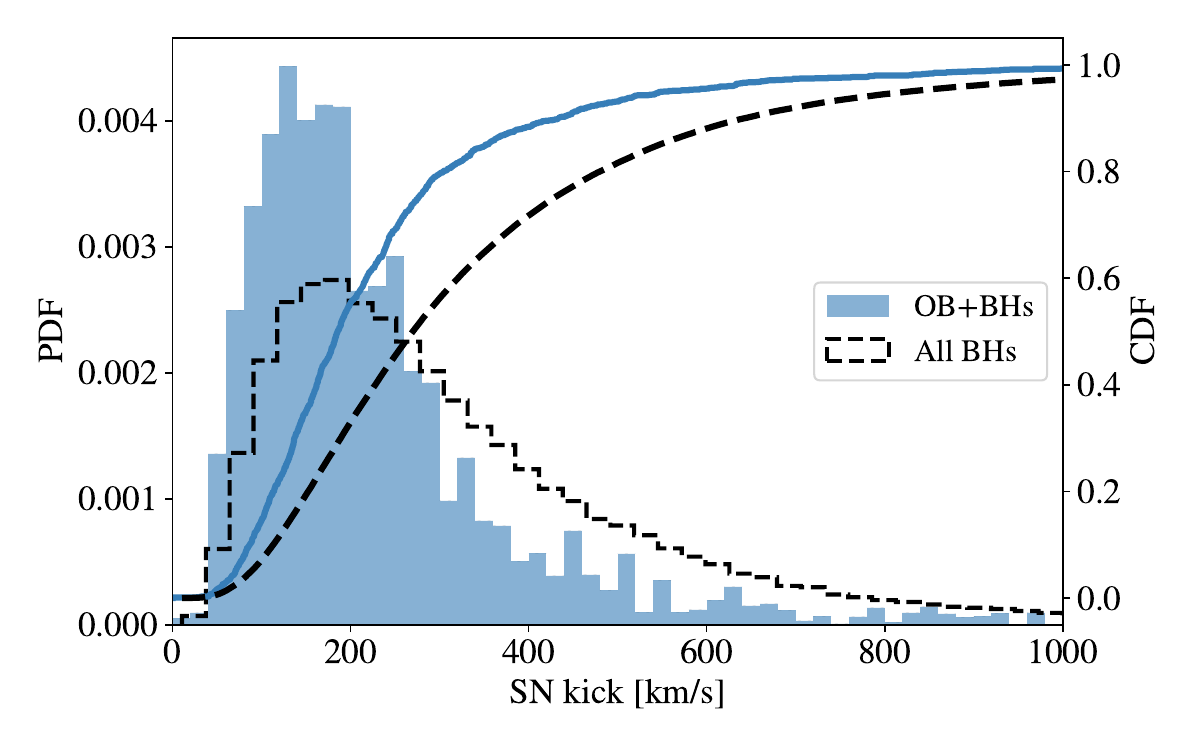}
\caption{BH natal-kick distribution in the LMC for the overall best-fitting model. The blue histogram shows BHs in the observable OB+BH population, and the thin dashed black line all BHs formed regardless of binary survival. 
The thick solid blue and dashed black 
curves show the cumulative distributions (right $y$ axis) for BHs in OB+BH binaries, and all simulated BHs, 
respectively. The kicks of all BHs are drawn from the lognormal distribution of \citet{Disberg2025}.}
\label{fig:kicks}
\end{figure}

Figure~\ref{fig:kicks} compares, for 
the overall best-fitting model and the LMC, the natal kicks of BHs in observable OB+BH binaries with those of all BHs formed, including those in binaries that are subsequently disrupted. 

The observable OB+BH systems are shifted toward lower speeds, with a median of about $190\,\kms$. Nevertheless, more than $80\%$ of them received kicks above $100\,\kms$. Substantial natal kicks therefore coexist with the nearly circular component of the observable population in Figure~\ref{fig:count-lmc}. These fractions describe the BHs retained in the observable population under the adopted prescription and are not an inference of the kick distribution of BHs in general. The survival and circularization processes responsible for this combination are discussed in Section~\ref{subsec:orbital-evolution}.

\section{Discussion}
\label{sec:discussion}

Our statistical approach identifies which combination of parameters reproduces the observed systems but does not by itself explain why. To interpret our results, we first follow the evolutionary sequence that produces the observable population, from the initial binaries through the first mass transfer, BH formation, and post-collapse evolution (Section~\ref{subsec:orbital-evolution}). We then use this sequence to interpret the preferences for mass-transfer efficiency, angular-momentum treatment, CE evolution, and natal kicks (Sections~\ref{subsec:discussion-mt}--\ref{subsec:discussion-kicks}), before comparing our results with earlier OB+BH predictions and with BeXRBs and summarizing the main caveats (Sections~\ref{subsec:previous-work}--\ref{subsec:caveats}).

\subsection{From the initial binary to the observed OB+BH phase}
\label{subsec:orbital-evolution}

\begin{figure*}[!htbp]
\centering
\begin{minipage}{0.49\textwidth}
\centering
\includegraphics[width=\linewidth]{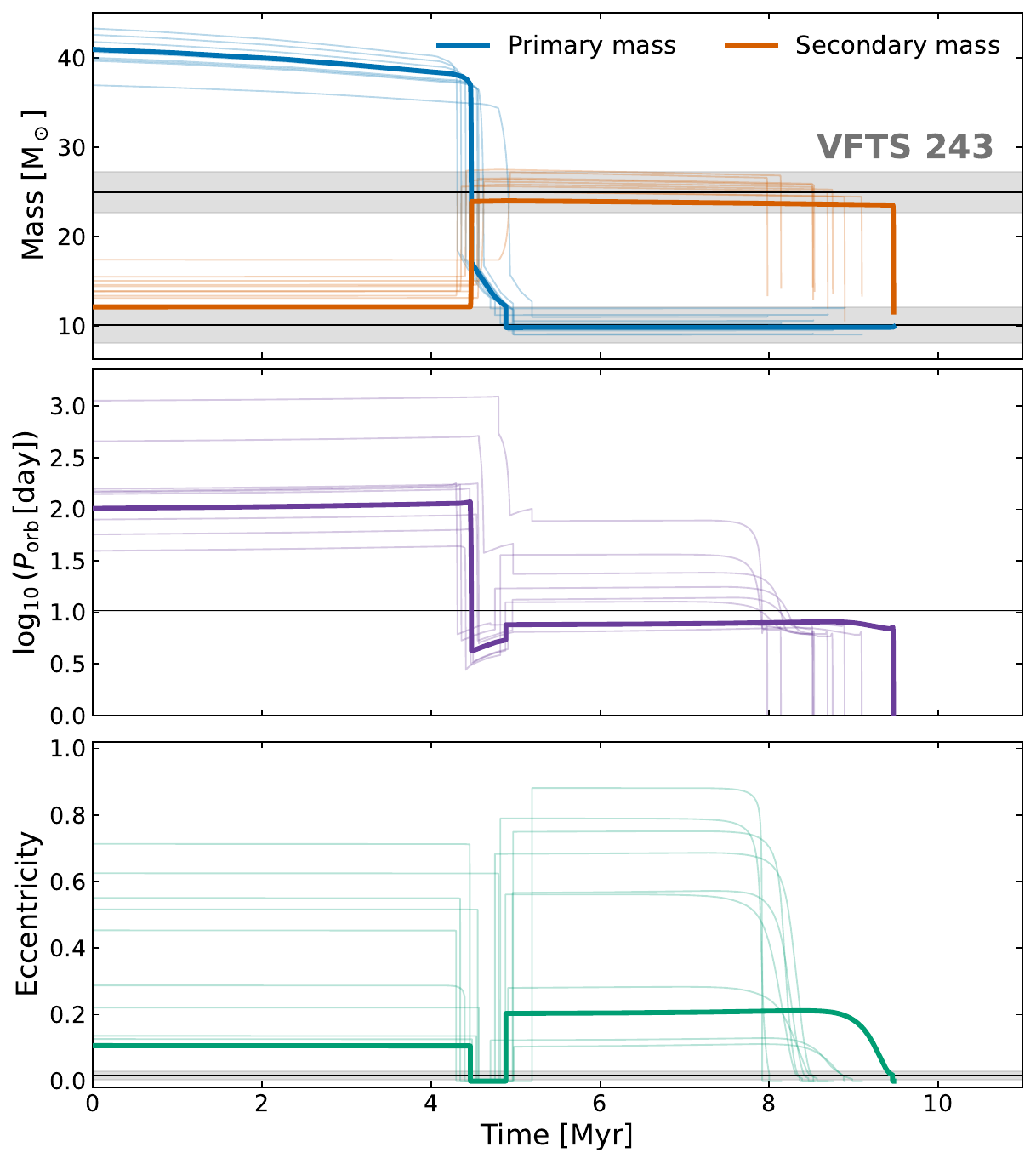}
\end{minipage}\hfill
\begin{minipage}{0.49\textwidth}
\centering
\includegraphics[width=\linewidth]{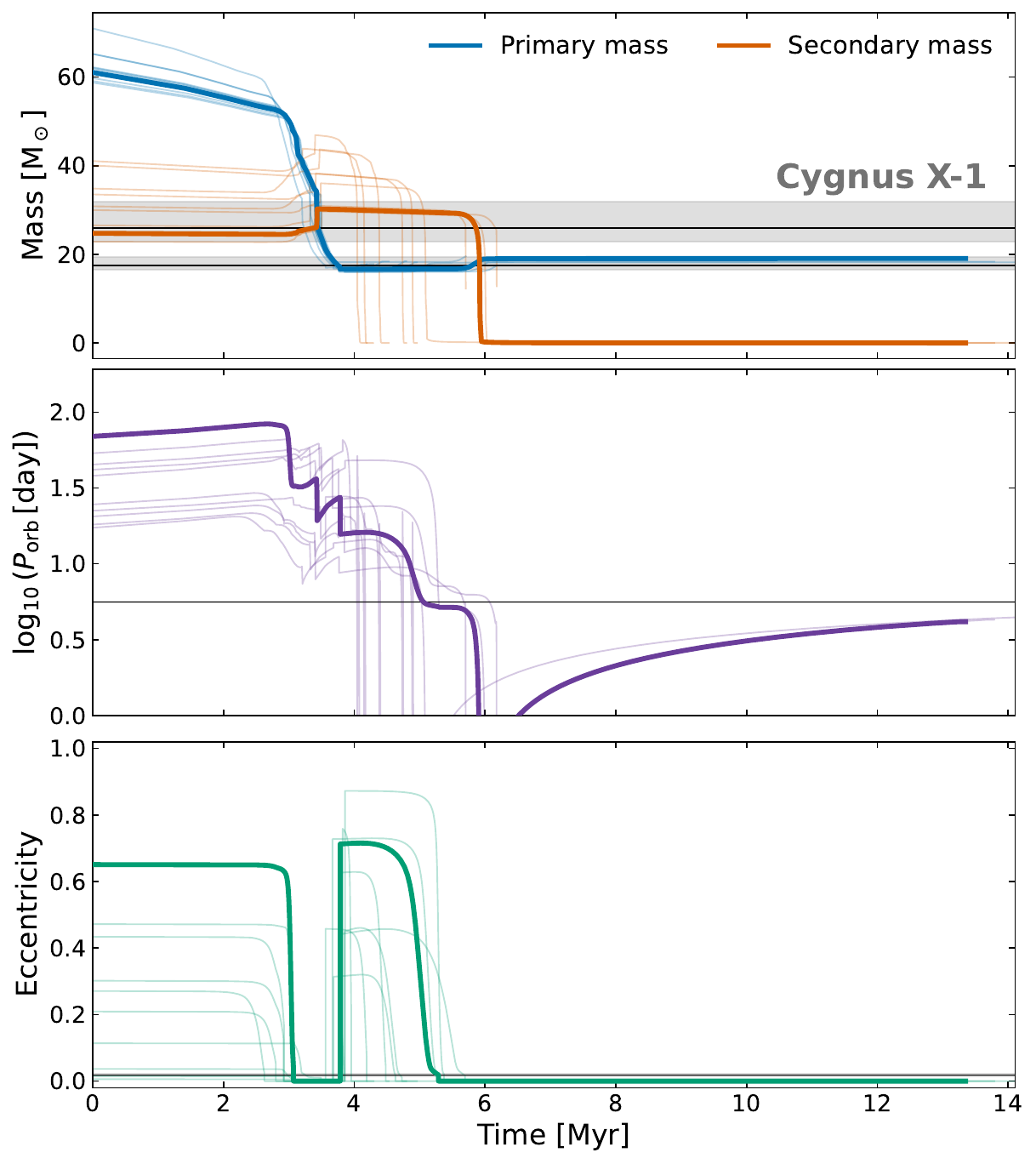}
\end{minipage}
\caption{Temporal evolution of the synthetic analogues of VFTS~243 (left) and Cygnus~X-1 (right) in the overall best-fitting model. From top to bottom, the panels show the masses of the initial primary and secondary, the orbital period, and the eccentricity as functions of stellar age. The thick line shows the closest analogue, whereas the thin lines show other close analogues. 
Horizontal lines and shaded intervals mark the observational values. The lines follow the first mass-transfer episode, BH formation, and the subsequent tidal and mass-transfer evolution.} 
\label{fig:representative-tracks}
\end{figure*}

The present-day distributions combine systems observed at different times after collapse and with different interaction histories. To identify which stage sets each observable, we examine the progenitors of the observable population and the evolution of the synthetic systems closest to each observed binary in the overall best-fitting model, hereafter their synthetic analogues. 
Figure~\ref{fig:representative-tracks} shows the synthetic analogues of VFTS~243 and Cygnus~X-1, and Appendix~\ref{app:tracks} those of the remaining systems.

\subsubsection{Progenitors and the first mass transfer}

\begin{figure*}[!htbp]
\centering
\includegraphics[width=0.49\textwidth]{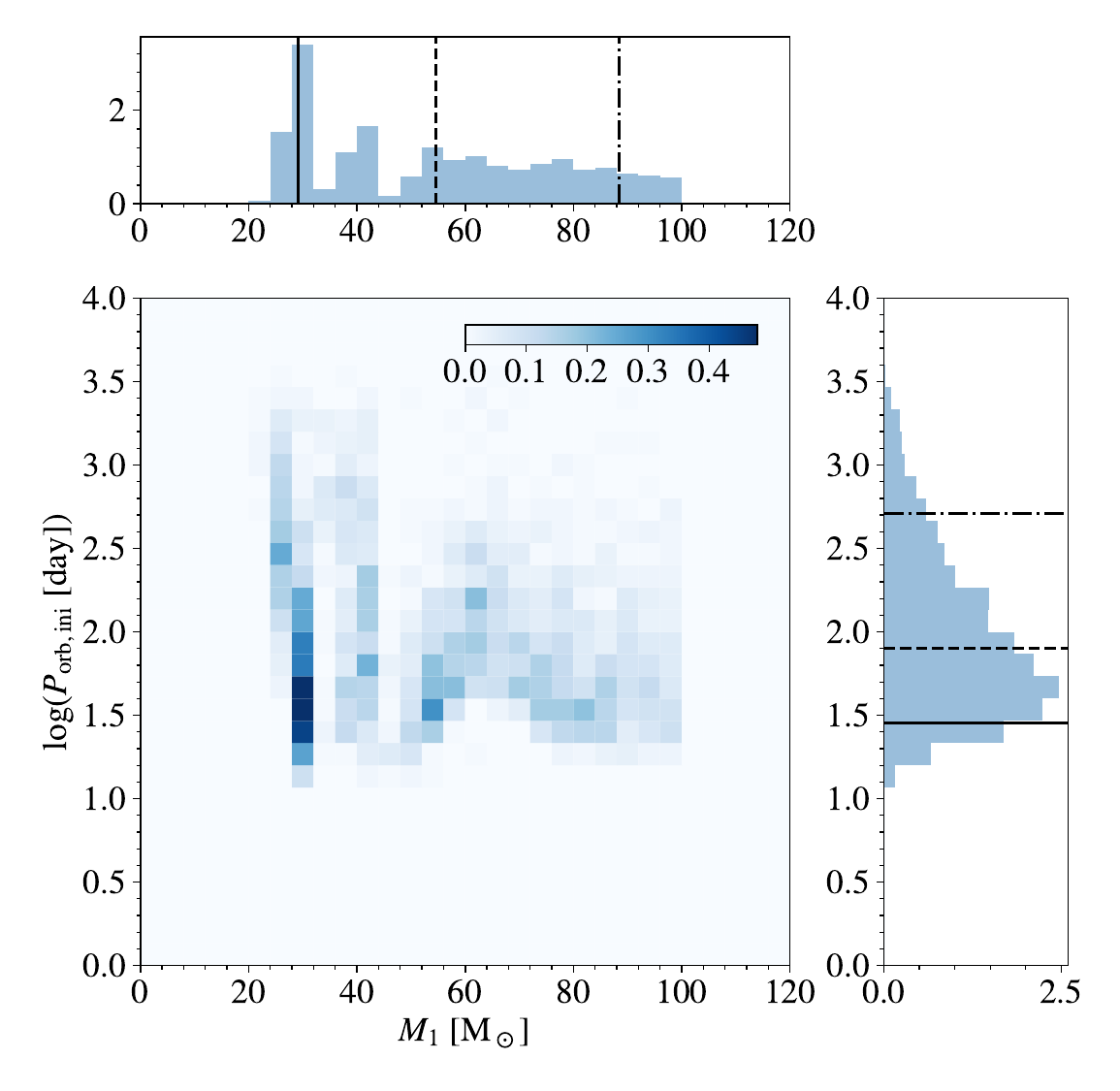}\hfill
\includegraphics[width=0.49\textwidth]{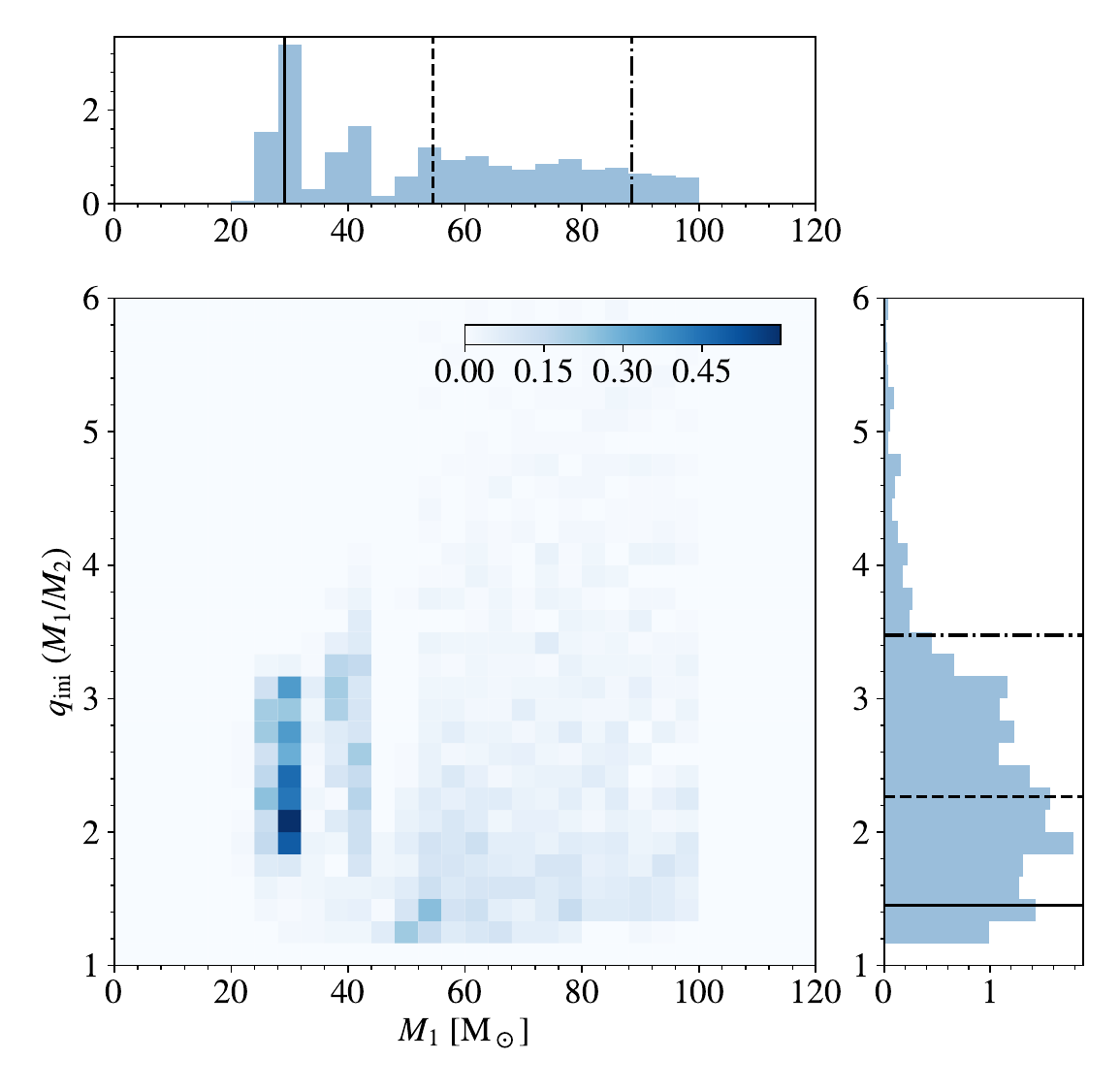}
\caption{Initial conditions of the binaries that contribute to the observable OB+BH population of the overall best-fitting model for the LMC. Left: initial primary mass and orbital period. Right: initial primary mass and mass ratio, $q_{\rm ini}=M_{1,\rm ini}/M_{2,\rm ini}$. The maps and marginal distributions include the population weights; solid, dashed, and dash-dotted lines in the marginal panels mark the 10th, 50th, and 90th percentiles.} 
\label{fig:progenitors}
\end{figure*}

Figure~\ref{fig:progenitors} shows the initial conditions of the binaries that contribute to the observable population of the overall best-fitting model for the LMC. Their initial primary masses span approximately $25$--$100\,\msun$, with 10th, 50th, and 90th percentiles of about $29$, $55$, and $89\,\msun$; about two-thirds of the population originates from primaries above $40\,\msun$. The corresponding percentiles are about $30$, $75$, and $540$~d for the initial period and $1.5$, $2.3$, and $3.5$ for the initial mass ratio. 

The primary must be massive enough to leave a BH after wind mass loss and stripping, and the secondary must grow into an OB star more massive than $10\,\msun$ but less than three times the BH mass (because of the selection effects, see Equation~\ref{eq:selection}). Binaries born with an initial orbital period of only a few days interact early and are more likely to merge, whereas the widest systems either interact unstably with an evolved donor or remain too weakly bound to survive the natal kick. The mass-ratio map contains a concentration near $M_{1,\rm ini}\simeq30\,\msun$ and $q_{\rm ini}\simeq2$--$3$, corresponding to secondaries of $10$--$15\,\msun$ before accretion, and a broader branch with $q_{\rm ini}\simeq1$--$5$ above $M_{1,\rm ini}\simeq50\,\msun$, where even $q_{\rm ini}=5$ provides a secondary of at least $10\,\msun$.

The synthetic analogues in Figure~\ref{fig:representative-tracks} show how the first interaction converts these progenitors into compact pre-collapse binaries. In the closest VFTS~243 analogue (thick line in the left panel of Figure~\ref{fig:representative-tracks}), a binary of $41$ and $12\,\msun$ with $P_{\rm orb}\approx100$~d begins RLOF at an age of about $4.5$~Myr. The secondary grows to about $23.5\,\msun$, while the orbit shrinks to about $4$~d and circularizes. All closest analogues (Figure~\ref{fig:representative-tracks} and Appendix~\ref{app:tracks}) follow this pattern, contracting by factors of about $2$--$25$ from initial periods of about $35$--$100$~d to pre-collapse periods of a few days to a few weeks; in the analogues of the two candidates, winds from the stripped primary partly widen the orbit again before collapse. The donor is initially about $2$--$3.5$ times more massive than the accretor, so the orbit contracts as mass is transferred; in this model, circumbinary loss removes additional angular momentum, while the return of the surplus accretor spin to the orbit partly offsets the contraction. The system therefore reaches core collapse in a compact, tightly bound configuration, which is a prerequisite for surviving the kick.

\subsubsection{Survival at BH formation}

At collapse, the orbit responds to the ejected mass and to the natal kick. Even without a kick, the instantaneous loss of a mass $\Delta M$ from a circular orbit leaves an eccentricity $e=\Delta M/M_{\rm f}$, where $M_{\rm f}$ is the binary mass after collapse \citep{Blaauw1961,Hills1983}. A kick adds to this perturbation and determines whether the binary remains bound, depending on its magnitude and its direction relative to the pre-collapse orbital velocity \citep{Brandt1995,Kalogera1996,Tauris1998}. For a circular orbit with relative speed $v_{\rm rel}$ and pre-collapse binary mass $M_{\rm i}$, a kick parallel to the orbital motion unbinds the binary once it exceeds $(\sqrt{2M_{\rm f}/M_{\rm i}}-1)\,v_{\rm rel}$, whereas an antiparallel kick can be absorbed up to $(\sqrt{2M_{\rm f}/M_{\rm i}}+1)\,v_{\rm rel}$. For $M_{\rm f}/M_{\rm i}\approx0.85$, these thresholds are approximately $0.3\,v_{\rm rel}$ and $2.3\,v_{\rm rel}$.

The contraction during the first interaction is therefore important. A circular $40\,\msun$ binary has $v_{\rm rel}\approx426\,\kms$ at $5$~d, compared with $198\,\kms$ at $50$~d. For a kick equal to the $270\,\kms$ median of the adopted distribution and $M_{\rm f}/M_{\rm i}\approx0.85$, approximately $60\%$ of isotropic directions leave the $5$~d binary bound, compared with approximately $30\%$ at $50$~d. Wide pre-collapse binaries are thus more likely disrupted, and the survivors are biased toward favorable kick magnitudes and directions. This bias contributes to the shift toward lower natal kicks of the observable OB+BHs in Figure~\ref{fig:kicks}, while the high orbital speeds of the compact pre-collapse binaries allow most survivors to have received a kick stronger than $100\,\kms$. The surviving orbits are generally eccentric: in the closest analogues, collapse leaves $e\approx0.2$--$0.7$ and can lengthen or shorten the orbital period, depending on the direction of the kick relative to the orbital motion.

\subsubsection{Post-collapse tides and renewed mass transfer}

After collapse, tides damp the eccentricity on a timescale that depends steeply on the ratio of stellar radius to orbital separation (see Section~\ref{subsubsec:post-collapse}). The closest analogues (Figure~\ref{fig:representative-tracks} and Appendix~\ref{app:tracks}) illustrate two regimes. In the Cygnus~X-1 and LMC~X-1 analogues, collapse leaves $e\approx0.6$--$0.7$, the small periastron separation makes tides effective at once, and the orbit circularizes within $1$--$1.5$~Myr while its period decreases by a factor of about three. In the VFTS~243 and HD~130298 synthetic analogues, the smaller post-collapse eccentricities, $e\approx0.2$ and $0.5$, persist for about $3$~Myr and decay only late in the main-sequence evolution of the OB star, as it expands. Together with the shortening of the period during circularization at nearly constant orbital angular momentum, these regimes account qualitatively for the period--eccentricity structure in Figures~\ref{fig:count-mw} and~\ref{fig:count-lmc}. An eccentric orbit circularizes within the OB-star lifetime only if its periastron is sufficiently small, and the circularized orbit is tighter still; nearly circular systems therefore concentrate at a few days, while eccentric systems extend to tens or hundreds of days.

\begin{figure}[!htbp]
\centering
\includegraphics[width=\columnwidth]{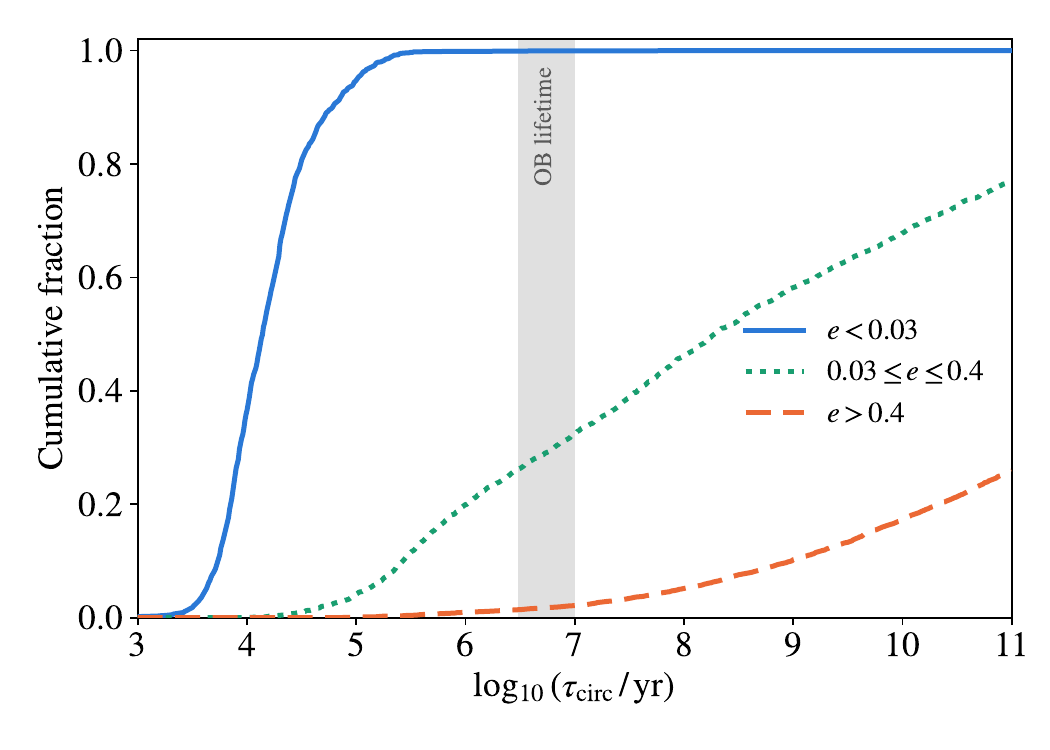}
\caption{Weighted cumulative distributions of the tidal circularization timescale, $\tau_{\rm circ}$, of the observable OB+BH binaries in the LMC population of the overall best-fitting model, for nearly circular systems ($e<0.03$, solid), intermediate eccentricities ($0.03\leq e\leq0.4$, dotted), and highly eccentric systems ($e>0.4$, dashed). $\tau_{\rm circ}$ is the radiative-damping timescale of \citet{Zahn1977} for the current orbit and stellar radius, in the low-eccentricity limit and for a synchronized OB star, with the coefficients of \citet{Hurley2002}; eccentric orbits circularize faster. The grey band marks typical main-sequence lifetimes of the OB companions, $3$--$10$~Myr.}
\label{fig:tau-circ}
\end{figure}

Figure~\ref{fig:tau-circ} quantifies this for the observable LMC population of the overall best-fitting model, using the circularization timescale of \citet{Zahn1977} for the current orbit and stellar radius. Nearly circular systems are found only where tides are efficient: $99.6\%$ of them have $\tau_{\rm circ}<0.3$~Myr, with a median of about $14$~kyr, far below the main-sequence lifetime of their OB companions. Conversely, only $2\%$ of the systems with $e>0.4$ have $\tau_{\rm circ}<10$~Myr, so their eccentricity is preserved throughout the observable phase. Systems with intermediate eccentricities span the range between these two groups, as expected for orbits that are still being circularized. That the circular systems lie two to three orders of magnitude below the lifetime band is also expected: circularization at nearly constant $a(1-e^2)$ shrinks the orbit, and because $\tau_{\rm circ}\propto a^{21/2}$ at fixed stellar radius, an orbit circularized from $e\approx0.6$ ends with a timescale about $100$ times shorter than at the onset of circularization. The circular component of the observable population is therefore consistent with tidal damping and does not require small natal kicks.

A new phase of RLOF can complete the circularization and further modify the masses and period. To assess its role, we classify the observable systems by whether and when RLOF resumes after BH formation (see Table~\ref{tab:channels}). Only about $2\%$ of the LMC observable population and $1\%$ of the MW observable population begin RLOF shortly after the formation of the BH. A further $43\%$ and $30\%$, respectively, evolve through tides before a later RLOF episode, while the remaining $55\%$ and $69\%$ are shaped by tides alone during the observable phase. Approximately $45\%$ of the observable LMC population therefore experiences a second RLOF episode, compared with $31\%$ in the MW. The larger tides-only fraction at MW metallicity is consistent with stronger winds, which remove mass and widen the orbit and so make Roche-lobe filling less likely during the OB+BH phase \citep{Vink2001}. Differences in stellar structure and SFR weighting also contribute. These fractions describe evolutionary histories and do not correspond to an X-ray-bright fraction, since no luminosity classification is applied.


\begin{deluxetable}{lrr}
\tablewidth{0.87\columnwidth}
\tablecaption{Post-collapse interaction channels in the observable population of the overall best-fitting model. Percentages are population weighted and rounded.\label{tab:channels}}
\tablehead{\colhead{Channel} & \colhead{LMC} & \colhead{MW}}
\startdata
RLOF starts shortly after BH formation & $2\%$ & $1\%$ \\
Tides followed by later RLOF & $43\%$ & $30\%$ \\
Tides without post-collapse RLOF & $55\%$ & $69\%$
\enddata
\end{deluxetable}

Within a given system, a larger residual eccentricity generally indicates an observation closer to BH formation. At later times, tides and/or additional episodes of mass transfer might lead to circularization. Across the population, however, systems differ in separation, post-collapse eccentricity, and stellar structure, so the present eccentricity is not a unique measure of the time elapsed since collapse, nor of the kick the BH received.

\subsection{Mass-transfer efficiency}
\label{subsec:discussion-mt}

Both preferred models adopt $f_{\rm MT}=0.6$, and the sequence above explains why an intermediate value is favored. The first interaction must produce a sufficiently massive companion and, at the same time, a binary compact enough to survive the natal kick. Because the grid samples only $f_{\rm MT}=0.2$, $0.6$, and $1.0$, the result is a preference for moderately non-conservative transfer among the explored alternatives, not a measurement of a universal efficiency.

At $f_{\rm MT}=0.2$, most of the transferred mass leaves the system. For isotropic re-emission and circumbinary loss, the expelled mass removes enough orbital angular momentum that the orbit contracts more and the pre-collapse binaries are more tightly bound. In representative comparisons, these models predict approximately twice as many observable systems with a preference for shorter orbital periods. 
Their principal shortcoming is the companion mass: inefficient accretion leaves the OB stars less massive than the observed companions. The period and mass constraints therefore pull the efficiency in opposite directions. With \citetalias{Sana2012}, the best $f_{\rm MT}=0.2$ models are consistent with all five systems but exceed the 30~Doradus number-count constraint.

Conservative transfer has the opposite effect. It increases the companion mass but removes the mass loss that keeps the orbit contracting; after mass-ratio reversal the orbit widens, the predicted periods shift upward, and the wider pre-collapse binaries are more easily disrupted. In representative comparisons, the observable count decreases by approximately a factor of two. This lower count allows conservative models with recycling to satisfy the number-count constraint for \citetalias{Moe_DiStefano2017} and \citetalias{Sana13}. For \citetalias{Sana13}, a conservative model even ranks highest, plausibly because \citetalias{Sana13} favors less massive initial secondaries, which require more accretion to reach the observed companion masses. These trends refer to the explored models only, because the orbital response also depends on the angular-momentum treatment. The intermediate efficiency permits substantial companion growth while retaining enough contraction for survival.

Some tension in companion mass remains for the preferred models. Only about $20\%$ of the observable LMC systems have $M_{\star}>30\,\msun$, whereas two of the three LMC companions exceed this mass. Adopting the evolutionary mass of approximately $53\,\msun$ for VFTS~812 \citep{Deshmukh2026} would increase this tension relative to the adopted spectroscopic mass of $40\,\msun$. Other post-interaction systems also point to substantial accretion: Be stars with stripped companions require efficiencies of order $50\%$ \citep{Lechien2025,Bao2025}, and \citet{Deshmukh2026} favor a rejuvenated mass gainer with a BH companion for VFTS~812. A finer efficiency grid, possibly with mass-dependent efficiencies \citep{Schurmann2025}, and a treatment of measurement uncertainties are needed to determine whether the remaining discrepancy can be removed within the same formation channel.

\subsection{Angular-momentum loss and feedback}
\label{subsec:discussion-am}

The angular-momentum treatment is the least 
constrained ingredient. The highest-likelihood model combines isotropic re-emission with elimination of the surplus accretor angular momentum, whereas the overall best-fitting model combines circumbinary-ring loss with recycling of that surplus angular momentum to the orbit. These two combinations are also the two highest-ranked models within both \citetalias{Sana2012} and \citetalias{Moe_DiStefano2017}, in opposite order (see Section~\ref{subsec:model-classification}), so their near equivalence does not arise from a particular initial condition.

The two ingredients act on the orbital angular momentum in opposite directions. Circumbinary loss removes more angular momentum per unit expelled mass than isotropic re-emission and therefore drives stronger contraction, but recycling returns part of the surplus accretor spin to the orbit and offsets part of this contraction. Isotropic re-emission is a weaker sink, but with the elimination of surplus angular momentum there is no compensating torque. Integrated over the mass-transfer episode, a strong sink with positive feedback and a weaker sink without feedback can produce similar pre-collapse separations, and therefore similar survival probabilities and post-collapse orbits. The observations thus constrain the net orbital response to mass transfer rather than the individual loss geometry or feedback efficiency.

Both ingredients are physically motivated. Hydrodynamical calculations of rapid mass transfer find gas escaping through the outer Lagrange points into circumbinary outflows with high specific angular momentum \citep{Scherbak2025}. Accretion-disk models allow angular momentum to be transported outward from a star near critical rotation \citep{Paczynski1991,Popham1991}, and tidal torques on an outer disk or outflows can return it to the orbit \citep{Papaloizou1977,Munoz2019,Munoz2020,Dittmann2022,Wang2022,Lai2023}. These studies support the ingredients but do not calibrate either simplified prescription quantitatively. Because both limits keep the accretor near critical rotation in our treatment, the rotation of the OB stars does not distinguish them. The degeneracy could instead be broken by direct evidence of circumbinary material, by the orbits of post-interaction binaries observed before collapse, such as OB stars with stripped companions, which record the response to mass transfer without the perturbation of a kick, or by a joint fit to populations that require a different net orbital response, such as BeXRBs (see Section~\ref{subsec:bexrb-comparison}) or \textit{Gaia} BH binaries \citep{Mapelli2026}.

\subsection{The contribution of common-envelope survivors}
\label{subsec:discussion-ce}

The highest-ranked model of each set of initial conditions has $\alpha_{\rm CE}=10^{-20}$: stable transfer alone can produce the observed systems, and adding CE survivors worsens the agreement. In representative comparisons, allowing envelope ejection with $\alpha_{\rm CE}=1$ or $5$ increases the number of observable OB+BHs by approximately a factor of three, produces an excess of systems near $P_{\rm orb}\simeq3$~d, and shifts the OB-star masses downward.

These changes follow from the energetics of envelope ejection. A surviving binary emerges at a much shorter separation because orbital energy has been used to unbind the envelope \citep{Ivanova2013}, and its companion gains little mass during the short CE phase. CE survivors therefore reach very compact orbits without the companion growth provided by prolonged stable transfer, reinforcing the short-period and low-companion-mass components that already limit the agreement with the five systems. Both the binary properties and the number of observable systems therefore disfavor a substantial contribution from CE survivors. A small contribution from CE survivors is also consistent with detailed models suggesting that massive donors with radiative envelopes are too tightly bound to eject a CE successfully \citep{Klencki2021}.

This result concerns the contribution of CE survivors under the adopted stability criterion. A different boundary between stable transfer and CE evolution would change both which progenitors transfer mass stably and how many systems are produced, so the preferred $\alpha_{\rm CE}$ is not a measurement of a universally small ejection efficiency. Nor does it exclude a CE later in the evolution, once the OB star expands beyond the phase studied here.

\subsection{BH natal kicks and present-day eccentricities}
\label{subsec:discussion-kicks}

No model with fallback-reduced natal kicks (DM25fb) passes all our statistical tests. 
In the explored models, these kicks have two connected consequences. They disrupt fewer binaries, increasing the observable population by approximately a factor of two in representative comparisons, and they leave smaller post-collapse eccentricities, because BH formation in the rapid supernova prescription involves substantial fallback. Tides then circularize many of the surviving compact orbits. The resulting populations are too concentrated toward circular orbits to contain the eccentric candidates together with the nearly circular confirmed systems. The number of observable systems points in the same direction and does not rely on the eccentric candidates: even with DM25 kicks, most models exceed the 30~Doradus number-count constraint (see Section~\ref{subsec:model-classification}), and fallback-reduced or negligible kicks, which disrupt fewer binaries, would increase this excess. The constraint would become tighter still if VFTS~812 were not a genuine OB+BH binary.

In contrast, natal kicks from DM25 broaden the post-collapse eccentricity distribution and remove more binaries through disruption. Section~\ref{subsec:orbital-evolution} explains why their survivors nevertheless include nearly circular systems: compact pre-collapse orbits survive kicks of a few hundred $\kms$, and tides, sometimes assisted by a new RLOF episode, can subsequently erase the eccentricity. The present eccentricity must therefore be interpreted together with the post-collapse stellar and orbital evolution, not as a direct record of the natal kick. This conclusion is conditional on the adopted tidal prescription and on the candidate identifications. Because the BH masses of the two candidates are marginalized over (see Section~\ref{subsec:statistics}), lower BH masses would not by themselves change this preference, which would instead weaken if either candidate turned out not to host a BH. The dependence on the tidal prescription is discussed in Section~\ref{subsec:caveats}. Applying a distribution inferred for isolated NSs directly to BHs also neglects any possible dependence on compact-object mass and explosion mechanism \citep{Janka2013,MandelMuller2020}. Kinematic studies of BH X-ray binaries suggest a wide range of BH kicks \citep{Atri2019,Nagarajan2025}, so the preference for the DM25 distribution over its fallback-reduced version constrains only the effective kicks of BHs that end up in OB+BH binaries, within the two explored prescriptions.

Independent constraints on individual systems complement this population-level result. For VFTS~243, the underfilled Roche lobe and asynchronous rotation of the OB star support weak post-collapse tidal evolution in detailed analyses \citep{Shenar2022}, and including the systemic kinematics, \citet{VignaGomez2024} favor a natal kick below approximately $10\,\kms$ at $68\%$ confidence. The O star rotates with an equatorial velocity of about 180--300\,\kms, well above the synchronous value of about 50\,\kms\ \citep{Shenar2022}. Because tides synchronize the stellar spin faster than they circularize the orbit, this super-synchronous rotation argues against significant tidal circularization after BH formation. For Cygnus~X-1, the kinematics of the system relative to its parent association indicate that the BH formed with little ejected mass and a kick of at most about $77\,\kms$ at $95\%$ confidence \citep{Mirabel2003,Wong2012}. Systemic velocities, stellar radii, and spins are not considered in our 4-dimensional comparison. Our synthetic analogues of both systems acquire substantial post-collapse eccentricities (see Figure~\ref{fig:representative-tracks}), and that of VFTS~243 circularizes only after its OB star has expanded. This tidal pathway is therefore disfavored for the observed system, for which a small natal kick \citep{Shenar2022,VignaGomez2024} provides a more natural explanation of the nearly circular orbit. 
The population-level preference for DM25 kicks does not imply that every observed BH received a large kick; it indicates that, of the two explored prescriptions, only the stronger kicks produce enough eccentric systems in the observable population as a whole.

Our main result is therefore not that every BH receives a strong kick, but that low natal kicks are not required, in general, to explain circular OB+BH binaries, and that a population in which most BHs receive weak kicks is disfavored by both the eccentric candidates and the number of observable systems. The independent evidence for small kicks in VFTS~243 and Cygnus~X-1 instead suggests a broad or mixed natal-kick distribution. For example, a bimodal law such as that proposed by \citet{Shariat2026} for NSs (see Section~\ref{subsec:bexrb-comparison}), with a minority of nearly zero kicks and a pulsar-like majority, could account for systems such as VFTS~243 and Cygnus~X-1 while retaining the eccentric component. Weakly kicked binaries survive more easily, and our overall best-fitting model already predicts about four observable systems in 30~Doradus (see Table~\ref{tab:preferred-models}), close to the constraint of Equation~(\ref{eq:count-cut}); the low-kick component would therefore have to remain a minority, unless other ingredients reduce the predicted number. A kick that depends on BH mass or on the explosion mechanism beyond the fallback scaling tested here is another possibility \citep{Janka2013,MandelMuller2020,DashwoodBrown2026}. Testing such distributions requires extending the grid and is left to future work.

\subsection{Comparison with earlier OB+BH predictions and constraints, and the SMC population}
\label{subsec:previous-work}

The fiducial LMC population of \citet{Langer2020} was computed with detailed \mesa binary models for initial primaries of approximately $10$--$40\,\msun$. BHs formed when the final helium-core mass exceeded $6.6\,\msun$, with no natal kick, and CE phases were assumed to produce a stellar merger. Their expectation of roughly $120$ OB+BH binaries in the LMC is about $6.4$ times our observable count of $18.69$, but only about $2.2$ times our intrinsic count of $54.49$ (see Appendix~\ref{app:intrinsic}), which is the appropriate comparison because their number does not include selection cuts. The remaining difference cannot be attributed to natal kicks alone, because the two calculations also differ in BH masses, mass-transfer physics, SFR weighting, and normalization. Moreover, about two-thirds of our observable population originates from primaries above $40\,\msun$ (see Figure~\ref{fig:progenitors}), above the mass range of their grid.

\begin{figure}[!t]
\centering
\includegraphics[width=\columnwidth]{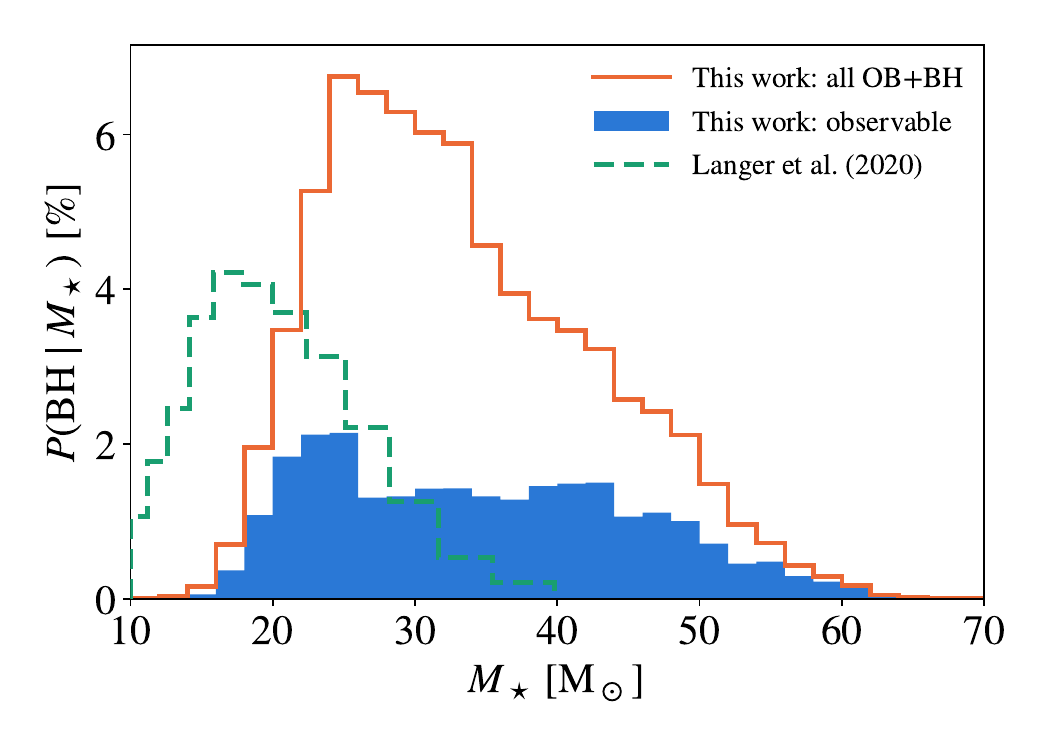}
\caption{Percentage of OB stars in binaries that have a BH companion, $P({\rm BH}\,|\,M_\star)$, as a function of OB-star mass, for the LMC population of the overall best-fitting model. The orange line includes all OB+BH binaries (see Section~\ref{subsubsec:selection}), and the blue histogram only the observable ones, which also satisfy the selection cuts of Equation~\eqref{eq:selection}. The green dashed histogram shows the prediction of \citet{Langer2020} for their complete LMC population, summed over all formation channels (their Fig.~11); their models cover $M_\star\simeq10$--$40\,\msun$ and assume that all OB stars are in binaries. Numerator and denominator use the same evolutionary and SFR weights; the denominator contains binaries with any companion type and excludes single stars.}
\label{fig:companion-fraction}
\end{figure}

Figure~\ref{fig:companion-fraction} provides a complementary diagnostic: the population-weighted fraction of OB stars in binaries that have a BH companion, $P({\rm BH}\,|\,M_\star)$, as a function of OB-star mass, in the LMC for the overall best-fitting model. We compute it both for all OB+BH binaries, classified as in Section~\ref{subsubsec:selection}, and for the observable ones, which also satisfy the cuts of Equation~\eqref{eq:selection}. For the observable population, the fraction is below $0.4\%$ for $M_\star\lesssim 18\,\msun$, peaks at about $2.1\%$ between $22$ and $26\,\msun$, remains at $1.3$--$1.5\%$ between about $26$ and $44\,\msun$, and declines below $0.5\%$ above about $52\,\msun$. The fraction for all OB+BH binaries is larger at every mass: it is below $0.2\%$ for $M_\star\lesssim16\,\msun$, rises steeply to about $6.8\%$ at $24$--$26\,\msun$, remains above $5.8\%$ up to about $34\,\msun$, and falls below $1\%$ above about $52\,\msun$. The selection cuts therefore retain only about $20$--$30\%$ of the OB+BH binaries with $24\lesssim M_\star/\msun\lesssim36$, compared with about $40$--$55\%$ near $20$ and $45\,\msun$. This suppression is consistent with the mass-ratio and radial-velocity cuts, which both disfavor OB stars much more massive than their companion: with most LMC BHs at $8$--$10\,\msun$ (see Section~\ref{subsec:with-count}), the mass-ratio cut removes OB stars above about $25$--$30\,\msun$ paired with such BHs.

Equivalent figures for the MW and the SMC are shown in Appendix~\ref{app:companion-fraction}: the selection cuts suppress the fraction in a similar way, and the intrinsic fraction increases toward lower metallicity, with peaks of about $3.7\%$ in the MW and $7.8\%$ in the SMC.


Figure~\ref{fig:companion-fraction} also shows the corresponding prediction of \citet[their Fig.~11]{Langer2020}, summed over all formation channels. Both curves refer to LMC metallicity and to OB stars in binaries, since \citet{Langer2020} assume that all OB stars are born in binaries, and neither includes selection effects; the comparison should therefore be made with our fraction for all OB+BH binaries rather than with the observable one. The two predictions differ mainly in their mass dependence. The fraction of \citet{Langer2020} is already about $1\%$ at $10$--$11\,\msun$, peaks at about $4.2\%$ at $16$--$18\,\msun$, and decreases to about $0.2\%$ at the upper end of their grid, near $40\,\msun$. Ours is below $0.2\%$ for $M_\star\lesssim16\,\msun$, exceeds theirs above about $21\,\msun$, and peaks at about $6.8\%$ near $25\,\msun$, with a tail extending to about $60\,\msun$. This shift reflects the more massive progenitors of our population, which, as for the observable systems, mostly originate from primaries above the $40\,\msun$ limit of their grid (see Figure~\ref{fig:progenitors}), and the substantial accretion implied by $f_{\rm MT}=0.6$, which grows the companions before BH formation (see Section~\ref{subsec:discussion-mt}). The two models therefore predict BH companions around different OB stars: mostly around stars of $15$--$20\,\msun$ according to \citet{Langer2020}, and mostly around stars above $20\,\msun$ according to our model.

Empirically, \citet{MullerHorn2026} used multi-epoch SDSS-V spectroscopy to constrain the fraction of Galactic OB stars of at least $10\,\msun$ with a BH companion at $P_{\rm orb}\lesssim3$~yr, finding at most about $3\%$ at $95\%$ credibility. This limit approaches, but does not exclude, the approximately $2.5\%$ they derived from the models of \citet{Langer2020} for the masses of their sample. For a steep mass function, such an average is dominated by stars of $10$--$20\,\msun$, where our intrinsic fraction is small. The corresponding fraction among all OB stars would be lower still, because our denominator excludes single stars. Our model therefore lies well below their limit, and a limit about two times tighter could begin to distinguish it from the expectation based on \citet{Langer2020}. A quantitative comparison must also account for the Galactic metallicity of their sample and for their period range and detection probabilities, which we discuss in Section~\ref{subsec:caveats}.

For the SMC, \citet{Schurmann2025} used rapid population synthesis with a mass-dependent transfer efficiency and isotropic re-emission. Their model without BH kicks predicts approximately $140$ OB+BH systems, about $100$ of them with periods below $20$~d, and uniformly distributed kicks between $0$ and $200\,\kms$ reduce the total to approximately $85$. Our observable SMC expectation of $6.52$ is much smaller, with stellar classification, selection effects, SFR, remnant masses, and kicks all contributing to the difference. A more direct physical contrast concerns eccentricities. Their calculation assigns the orbit at collapse without following subsequent tidal circularization, so their population without kicks retains eccentricities of about $0.05$--$0.2$ from collapse-associated mass loss, and the authors note that close binaries may circularize later. Following this later evolution explicitly is central to our interpretation of both circular and eccentric systems.

\begin{figure*}[!htbp]
\centering
\includegraphics[width=0.91\textwidth,height=0.82\textheight,keepaspectratio]{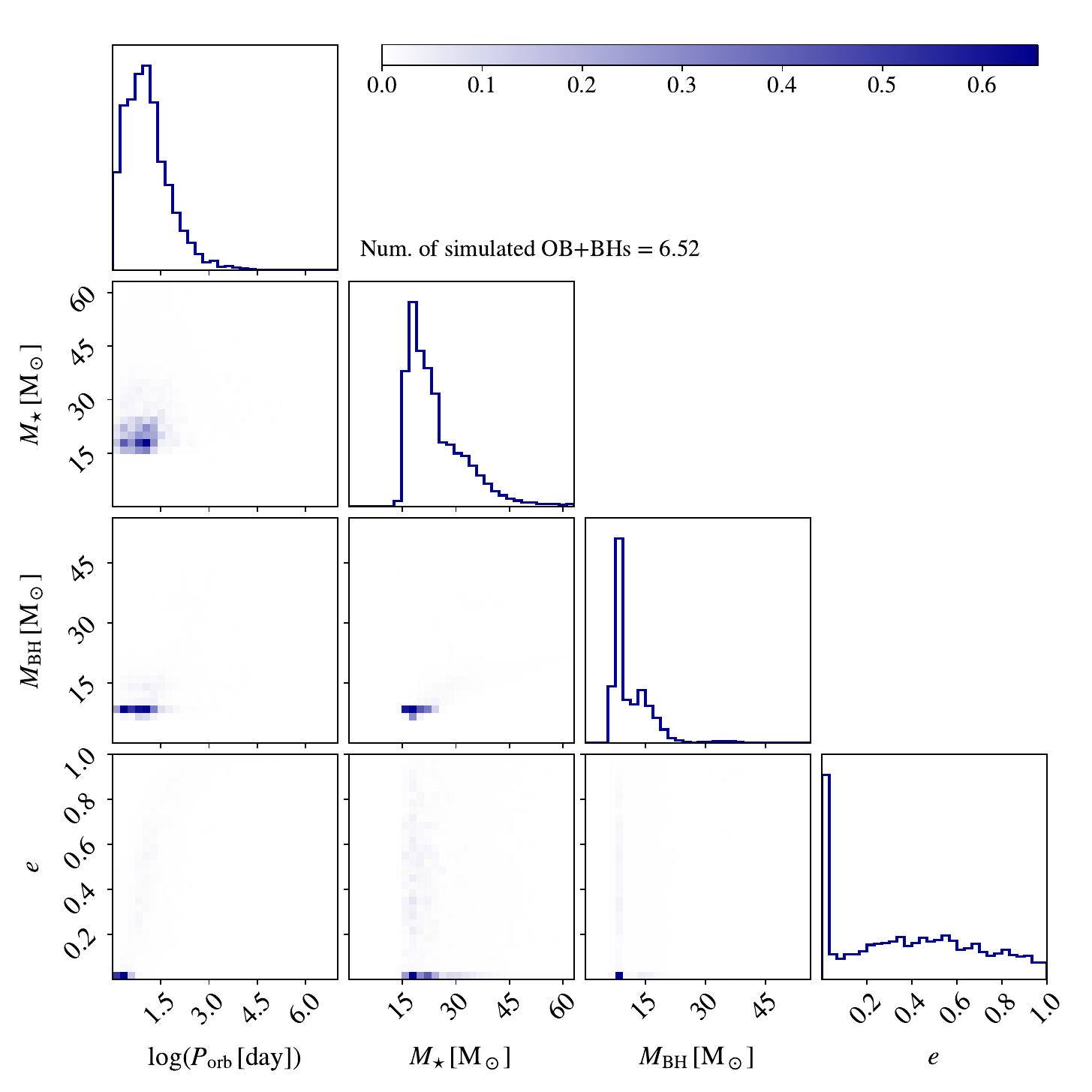}
\caption{Predicted observable SMC population of the overall best-fitting model, for $Z=0.0035$ and the star-formation history of \citet{Rubele2015}. Plot conventions follow Figures~\ref{fig:count-mw} and \ref{fig:count-lmc}; no observed systems are shown. The expected number of observable systems is $6.52$.}
\label{fig:count-smc}
\end{figure*}

Figure~\ref{fig:count-smc} shows the observable SMC population predicted by the overall best-fitting model, for $Z=0.0035$ and the star-formation history of \citet{Rubele2015}. The model was selected with the MW and LMC systems, and no observed SMC system contributes to the ranking, so the figure is a prediction rather than a fit. It expects $6.52$ systems after the mass, radial-velocity, and mass-ratio cuts of Equation~\eqref{eq:selection}, about a third of the LMC expectation. Its distributions continue the trend from the MW to the LMC: the median period decreases from about $43$~d in the MW and $20$~d in the LMC to about $10$~d in the SMC, and the fraction of systems with $e>0.4$ from about $70\%$ and $57\%$ to $50\%$, while nearly circular systems make up about $19\%$ of the population, compared with $9\%$ and $17\%$. This trend is consistent with weaker wind-driven widening of the orbits at lower metallicity (see Section~\ref{subsec:orbital-evolution}), although differences in stellar structure and star-formation history also contribute. The OB-star and BH masses resemble those of the LMC population, with medians of about $22$ and $9\,\msun$. This prediction refers to a population satisfying the simplified cuts, not to a specific survey: a comparison with the multi-epoch spectroscopic survey BLOeM \citep{Shenar2024} or with future samples requires their observing strategies and selection to be modeled explicitly, for which the intrinsic SMC population of Appendix~\ref{app:intrinsic} provides the starting point. Because the SMC has the lowest metallicity considered, this prediction is also the most sensitive to our assumption that the interaction physics does not depend on metallicity (see Section~\ref{subsec:weights}).

\subsection{Comparison with Be X-ray binaries}
\label{subsec:bexrb-comparison}

Our SMC BeXRB analysis \citepalias{Lopez2026} probes the same first interaction at lower progenitor masses. Both populations are observed after the initially more massive star has transferred mass and formed a compact object, while its companion retains the imprint of accretion. The preferred models of both studies share stable, moderately non-conservative first mass transfer with $f_{\rm MT}=0.6$. This constraint arises from different observables. In BeXRBs, optical magnitudes constrain the mass gained by the Be star, while the period distribution requires net orbital widening; in OB+BH binaries, the companion masses require substantial growth, while the short periods and survival at BH formation require contraction. Agreement on the same intermediate sampled mass-transfer efficiency is therefore informative, although the two populations were fitted separately rather than jointly with one common model.

The progenitors differ. Observable BeXRBs arise mainly from $M_{1,\rm ini}\simeq10$--$20\,\msun$, initial periods near $5$~d, and initial mass ratios peaking near $3.5$ \citepalias{Lopez2026}, whereas the OB+BH progenitors have $M_{1,\rm ini}\simeq25$--$100\,\msun$ and initial periods of tens to hundreds of days (see Figure~\ref{fig:progenitors}). Both overall best-fitting models use \citetalias{Sana2012} initial conditions, so these differences arise from remnant formation, interaction, survival, and selection effects rather than from the assumed birth distributions. They are also not caused by the different maximum initial periods of the two analyses (see Section~\ref{subsubsec:initial-conditions}).

The required orbital evolution also differs. In the preferred BeXRB population, the period distribution shifts from about $5$~d at birth to about $20$~d in the observed phase, which favors isotropic re-emission with recycling of the surplus accretor angular momentum, while circumbinary loss contracts those orbits too much. OB+BH progenitors must instead tighten substantially before collapse, which can be achieved either by circumbinary loss partly offset by recycling or by weaker isotropic loss without it. Neither population requires an extreme net response: BeXRB progenitors must avoid excessive contraction, and OB+BH progenitors must contract enough to survive collapse without being driven to merger. 

The kick constraints are similarly conditional. Approximately $80\%$ of NSs in the preferred BeXRB model receive effective kicks below $100\,\kms$, whereas more than $80\%$ of BHs in the observable OB+BH population received larger kicks (Section~\ref{subsec:kick-results}). The BeXRB prescription scales kicks with the ratio of ejected to remnant mass \citep{Giacobbo_Mapelli2020}, so heavily stripped NS progenitors receive small kicks \citep{Tauris2015}; the two results do not establish a general ordering of BH and NS kicks. Indeed, \citet{Shariat2026} showed that a single bimodal kick law can account for isolated pulsars and for \textit{Gaia} NS and Be+NS binaries. In their model, about $13\%$ of NSs receive kicks with a median of about $6.5\,\kms$, while the rest follow a pulsar-constrained lognormal distribution nearly identical to the one we adopt for BHs. The low-kick minority nevertheless produces most of the \textit{Gaia} NS binaries and about half of the Be+NS binaries, because only small kicks preserve their wide pre-collapse orbits. Small kicks among NSs in surviving binaries therefore need not imply weaker natal kicks than those of BHs: the compact and massive pre-collapse OB+BH binaries survive kicks of a few hundred $\kms$ (see Section~\ref{subsec:orbital-evolution}), whereas wider and less massive NS progenitor binaries retain mainly the low-kick component. From the peculiar velocities of 68 accreting binaries, \citet{DashwoodBrown2026} find formally indistinguishable natal-kick distributions for BHs and NSs in binaries, described by a broad Gamma distribution with a mean of about 130\,\kms, and, unless selection effects mask real differences, evidence for BH kicks beyond a simple fallback scaling, in line with our disfavoring of DM25fb kicks.

Finally, the two studies constrain the stability of the first mass transfer in different ways. In the BeXRB analysis, where the RLOF-stability criterion was varied, the observed counts favor a permissive criterion, in which mass transfer remains stable over a broader range of donor-to-accretor mass ratios \citepalias{Lopez2026}. In the OB+BH grid, the criterion is instead fixed: transfer from main-sequence and Hertzsprung-gap donors is always stable, and transfer from more evolved donors only below a critical mass ratio (see Section~\ref{subsubsec:stability-tides}). The OB+BH observations therefore constrain only the fate of binaries that become unstable: the preferred models remove CE survivors through mergers, so the observed systems are produced by stable mass transfer alone (see Section~\ref{subsec:discussion-ce}). This result does not locate the stability boundary, and it is compatible with stable mass transfer extending over a broader range of mass ratios than assumed here, as favored for the less massive BeXRB progenitors. In that case, some progenitors that enter a CE and merge in our models would instead transfer mass stably and join the favored channel, changing both the predicted properties and the number of observable systems.

\subsection{Selection effects and remaining uncertainties}
\label{subsec:caveats}


The adopted observational sample combines systems discovered with different strategies and includes two candidates whose eccentricities drive the natal kick constraint. Earlier dormant OB+BH claims have been revised \citep{Bodensteiner2020,ElBadry2021}, and the adopted component masses also depend on the analysis: published BH masses for Cygnus~X-1 range from about $13$ to $21\,\msun$ \citep{Orosz2011,MillerJones2021,Ramachandran2025}, and the spectroscopic and evolutionary masses of the OB star in VFTS~812 differ by about $13\,\msun$ \citep{Shenar2022b,Deshmukh2026}. Revised identifications or masses could change the preferred models. We use central values; propagating the measurement uncertainties and using the candidate mass limits as truncations of the BH-mass distribution, rather than marginalizing over it, would increase the information extracted from each system.

The number-count constraint in 30~Doradus depends on the effective completeness of the 30~Doradus census and on the simplified selection cuts, and its $20\%$ uncertainty describes the model expectation without Poisson fluctuations in the observed count. A survey-specific forward calculation, including cadence, baseline, and spectroscopic detectability, is needed before the count can provide a more precise constraint; the intrinsic populations of Appendix~\ref{app:intrinsic} are the appropriate input for such calculations. In the MW, incompleteness restricts the predicted abundance to an order-of-magnitude comparison. Selection effects may also explain why eccentric systems at periods of tens of days, which dominate the synthetic populations, underrepresented in the observed sample. Alternatively, the models may produce too many wide eccentric survivors. Long-baseline radial-velocity monitoring can distinguish these possibilities. \textit{Gaia} DR4 astrometry provides a complementary test at longer periods, where tides are too weak to circularize the orbit and the eccentricity retains the imprint of BH formation. In the intrinsic MW population of the overall best-fitting model (see Figure~\ref{fig:intrinsic-mw}), about $45\%$ of the systems have periods of $55$--$1600$~d, and most of these have $e>0.4$, and the \textit{Gaia} DR4 candidates of \citet{janssens2026candidatesobbh} lie in this period range. Once these candidates are confirmed and their astrometric selection is modeled, their eccentricities will test this prediction: a predominance of modest eccentricities would indicate weaker natal kicks and smaller mass loss at collapse, at least for part of the BH population, than in our preferred models.

The comparison with the empirical limit of \citet{MullerHorn2026} in Section~\ref{subsec:previous-work} is subject to similar selection issues and should be regarded as indicative. First, their sample is Galactic, so the relevant prediction is the MW fraction of our model (see Appendix~\ref{app:companion-fraction}), which is about half the LMC fraction when averaged over the mass function and depends on our treatment of the Galactic metallicity and star-formation history (see Section~\ref{subsec:weights}). Second, their limit refers to BH companions with $P_{\rm orb}\lesssim3$~yr, whereas our intrinsic population is not restricted in period; imposing this restriction would lower our predicted fraction, as would including single stars in the denominator. Third, their detection probabilities assume circular orbits without natal kicks, periods drawn from the distribution of \citet{Langer2020}, which peaks near $180$~d, and BH masses of $6.6$--$20\,\msun$, whereas our models predict mostly eccentric systems at periods of tens of days. These differences act in opposite directions: in their own tests, eccentric orbits raise the limit from about $3.2\%$ to $3.7\%$, while shorter periods and heavier BHs increase the radial-velocity amplitude and make BH companions easier to detect. Fourth, their variability criterion, a radial-velocity difference of more than $50\,\kms$ between epochs, is not equivalent to our cut $K_\star>50\,\kms$: with a median of three epochs over about two months, many systems with $K_\star>50\,\kms$ are not observed near their velocity extremes, whereas well-sampled systems can pass with $K_\star$ down to $25\,\kms$. Finally, their limit is set mainly by the number of variable stars whose companions could be classified decisively.

Wind stripping, core growth, BH masses, radius evolution, and circularization depend on the adopted tracks, remnant prescription, and tidal treatment, while interaction stability is fixed in this grid. Varying these ingredients would test whether the preferred transfer and kick combinations remain consistent across metallicities. 

The tidal treatment is particularly important for the kick constraint. We use the dynamical-tide prescription of \citet{Hurley2002}, which fits the tidal coefficient $E_2$ as a function of mass to the zero-age main-sequence models of \citet{Zahn1977}. Alternative calibrations of $E_2$ change the synchronization and circularization timescales by up to an order of magnitude, and at later main-sequence stages the prescription of \citet{Hurley2002} circularizes orbits faster than those of \citet{Yoon2010} and \citet{Qin2018} \citep[][their Supplementary Fig.~11]{Shenar2022}. \citet{Kushnir2017} also showed that such fits are often applied outside their range of validity, and re-expressed the tidal torque in terms of the properties of the convective core. Weaker tides would leave fewer nearly circular systems, especially among X-ray-quiet binaries with underfilled Roche lobes such as VFTS~243, whose synthetic analogue circularizes only late (see Section~\ref{subsec:orbital-evolution}), and would increase the fraction of circular systems that require small kicks. They would also leave more eccentric systems in the DM25fb populations, so the preference for DM25 kicks should be revisited with alternative tidal prescriptions.

Systemic velocities offer a complementary test that tides do not affect: circularization erases the eccentricity imparted at collapse but not the recoil of the center of mass. Comparing the predicted systemic velocities of the synthetic analogues of VFTS~243 and Cygnus~X-1, together with their stellar radii and rotation at the phases that match the observed orbits, with the measured kinematics of these systems would test the tidal pathway directly. More generally, the peculiar velocities of compact-object binaries \citep{Zhao2023,Nuchvanichakul2025} and the empirical Gamma distribution of natal kicks inferred from them \citep{DashwoodBrown2026} could be compared with, or adopted in, our models, keeping in mind that the systemic velocity depends non-linearly on the natal kick and that the samples are subject to different selection effects.

The observable systems must also be followed through the second compact-object formation before the OB+BH population can be connected quantitatively to binary BHs and their mergers, which are shaped by stable mass transfer, common envelope evolution, and the natal kicks \citep{vandenHeuvel2017,Marchant2021,Picco2024,VivancoCadiz2026}.

\section{Summary and conclusions}
\label{sec:conclusions}

We have used \sevn population synthesis to test which combinations of mass-transfer efficiency, angular-momentum loss and feedback, common-envelope (CE) ejection, and BH natal kicks reproduce the observed OB+BH binaries, for three sets of initial binary conditions and with the metallicities and star-formation histories of the MW, the LMC and its 30~Doradus subregion, and the SMC. Each model was required to be consistent with each of five confirmed or candidate MW and LMC systems in the joint space of orbital period, component masses, and eccentricity, after approximate spectroscopic selection cuts. Consistent models were ranked by their combined likelihood, without and with the number-count constraint in 30~Doradus. Our main conclusions are as follows.

\begin{enumerate}[leftmargin=*,itemsep=2pt]
\item Our OB+BH simulations indicate a strong preference for models in which the BH natal kicks are drawn from the same observed distribution as Galactic young pulsars \citep{Disberg2025}. None of the models with fallback-reduced natal kicks passes all five consistency tests, because they produce populations too concentrated toward circular orbits to explain the eccentric candidates. They would also roughly double the number of observable systems, whereas most DM25 models already exceed the 30~Doradus number-count constraint. 
This result goes in the same direction as previous models of binary BH mergers \citep{Sgalletta2024,Boco2026} and dormant \textit{Gaia} BHs and NSs \citep{Mapelli2026,Shariat2026}.
For strong natal kicks, tides, assisted in some systems by renewed mass transfer, can produce circular OB+BH systems with orbital properties similar to those of LMC~X-1 and Cygnus~X-1, so low natal kicks are not required, in general, to explain circular orbits. Independent constraints from rotation and kinematics nevertheless favor small kicks for VFTS~243 and Cygnus~X-1 \citep{Mirabel2003,Shenar2022,VignaGomez2024}. Together, these results suggest a broad or mixed natal-kick distribution, in which a minority of weakly kicked BHs coexists with a strongly kicked majority that produces the eccentric systems and keeps the predicted number of systems compatible with the 30~Doradus census.

\item The observed systems are best reproduced by stable, moderately non-conservative first mass transfer. Both preferred models adopt $f_{\rm MT}=0.6$, the intermediate value among those sampled, together with $\alpha_{\rm CE}=10^{-20}$. 
This efficiency allows the secondary to grow into a massive OB star while the orbit contracts enough to survive the natal kick; lower efficiencies produce too-light companions, whereas conservative transfer leaves wider, more easily disrupted pre-collapse binaries. The observed companions nevertheless lie on the high-mass side of the predicted distributions.

\item CE survivors are neither required nor favored. Allowing envelope ejection adds compact systems with low-mass companions, which worsens the agreement. This result is conditional on the adopted stability criterion and is not a measurement of the CE ejection efficiency.


\item Post-collapse evolution shapes the observed eccentricities. The observable populations of simulated OB+BHs consist of two subpopulations: (i) a subpopulation of nearly circular systems with periods of a few days, and (ii) a dominant subpopulation of systems with high eccentricity and an orbital period of several tens of days. Tides can damp the orbital eccentricity produced by the natal kick, so nearly circular orbits do not require negligible kicks. Moreover, approximately $45\%$ of the observable LMC systems and $31\%$ of the MW systems undergo a second RLOF phase, which also contributes to orbit circularization.

The present eccentricity is therefore not a direct measure of the natal kick. This interpretation depends on the uncertain efficiency of tides in massive main-sequence stars (see Section~\ref{subsec:caveats}).

\item The angular-momentum 
treatment is the least constrained ingredient, because different loss and feedback combinations are degenerate. Circumbinary-ring loss partly offset by recycling of the surplus accretor spin angular momentum and isotropic re-emission without such recycling are the two highest-ranked combinations for both the \citetalias{Sana2012} and \citetalias{Moe_DiStefano2017} initial conditions. The observations constrain the net orbital response to mass transfer more strongly than either mechanism.

\item The predicted abundances depend on the adopted constraints. The highest-likelihood model, preferred when the 30~Doradus number-count constraint is not imposed, predicts approximately $153$ observable MW systems, $45$ in the LMC, and $9$ in 30~Doradus, the last exceeding the local number-count constraint. The overall best-fitting model predicts approximately $68$, $19$, and $4$, together with $7$ in the SMC. The MW numbers are order-of-magnitude predictions because the observed census is incomplete. Intrinsically, about $6$--$7\%$ of LMC OB stars in binaries with $24$--$34\,\msun$ have a BH companion in the overall best-fitting model, and about $1.5\%$ of observable LMC OB stars in binaries have a BH companion. These fractions increase toward lower metallicity.

\item Combined with our SMC BeXRB analysis \citepalias{Lopez2026}, the results support a common evolutionary pathway for OB+BHs and BeXRBs: a first stable mass-transfer channel with an intermediate efficiency. 
The two populations require opposite net orbital responses, widening for BeXRBs and contraction for OB+BH binaries, and the OB+BH results are compatible with the broad range of stable mass transfer favored by BeXRBs.
\end{enumerate}

These conclusions can be tested with larger samples of dynamically characterized OB+BH binaries. \textit{Gaia} DR4 is opening the long-period regime, with a first catalogue of OB+BH candidates at periods of months to years identified astrometrically \citep{janssens2026candidatesobbh}. At these periods tides are too weak to circularize the orbit during the main-sequence lifetime of the OB star (see Section~\ref{subsubsec:post-collapse}), so their eccentricities retain the imprint of BH formation and, once the candidates are confirmed, will directly test the natal kicks and pre-collapse orbits inferred here. The comparison developed in this work, with the cuts of Equation~\eqref{eq:selection} replaced by the astrometric selection, can be applied to the confirmed systems, which we leave to future work.


\begin{acknowledgments}
VLO acknowledges support from the Spanish National Research Council (CSIC) through a JAE-PRE predoctoral contract under the supervision of Sachiko Kuroyanagi. VLO also acknowledges institutional support from the Instituto de F\'isica Te\'orica (IFT UAM-CSIC) through its Severo Ochoa Centre of Excellence grant CEX2025-001574-S, funded by MICIU/AEI/10.13039/501100011033. JMH acknowledges support from the European Research Council for the ERC Advanced Grant [101054731]. GI is supported by a fellowship grant from la Caixa Foundation (ID 100010434). The fellowship code is LCF/BQ/PI24/12040020. 
The authors acknowledge financial support from the German Excellence Strategy via the Heidelberg Cluster of Excellence (EXC 2181 - 390900948) STRUCTURES, from the European Research Council for the ERC Advanced grant IMBLACK, under contract no. 101197608 (PI: M. Mapelli), and from the Deutsche Forschungsgemeinschaft (DFG, German Research Foundation) through project number 546850815 (acronym: DoBlack, PI: M. Mapelli). 
The authors also acknowledge support from the state of Baden-W\"urttemberg through bwHPC and the German Research Foundation (DFG) through grants INST 35/1597-1 FUGG and INST 35/1503-1 FUGG.
The authors thank the DEMOBlack group for useful discussion and comments. 
We thank Tomer Shenar, Alejandro Vigna-G\'omez, and Poshak Gandhi for helpful comments on the manuscript. 
We used \textsc{sevn} (\url{https://gitlab.com/sevncodes/sevn}) to generate our OB+BH catalogs \citep{Spera2017,Spera2019,Mapelli2020,Iorio2023}. We adopted the stellar evolution tracks \texttt{SEVNtracks\_parsec\_ov05\_AGB} for regular stars and \texttt{SEVNtracks\_parsec\_pureHe36} for pure helium stars \citep{Bressan2012,Costa2025}. Our results are based on \textsc{sevn} version 2.16.0, branch \texttt{SEVN\_liutest\_2.15\_Reff}, commit \texttt{b09bed368a9e8753b25659fbd53524b65b1bbf4c}.
This research made use of \textsc{NumPy} \citep{Harris20} and \textsc{SciPy} \citep{SciPy2020}. For the plots we used \textsc{Matplotlib} \citep{Hunter2007}.
\end{acknowledgments}

\bibliographystyle{apj}
\bibliography{oja_template}

@ARTICLE{Burrows2021,
       author = {{Burrows}, A. and {Vartanyan}, D.},
        title = "{Core-collapse supernova explosion theory}",
      journal = {\nat},
         year = 2021,
        month = jan,
       volume = {589},
       number = {7840},
        pages = {29-39},
          doi = {10.1038/s41586-020-03059-w},
archivePrefix = {arXiv},
       eprint = {2009.14157},
 primaryClass = {astro-ph.SR},
       adsurl = {https://ui.adsabs.harvard.edu/abs/2021Natur.589...29B}
}

@ARTICLE{Ertl2020,
       author = {{Ertl}, T. and {Woosley}, S.~E. and {Sukhbold}, Tuguldur and {Janka}, H.-T.},
        title = "{The Explosion of Helium Stars Evolved with Mass Loss}",
      journal = {\apj},
         year = 2020,
        month = feb,
       volume = {890},
       number = {1},
          eid = {51},
        pages = {51},
          doi = {10.3847/1538-4357/ab6458},
archivePrefix = {arXiv},
       eprint = {1910.01641},
 primaryClass = {astro-ph.HE},
       adsurl = {https://ui.adsabs.harvard.edu/abs/2020ApJ...890...51E}
}

@ARTICLE{Maltsev2025,
       author = {{Maltsev}, K. and {Schneider}, F.~R.~N. and {Mandel}, I. and {M{\"u}ller}, B. and {Heger}, A. and {R{\"o}pke}, F.~K. and {Laplace}, E.},
        title = "{Explodability criteria for the neutrino-driven supernova mechanism}",
      journal = {\aap},
         year = 2025,
        month = aug,
       volume = {700},
          eid = {A20},
        pages = {A20},
          doi = {10.1051/0004-6361/202554931},
archivePrefix = {arXiv},
       eprint = {2503.23856},
 primaryClass = {astro-ph.SR},
       adsurl = {https://ui.adsabs.harvard.edu/abs/2025A&A...700A..20M}
}

@ARTICLE{li2026b,
       author = {{Li}, Sean E. and {Gottlieb}, Ore and {Metzger}, Brian D.},
        title = "{Strong Black Hole Natal Kicks in Magnetized Accretion-Powered Explosions}",
      journal = {arXiv e-prints},
         year = 2026,
        month = sep,
          eid = {arXiv:2609.10694},
        pages = {arXiv:2609.10694},
          doi = {10.48550/arXiv.2609.10694},
archivePrefix = {arXiv},
       eprint = {2609.10694},
 primaryClass = {astro-ph.HE},
       adsurl = {https://ui.adsabs.harvard.edu/abs/2026arXiv260910694L}
}

@ARTICLE{Paxton2011,
       author = {{Paxton}, Bill and {Bildsten}, Lars and {Dotter}, Aaron and {Herwig}, Falk and {Lesaffre}, Pierre and {Timmes}, Frank},
        title = "{Modules for Experiments in Stellar Astrophysics (MESA)}",
      journal = {\apjs},
         year = 2011,
        month = jan,
       volume = {192},
       number = {1},
          eid = {3},
        pages = {3},
          doi = {10.1088/0067-0049/192/1/3},
archivePrefix = {arXiv},
       eprint = {1009.1622},
 primaryClass = {astro-ph.SR},
       adsurl = {https://ui.adsabs.harvard.edu/abs/2011ApJS..192....3P}
}

@ARTICLE{Paxton2013,
       author = {{Paxton}, Bill and {Cantiello}, Matteo and {Arras}, Phil and {Bildsten}, Lars and {Brown}, Edward F. and {Dotter}, Aaron and {Mankovich}, Christopher and {Montgomery}, M.~H. and {Stello}, Dennis and {Timmes}, F.~X. and {Townsend}, Richard},
        title = "{Modules for Experiments in Stellar Astrophysics (MESA): Planets, Oscillations, Rotation, and Massive Stars}",
      journal = {\apjs},
         year = 2013,
        month = sep,
       volume = {208},
       number = {1},
          eid = {4},
        pages = {4},
          doi = {10.1088/0067-0049/208/1/4},
archivePrefix = {arXiv},
       eprint = {1301.0319},
 primaryClass = {astro-ph.SR},
       adsurl = {https://ui.adsabs.harvard.edu/abs/2013ApJS..208....4P}
}

@ARTICLE{Paxton2015,
       author = {{Paxton}, Bill and {Marchant}, Pablo and {Schwab}, Josiah and {Bauer}, Evan B. and {Bildsten}, Lars and {Cantiello}, Matteo and {Dessart}, Luc and {Farmer}, R. and {Hu}, H. and {Langer}, N. and {Townsend}, R.~H.~D. and {Townsley}, Dean M. and {Timmes}, F.~X.},
        title = "{Modules for Experiments in Stellar Astrophysics (MESA): Binaries, Pulsations, and Explosions}",
      journal = {\apjs},
         year = 2015,
        month = sep,
       volume = {220},
       number = {1},
          eid = {15},
        pages = {15},
          doi = {10.1088/0067-0049/220/1/15},
archivePrefix = {arXiv},
       eprint = {1506.03146},
 primaryClass = {astro-ph.SR},
       adsurl = {https://ui.adsabs.harvard.edu/abs/2015ApJS..220...15P}
}

@ARTICLE{Spera2017,
       author = {{Spera}, Mario and {Mapelli}, Michela},
        title = "{Very massive stars, pair-instability supernovae and intermediate-mass black holes with the sevn code}",
      journal = {\mnras},
         year = 2017,
        month = oct,
       volume = {470},
       number = {4},
        pages = {4739-4749},
          doi = {10.1093/mnras/stx1576},
archivePrefix = {arXiv},
       eprint = {1706.06109},
 primaryClass = {astro-ph.SR},
       adsurl = {https://ui.adsabs.harvard.edu/abs/2017MNRAS.470.4739S}
}

@ARTICLE{Spera2019,
       author = {{Spera}, Mario and {Mapelli}, Michela and {Giacobbo}, Nicola and {Trani}, Alessandro A. and {Bressan}, Alessandro and {Costa}, Guglielmo},
        title = "{Merging black hole binaries with the SEVN code}",
      journal = {\mnras},
         year = 2019,
        month = may,
       volume = {485},
       number = {1},
        pages = {889-907},
          doi = {10.1093/mnras/stz359},
archivePrefix = {arXiv},
       eprint = {1809.04605},
 primaryClass = {astro-ph.HE},
       adsurl = {https://ui.adsabs.harvard.edu/abs/2019MNRAS.485..889S}
}

@ARTICLE{Mapelli2020,
       author = {{Mapelli}, Michela and {Spera}, Mario and {Montanari}, Enrico and {Limongi}, Marco and {Chieffi}, Alessandro and {Giacobbo}, Nicola and {Bressan}, Alessandro and {Bouffanais}, Yann},
        title = "{Impact of the Rotation and Compactness of Progenitors on the Mass of Black Holes}",
      journal = {\apj},
         year = 2020,
        month = jan,
       volume = {888},
       number = {2},
          eid = {76},
        pages = {76},
          doi = {10.3847/1538-4357/ab584d},
archivePrefix = {arXiv},
       eprint = {1909.01371},
 primaryClass = {astro-ph.HE},
       adsurl = {https://ui.adsabs.harvard.edu/abs/2020ApJ...888...76M}
}

@ARTICLE{Iorio2023,
       author = {{Iorio}, Giuliano and {Mapelli}, Michela and {Costa}, Guglielmo and {Spera}, Mario and {Escobar}, Gast{\'o}n J. and {Sgalletta}, Cecilia and {Trani}, Alessandro A. and {Korb}, Erika and {Santoliquido}, Filippo and {Dall'Amico}, Marco and {Gaspari}, Nicola and {Bressan}, Alessandro},
        title = "{Compact object mergers: exploring uncertainties from stellar and binary evolution with SEVN}",
      journal = {\mnras},
         year = 2023,
        month = sep,
       volume = {524},
       number = {1},
        pages = {426-470},
          doi = {10.1093/mnras/stad1630},
archivePrefix = {arXiv},
       eprint = {2211.11774},
 primaryClass = {astro-ph.HE},
       adsurl = {https://ui.adsabs.harvard.edu/abs/2023MNRAS.524..426I}
}

@ARTICLE{Santoliquido2021,
       author = {{Santoliquido}, Filippo and {Mapelli}, Michela and {Giacobbo}, Nicola and {Bouffanais}, Yann and {Artale}, M. Celeste},
        title = "{The cosmic merger rate density of compact objects: impact of star formation, metallicity, initial mass function, and binary evolution}",
      journal = {\mnras},
         year = 2021,
        month = apr,
       volume = {502},
       number = {4},
        pages = {4877-4889},
          doi = {10.1093/mnras/stab280},
archivePrefix = {arXiv},
       eprint = {2009.03911},
 primaryClass = {astro-ph.HE},
       adsurl = {https://ui.adsabs.harvard.edu/abs/2021MNRAS.502.4877S}
}

@ARTICLE{Sander2020,
       author = {{Sander}, Andreas A.~C. and {Vink}, Jorick S.},
        title = "{On the nature of massive helium star winds and Wolf-Rayet-type mass-loss}",
      journal = {\mnras},
         year = 2020,
        month = nov,
       volume = {499},
       number = {1},
        pages = {873-892},
          doi = {10.1093/mnras/staa2712},
archivePrefix = {arXiv},
       eprint = {2009.01849},
 primaryClass = {astro-ph.SR},
       adsurl = {https://ui.adsabs.harvard.edu/abs/2020MNRAS.499..873S}
}

@ARTICLE{Kroupa2001,
       author = {{Kroupa}, Pavel},
        title = "{On the variation of the initial mass function}",
      journal = {\mnras},
         year = 2001,
        month = apr,
       volume = {322},
       number = {2},
        pages = {231-246},
          doi = {10.1046/j.1365-8711.2001.04022.x},
archivePrefix = {arXiv},
       eprint = {astro-ph/0009005},
 primaryClass = {astro-ph},
       adsurl = {https://ui.adsabs.harvard.edu/abs/2001MNRAS.322..231K}
}

@ARTICLE{Vink2001,
       author = {{Vink}, Jorick S. and {de Koter}, A. and {Lamers}, H.~J.~G.~L.~M.},
        title = "{Mass-loss predictions for O and B stars as a function of metallicity}",
      journal = {\aap},
         year = 2001,
        month = apr,
       volume = {369},
        pages = {574-588},
          doi = {10.1051/0004-6361:20010127},
archivePrefix = {arXiv},
       eprint = {astro-ph/0101509},
 primaryClass = {astro-ph},
       adsurl = {https://ui.adsabs.harvard.edu/abs/2001A&A...369..574V}
}

@ARTICLE{Bressan2012,
       author = {{Bressan}, Alessandro and {Marigo}, Paola and {Girardi}, L{\'e}o. and {Salasnich}, Bernardo and {Dal Cero}, Claudia and {Rubele}, Stefano and {Nanni}, Ambra},
        title = "{PARSEC: stellar tracks and isochrones with the PAdova and TRieste Stellar Evolution Code}",
      journal = {\mnras},
         year = 2012,
        month = nov,
       volume = {427},
       number = {1},
        pages = {127-145},
          doi = {10.1111/j.1365-2966.2012.21948.x},
archivePrefix = {arXiv},
       eprint = {1208.4498},
 primaryClass = {astro-ph.SR},
       adsurl = {https://ui.adsabs.harvard.edu/abs/2012MNRAS.427..127B}
}

@ARTICLE{Fryer2012,
       author = {{Fryer}, Chris L. and {Belczynski}, Krzysztof and {Wiktorowicz}, Grzegorz and {Dominik}, Michal and {Kalogera}, Vicky and {Holz}, Daniel E.},
        title = "{Compact Remnant Mass Function: Dependence on the Explosion Mechanism and Metallicity}",
      journal = {\apj},
         year = 2012,
        month = apr,
       volume = {749},
       number = {1},
          eid = {91},
        pages = {91},
          doi = {10.1088/0004-637X/749/1/91},
archivePrefix = {arXiv},
       eprint = {1110.1726},
 primaryClass = {astro-ph.SR},
       adsurl = {https://ui.adsabs.harvard.edu/abs/2012ApJ...749...91F}
}

@ARTICLE{Sgalletta2024,
       author = {{Sgalletta}, Cecilia and {Mapelli}, Michela and {Boco}, Lumen and {Santoliquido}, Filippo and {Artale}, M. Celeste and {Iorio}, Giuliano and {Lapi}, Andrea and {Spera}, Mario},
        title = "{The more accurately we model the metal-dependent star formation rate, the larger the predicted excess of binary black hole mergers}",
      journal = {arXiv e-prints},
         year = 2024,
        month = oct,
          eid = {arXiv:2410.21401},
        pages = {arXiv:2410.21401},
          doi = {10.48550/arXiv.2410.21401},
archivePrefix = {arXiv},
       eprint = {2410.21401},
 primaryClass = {astro-ph.HE},
       adsurl = {https://ui.adsabs.harvard.edu/abs/2024arXiv241021401S}
}

@ARTICLE{Giacobbo2018,
       author = {{Giacobbo}, Nicola and {Mapelli}, Michela and {Spera}, Mario},
        title = "{Merging black hole binaries: the effects of progenitor's metallicity, mass-loss rate and Eddington factor}",
      journal = {\mnras},
         year = 2018,
        month = mar,
       volume = {474},
       number = {3},
        pages = {2959-2974},
          doi = {10.1093/mnras/stx2933},
archivePrefix = {arXiv},
       eprint = {1711.03556},
 primaryClass = {astro-ph.SR},
       adsurl = {https://ui.adsabs.harvard.edu/abs/2018MNRAS.474.2959G}
}

@ARTICLE{Harris20,
       author = {{Harris}, Charles R. and {Millman}, K. Jarrod and {van der Walt}, St{\'e}fan J. and {Gommers}, Ralf and {Virtanen}, Pauli and {Cournapeau}, David and {Wieser}, Eric and {Taylor}, Julian and {Berg}, Sebastian and {Smith}, Nathaniel J. and {Kern}, Robert and {Picus}, Matti and {Hoyer}, Stephan and {van Kerkwijk}, Marten H. and {Brett}, Matthew and {Haldane}, Allan and {del R{\'\i}o}, Jaime Fern{\'a}ndez and {Wiebe}, Mark and {Peterson}, Pearu and {G{\'e}rard-Marchant}, Pierre and {Sheppard}, Kevin and {Reddy}, Tyler and {Weckesser}, Warren and {Abbasi}, Hameer and {Gohlke}, Christoph and {Oliphant}, Travis E.},
        title = "{Array programming with NumPy}",
      journal = {\nat},
         year = 2020,
        month = sep,
       volume = {585},
       number = {7825},
        pages = {357-362},
          doi = {10.1038/s41586-020-2649-2},
archivePrefix = {arXiv},
       eprint = {2006.10256},
 primaryClass = {cs.MS},
       adsurl = {https://ui.adsabs.harvard.edu/abs/2020Natur.585..357H}
}

@ARTICLE{SciPy2020,
       author = {{Virtanen}, Pauli and {Gommers}, Ralf and {Oliphant}, Travis E. and {Haberland}, Matt and {Reddy}, Tyler and {Cournapeau}, David and {Burovski}, Evgeni and {Peterson}, Pearu and {Weckesser}, Warren and {Bright}, Jonathan and {van der Walt}, St{\'e}fan J. and {Brett}, Matthew and {Wilson}, Joshua and {Millman}, K. Jarrod and {Mayorov}, Nikolay and {Nelson}, Andrew R.~J. and {Jones}, Eric and {Kern}, Robert and {Larson}, Eric and {Carey}, C.~J. and {Polat}, {\.I}lhan and {Feng}, Yu and {Moore}, Eric W. and {VanderPlas}, Jake and {Laxalde}, Denis and {Perktold}, Josef and {Cimrman}, Robert and {Henriksen}, Ian and {Quintero}, E.~A. and {Harris}, Charles R. and {Archibald}, Anne M. and {Ribeiro}, Ant{\^o}nio H. and {Pedregosa}, Fabian and {van Mulbregt}, Paul and {SciPy 1. 0 Contributors}},
        title = "{SciPy 1.0: fundamental algorithms for scientific computing in Python}",
      journal = {Nature Methods},
         year = 2020,
        month = feb,
       volume = {17},
        pages = {261-272},
          doi = {10.1038/s41592-019-0686-2},
archivePrefix = {arXiv},
       eprint = {1907.10121},
 primaryClass = {cs.MS},
       adsurl = {https://ui.adsabs.harvard.edu/abs/2020NatMe..17..261V}
}

@ARTICLE{Hunter2007,
       author = {{Hunter}, John D.},
        title = "{Matplotlib: A 2D Graphics Environment}",
      journal = {Computing in Science and Engineering},
         year = 2007,
        month = may,
       volume = {9},
       number = {3},
        pages = {90-95},
          doi = {10.1109/MCSE.2007.55},
       adsurl = {https://ui.adsabs.harvard.edu/abs/2007CSE.....9...90H}
}

@ARTICLE{Costa2025,
       author = {{Costa}, G. and {Shepherd}, K.~G. and {Bressan}, A. and {Addari}, F. and {Chen}, Y. and {Fu}, X. and {Volpato}, G. and {Nguyen}, C.~T. and {Girardi}, L. and {Marigo}, P. and {Mazzi}, A. and {Pastorelli}, G. and {Trabucchi}, M. and {Bossini}, D. and {Zaggia}, S.},
        title = "{Evolutionary tracks, ejecta, and ionizing photons from intermediate-mass to very massive stars with PARSEC}",
      journal = {\aap},
         year = 2025,
        month = feb,
       volume = {694},
          eid = {A193},
        pages = {A193},
          doi = {10.1051/0004-6361/202452573},
archivePrefix = {arXiv},
       eprint = {2501.12917},
 primaryClass = {astro-ph.SR},
       adsurl = {https://ui.adsabs.harvard.edu/abs/2025A&A...694A.193C}
}

@ARTICLE{Giacobbo_Mapelli2020,
       author = {{Giacobbo}, Nicola and {Mapelli}, Michela},
        title = "{Revising Natal Kick Prescriptions in Population Synthesis Simulations}",
      journal = {\apj},
         year = 2020,
        month = mar,
       volume = {891},
       number = {2},
          eid = {141},
        pages = {141},
          doi = {10.3847/1538-4357/ab7335},
archivePrefix = {arXiv},
       eprint = {1909.06385},
 primaryClass = {astro-ph.HE},
       adsurl = {https://ui.adsabs.harvard.edu/abs/2020ApJ...891..141G}
}

@ARTICLE{Liu2023,
       author = {{Liu}, Boyuan and {Sartorio}, Nina S. and {Izzard}, Robert G. and {Fialkov}, Anastasia},
        title = "{Population synthesis of Be X-ray binaries: metallicity dependence of total X-ray outputs}",
      journal = {\mnras},
         year = 2024,
        month = jan,
       volume = {527},
       number = {3},
        pages = {5023-5048},
          doi = {10.1093/mnras/stad3475},
archivePrefix = {arXiv},
       eprint = {2308.06154},
 primaryClass = {astro-ph.HE},
       adsurl = {https://ui.adsabs.harvard.edu/abs/2024MNRAS.527.5023L}
}

@ARTICLE{Sana2012,
       author = {{Sana}, H. and {de Mink}, S.~E. and {de Koter}, A. and {Langer}, N. and {Evans}, C.~J. and {Gieles}, M. and {Gosset}, E. and {Izzard}, R.~G. and {Le Bouquin}, J. -B. and {Schneider}, F.~R.~N.},
        title = "{Binary Interaction Dominates the Evolution of Massive Stars}",
      journal = {Science},
         year = 2012,
        month = jul,
       volume = {337},
       number = {6093},
        pages = {444},
          doi = {10.1126/science.1223344},
archivePrefix = {arXiv},
       eprint = {1207.6397},
 primaryClass = {astro-ph.SR},
       adsurl = {https://ui.adsabs.harvard.edu/abs/2012Sci...337..444S}
}

@ARTICLE{Moe_DiStefano2017,
       author = {{Moe}, Maxwell and {Di Stefano}, Rosanne},
        title = "{Mind Your Ps and Qs: The Interrelation between Period (P) and Mass-ratio (Q) Distributions of Binary Stars}",
      journal = {\apjs},
         year = 2017,
        month = jun,
       volume = {230},
       number = {2},
          eid = {15},
        pages = {15},
          doi = {10.3847/1538-4365/aa6fb6},
archivePrefix = {arXiv},
       eprint = {1606.05347},
 primaryClass = {astro-ph.SR},
       adsurl = {https://ui.adsabs.harvard.edu/abs/2017ApJS..230...15M}
}

@ARTICLE{Schurmann2025,
       author = {{Sch{\"u}rmann}, C. and {Xu}, X.-T. and {Langer}, N. and {Lennon}, D. and {Kruckow}, M.~U. and {Antoniadis}, J. and {Haberl}, F. and {Herrero}, A. and {Kramer}, M. and {Schootemeijer}, A. and et al.},
        title = "{Populations of evolved massive binary stars in the Small Magellanic Cloud: II. Predictions from rapid binary evolution}",
      journal = {\aap},
         year = 2025,
        month = dec,
       volume = {704},
          eid = {A219},
        pages = {A219},
          doi = {10.1051/0004-6361/202554874},
archivePrefix = {arXiv},
       eprint = {2503.23878},
 primaryClass = {astro-ph.SR},
       adsurl = {https://scixplorer.org/abs/2025A&A...704A.219S}
}

@ARTICLE{Sana13,
       author = {{Sana}, H. and {de Koter}, A. and {de Mink}, S.~E. and {Dunstall}, P.~R. and {Evans}, C.~J. and {H{\'e}nault-Brunet}, V. and {Ma{\'\i}z Apell{\'a}niz}, J. and {Ram{\'\i}rez-Agudelo}, O.~H. and {Taylor}, W.~D. and {Walborn}, N.~R. and {Clark}, J.~S. and {Crowther}, P.~A. and {Herrero}, A. and {Gieles}, M. and {Langer}, N. and {Lennon}, D.~J. and {Vink}, J.~S.},
        title = "{The VLT-FLAMES Tarantula Survey. VIII. Multiplicity properties of the O-type star population}",
      journal = {\aap},
         year = 2013,
        month = feb,
       volume = {550},
          eid = {A107},
        pages = {A107},
          doi = {10.1051/0004-6361/201219621},
archivePrefix = {arXiv},
       eprint = {1209.4638},
 primaryClass = {astro-ph.SR},
       adsurl = {https://ui.adsabs.harvard.edu/abs/2013A&A...550A.107S}
}

@ARTICLE{Disberg2025,
       author = {{Disberg}, Paul and {Mandel}, Ilya},
        title = "{The Kick Velocity Distribution of Isolated Neutron Stars}",
      journal = {\apjl},
         year = 2025,
        month = aug,
       volume = {989},
       number = {1},
          eid = {L8},
        pages = {L8},
          doi = {10.3847/2041-8213/adf286},
archivePrefix = {arXiv},
       eprint = {2505.22102},
 primaryClass = {astro-ph.HE},
       adsurl = {https://ui.adsabs.harvard.edu/abs/2025ApJ...989L...8D}
}

@ARTICLE{Cecilia2023,
       author = {{Sgalletta}, Cecilia and {Iorio}, Giuliano and {Mapelli}, Michela and {Artale}, M. Celeste and {Boco}, Lumen and {Chattopadhyay}, Debatri and {Lapi}, Andrea and {Possenti}, Andrea and {Rinaldi}, Stefano and {Spera}, Mario},
        title = "{Binary neutron star populations in the Milky Way}",
      journal = {\mnras},
         year = 2023,
        month = dec,
       volume = {526},
       number = {2},
        pages = {2210-2229},
          doi = {10.1093/mnras/stad2768},
archivePrefix = {arXiv},
       eprint = {2305.04955},
 primaryClass = {astro-ph.HE},
       adsurl = {https://ui.adsabs.harvard.edu/abs/2023MNRAS.526.2210S}
}

@ARTICLE{Rubele2015,
       author = {{Rubele}, Stefano and {Girardi}, L{\'e}o and {Kerber}, Leandro and {Cioni}, Maria-Rosa L. and {Piatti}, Andr{\'e}s E. and {Zaggia}, Simone and {Bekki}, Kenji and {Bressan}, Alessandro and {Clementini}, Gisella and {de Grijs}, Richard and {Emerson}, Jim P. and {Groenewegen}, Martin A.~T. and {Ivanov}, Valentin D. and {Marconi}, Marcella and {Marigo}, Paola and {Moretti}, Maria-Ida and {Ripepi}, Vincenzo and {Subramanian}, Smitha and {Tatton}, Benjamin L. and {van Loon}, Jacco Th.},
        title = "{The VMC survey - XIV. First results on the look-back time star formation rate tomography of the Small Magellanic Cloud}",
      journal = {\mnras},
         year = 2015,
        month = may,
       volume = {449},
       number = {1},
        pages = {639-661},
          doi = {10.1093/mnras/stv141},
archivePrefix = {arXiv},
       eprint = {1501.05347},
 primaryClass = {astro-ph.SR},
       adsurl = {https://ui.adsabs.harvard.edu/abs/2015MNRAS.449..639R}
}

@ARTICLE{Bavera2020,
       author = {{Bavera}, Simone S. and {Fragos}, Tassos and {Qin}, Ying and {Zapartas}, Emmanouil and {Neijssel}, Coenraad J. and {Mandel}, Ilya and {Batta}, Aldo and {Gaebel}, Sebastian M. and {Kimball}, Chase and {Stevenson}, Simon},
        title = "{The origin of spin in binary black holes. Predicting the distributions of the main observables of Advanced LIGO}",
      journal = {\aap},
         year = 2020,
        month = mar,
       volume = {635},
          eid = {A97},
        pages = {A97},
          doi = {10.1051/0004-6361/201936204},
archivePrefix = {arXiv},
       eprint = {1906.12257},
 primaryClass = {astro-ph.HE},
       adsurl = {https://ui.adsabs.harvard.edu/abs/2020A&A...635A..97B}
}

@BOOK{Lang1992,
       author = {{Lang}, Kenneth R.},
        title = "{Astrophysical Data I. Planets and Stars.}",
         year = 1992,
       adsurl = {https://ui.adsabs.harvard.edu/abs/1992adps.book.....L}
}

@ARTICLE{Hurley2000,
       author = {{Hurley}, Jarrod R. and {Pols}, Onno R. and {Tout}, Christopher A.},
        title = "{Comprehensive analytic formulae for stellar evolution as a function of mass and metallicity}",
      journal = {\mnras},
         year = 2000,
        month = jul,
       volume = {315},
       number = {3},
        pages = {543-569},
          doi = {10.1046/j.1365-8711.2000.03426.x},
archivePrefix = {arXiv},
       eprint = {astro-ph/0001295},
 primaryClass = {astro-ph},
       adsurl = {https://ui.adsabs.harvard.edu/abs/2000MNRAS.315..543H}
}

@ARTICLE{Langer2020,
       author = {{Langer}, N. and {Sch{\"u}rmann}, C. and {Stoll}, K. and {Marchant}, P. and {Lennon}, D.~J. and {Mahy}, L. and {de Mink}, S.~E. and {Quast}, M. and {Riedel}, W. and {Sana}, H. and {Schneider}, P. and {Schootemeijer}, A. and {Wang}, C. and {Almeida}, L.~A. and {Bestenlehner}, J.~M. and {Bodensteiner}, J. and {Castro}, N. and {Clark}, S. and {Crowther}, P.~A. and {Dufton}, P. and {Evans}, C.~J. and {Fossati}, L. and {Gr{\"a}fener}, G. and {Grassitelli}, L. and {Grin}, N. and {Hastings}, B. and {Herrero}, A. and {de Koter}, A. and {Menon}, A. and {Patrick}, L. and {Puls}, J. and {Renzo}, M. and {Sander}, A.~A.~C. and {Schneider}, F.~R.~N. and {Sen}, K. and {Shenar}, T. and {Sim{\'o}n-D{\'\i}as}, S. and {Tauris}, T.~M. and {Tramper}, F. and {Vink}, J.~S. and {Xu}, X.-T.},
        title = "{Properties of OB star-black hole systems derived from detailed binary evolution models}",
      journal = {\aap},
         year = 2020,
        month = jun,
       volume = {638},
          eid = {A39},
        pages = {A39},
          doi = {10.1051/0004-6361/201937375},
archivePrefix = {arXiv},
       eprint = {1912.09826},
 primaryClass = {astro-ph.SR},
       adsurl = {https://ui.adsabs.harvard.edu/abs/2020A&A...638A..39L}
}

@ARTICLE{Zahn1977,
       author = {{Zahn}, J.-P.},
        title = "{Tidal friction in close binary systems.}",
      journal = {\aap},
         year = 1977,
        month = may,
       volume = {57},
        pages = {383-394},
       adsurl = {https://ui.adsabs.harvard.edu/abs/1977A&A....57..383Z}
}

@ARTICLE{Lechien2025,
       author = {{Lechien}, Thibault and {de Mink}, Selma E. and {Valli}, Ruggero and {Rubio}, Amanda C. and {van Son}, Lieke A.~C. and {Klement}, Robert and {Jin}, Harim and {Pols}, Onno},
        title = "{Binary Stars Take What They Get: Evidence for Efficient Mass Transfer from Stripped Stars with Rapidly Rotating Companions}",
      journal = {\apjl},
         year = 2025,
        month = sep,
       volume = {990},
       number = {2},
          eid = {L51},
        pages = {L51},
          doi = {10.3847/2041-8213/adfdd4},
archivePrefix = {arXiv},
       eprint = {2505.14780},
 primaryClass = {astro-ph.SR},
       adsurl = {https://ui.adsabs.harvard.edu/abs/2025ApJ...990L..51L}
}

@ARTICLE{Hurley2002,
       author = {{Hurley}, Jarrod R. and {Tout}, Christopher A. and {Pols}, Onno R.},
        title = "{Evolution of binary stars and the effect of tides on binary populations}",
      journal = {\mnras},
         year = 2002,
        month = feb,
       volume = {329},
       number = {4},
        pages = {897-928},
          doi = {10.1046/j.1365-8711.2002.05038.x},
archivePrefix = {arXiv},
       eprint = {astro-ph/0201220},
 primaryClass = {astro-ph},
       adsurl = {https://ui.adsabs.harvard.edu/abs/2002MNRAS.329..897H}
}

@ARTICLE{Packet1981,
       author = {{Packet}, W.},
        title = "{On the spin-up of the mass accreting component in a close binary system}",
      journal = {\aap},
         year = 1981,
        month = sep,
       volume = {102},
       number = {1},
        pages = {17-19},
       adsurl = {https://ui.adsabs.harvard.edu/abs/1981A&A...102...17P}
}

@ARTICLE{Petrovic2005a,
       author = {{Petrovic}, J. and {Langer}, N. and {van der Hucht}, K.~A.},
        title = "{Constraining the mass transfer in massive binaries through progenitor evolution models of Wolf-Rayet+O binaries}",
      journal = {\aap},
         year = 2005,
        month = jun,
       volume = {435},
       number = {3},
        pages = {1013-1030},
          doi = {10.1051/0004-6361:20042368},
archivePrefix = {arXiv},
       eprint = {astro-ph/0504242},
 primaryClass = {astro-ph},
       adsurl = {https://ui.adsabs.harvard.edu/abs/2005A&A...435.1013P}
}

@ARTICLE{Artymowicz1994,
       author = {{Artymowicz}, Pawel and {Lubow}, Stephen H.},
        title = "{Dynamics of Binary-Disk Interaction. I. Resonances and Disk Gap Sizes}",
      journal = {\apj},
         year = 1994,
        month = feb,
       volume = {421},
        pages = {651},
          doi = {10.1086/173679},
       adsurl = {https://ui.adsabs.harvard.edu/abs/1994ApJ...421..651A}
}

@ARTICLE{Vinciguerra2020,
       author = {{Vinciguerra}, Serena and {Neijssel}, Coenraad J. and {Vigna-G{\'o}mez}, Alejandro and {Mandel}, Ilya and {Podsiadlowski}, Philipp and {Maccarone}, Thomas J. and {Nicholl}, Matt and {Kingdon}, Samuel and {Perry}, Alice and {Salemi}, Francesco},
        title = "{Be X-ray binaries in the SMC as indicators of mass-transfer efficiency}",
      journal = {\mnras},
         year = 2020,
        month = nov,
       volume = {498},
       number = {4},
        pages = {4705-4720},
          doi = {10.1093/mnras/staa2177},
archivePrefix = {arXiv},
       eprint = {2003.00195},
 primaryClass = {astro-ph.HE},
       adsurl = {https://ui.adsabs.harvard.edu/abs/2020MNRAS.498.4705V}
}

@ARTICLE{Popham1991,
       author = {{Popham}, Robert and {Narayan}, Ramesh},
        title = "{Does Accretion Cease When a Star Approaches Breakup?}",
      journal = {\apj},
         year = 1991,
        month = apr,
       volume = {370},
        pages = {604},
          doi = {10.1086/169847},
       adsurl = {https://ui.adsabs.harvard.edu/abs/1991ApJ...370..604P}
}

@ARTICLE{Paczynski1991,
       author = {{Paczynski}, Bohdan},
        title = "{A Polytropic Model of an Accretion Disk, a Boundary Layer, and a Star}",
      journal = {\apj},
         year = 1991,
        month = apr,
       volume = {370},
        pages = {597},
          doi = {10.1086/169846},
       adsurl = {https://ui.adsabs.harvard.edu/abs/1991ApJ...370..597P}
}

@ARTICLE{Abac2025,
       author = {{Abac}, A.~G. and {Abouelfettouh}, I. and {Acernese}, F. and {Ackley}, K. and {Adamcewicz}, C. and {Adhicary}, S. and {Adhikari}, D. and {Adhikari}, N. and {Adhikari}, R.~X. and {Adkins}, V.~K. and {Afroz}, S. and {Agapito}, A. and {Agarwal}, D. and {Agathos}, M. and {Aggarwal}, N. and {Aggarwal}, S. and {Aguiar}, O.~D. and {Ahrend}, I. -L. and {Aiello}, L. and {Ain}, A. and {Ajith}, P. and {Akutsu}, T. and {Albanesi}, S. and {Ali}, W. and {Al-Kershi}, S. and {All{\'e}n{\'e}}, C. and {Allocca}, A. and {Al-Shammari}, S. and {Altin}, P.~A. and {Alvarez-Lopez}, S. and {Amar}, W. and {Amarasinghe}, O. and {Amato}, A. and {Amicucci}, F. and {Amra}, C. and {Ananyeva}, A. and {Anderson}, S.~B. and {Anderson}, W.~G. and {Andia}, M. and {Ando}, M. and {Andr{\'e}s-Carcasona}, M. and {Andri{\'c}}, T. and {Anglin}, J. and {Ansoldi}, S. and {Antelis}, J.~M. and {Antier}, S. and {Aoumi}, M. and {Appavuravther}, E.~Z. and {Appert}, S. and {Apple}, S.~K. and {Arai}, K. and {Araya}, A. and {Araya}, M.~C. and {Arca Sedda}, M. and {Areeda}, J.~S. and {Aritomi}, N. and {Armato}, F. and {Armstrong}, S. and {Arnaud}, N. and {Arogeti}, M. and {Aronson}, S.~M. and {Arun}, K.~G. and {Ashton}, G. and {Aso}, Y. and {Asprea}, L. and {Assiduo}, M. and {Assis de Souza Melo}, S. and {Aston}, S.~M. and {Astone}, P. and {Attadio}, F. and {Aubin}, F. and {AultONeal}, K. and {Avallone}, G. and {Avila}, E.~A. and {Babak}, S. and {Badger}, C. and {Bae}, S. and {Bagnasco}, S. and {Baiotti}, L. and {Bajpai}, R. and {Baka}, T. and {Baker}, A.~M. and {Baker}, K.~A. and {Baker}, T. and {Baldi}, G. and {Baldicchi}, N. and {Ball}, M. and {Ballardin}, G. and {Ballmer}, S.~W. and {Banagiri}, S. and {Banerjee}, B. and {Bankar}, D. and {Baptiste}, T.~M. and {Baral}, P. and {Baratti}, M. and {Barayoga}, J.~C. and {Barish}, B.~C. and {Barker}, D. and {Barman}, N. and {Barneo}, P. and {Barone}, F. and {Barr}, B. and {Barsotti}, L. and {Barsuglia}, M. and {Barta}, D. and {Bartoletti}, A.~M. and {Barton}, M.~A. and {Bartos}, I. and {Basalaev}, A. and {Bassiri}, R. and {Basti}, A. and {Bawaj}, M. and {Baxi}, P. and {Bayley}, J.~C. and {Baylor}, A.~C. and {Baynard}, II, P.~A. and {Bazzan}, M. and {Bedakihale}, V.~M. and {Beirnaert}, F. and {Bejger}, M. and {Belardinelli}, D. and {Bell}, A.~S. and {Bellie}, D.~S. and {Bellizzi}, L. and {Benoit}, W. and {Bentara}, I. and {Bentley}, J.~D. and {Ben Yaala}, M. and {Bera}, S. and {Bergamin}, F. and {Berger}, B.~K. and {Bernuzzi}, S. and {Beroiz}, M. and {Berry}, C.~P.~L. and {Bersanetti}, D. and {Bertheas}, T. and {Bertolini}, A. and {Betzwieser}, J. and {Beveridge}, D. and {Bevilacqua}, G. and {Bevins}, N. and {Bhandare}, R. and {Bhatt}, R. and {Bhattacharjee}, D. and {Bhattacharyya}, S. and {Bhaumik}, S. and {Biancalana}, V. and {Bianchi}, A. and {Bilenko}, I.~A. and {Billingsley}, G. and {Binetti}, A. and {Bini}, S. and {Binu}, C. and {Biot}, S. and {Birnholtz}, O. and {Biscoveanu}, S. and {Bisht}, A. and {Bitossi}, M. and {Bizouard}, M. -A. and {Blaber}, S. and {Blackburn}, J.~K. and {Blagg}, L.~A. and {Blair}, C.~D. and {Blair}, D.~G. and {Bode}, N. and {Boettner}, N. and {Boileau}, G. and {Boldrini}, M. and {Bolingbroke}, G.~N. and {Bolliand}, A. and {Bonavena}, L.~D. and {Bondarescu}, R. and {Bondu}, F. and {Bonilla}, E. and {Bonilla}, M.~S. and {Bonino}, A. and {Bonnand}, R. and {Borchers}, A. and {Borhanian}, S. and {Boschi}, V. and {Bose}, S. and {Bossilkov}, V. and {Bothra}, Y. and {Boudon}, A. and {Bourg}, L. and {Boyle}, M. and {Bozzi}, A. and {Bradaschia}, C. and {Brady}, P.~R. and {Branch}, A. and {Branchesi}, M. and {Braun}, I. and {Briant}, T. and {Brillet}, A. and {Brinkmann}, M. and {Brockill}, P. and {Brockmueller}, E.},
        title = "{GWTC-4.0: Updating the Gravitational-Wave Transient Catalog with Observations from the First Part of the Fourth LIGO-Virgo-KAGRA Observing Run}",
      journal = {arXiv e-prints},
         year = 2025,
        month = aug,
          eid = {arXiv:2508.18082},
        pages = {arXiv:2508.18082},
          doi = {10.48550/arXiv.2508.18082},
archivePrefix = {arXiv},
       eprint = {2508.18082},
 primaryClass = {gr-qc},
       adsurl = {https://ui.adsabs.harvard.edu/abs/2025arXiv250818082T}
}

@INCOLLECTION{Mapelli2021,
       author = {{Mapelli}, Michela},
        title = "{Formation Channels of Single and Binary Stellar-Mass Black Holes}",
    booktitle = {Handbook of Gravitational Wave Astronomy},
         year = 2021,
       editor = {{Bambi}, Cosimo and {Katsanevas}, Stavros and {Kokkotas}, Konstantinos D.},
          eid = {16},
        pages = {16},
          doi = {10.1007/978-981-15-4702-7_16-1},
       adsurl = {https://ui.adsabs.harvard.edu/abs/2021hgwa.bookE..16M}
}

@ARTICLE{Postnov2014,
       author = {{Postnov}, Konstantin A. and {Yungelson}, Lev R.},
        title = "{The Evolution of Compact Binary Star Systems}",
      journal = {Living Reviews in Relativity},
         year = 2014,
        month = dec,
       volume = {17},
       number = {1},
          eid = {3},
        pages = {3},
          doi = {10.12942/lrr-2014-3},
archivePrefix = {arXiv},
       eprint = {1403.4754},
 primaryClass = {astro-ph.HE},
       adsurl = {https://ui.adsabs.harvard.edu/abs/2014LRR....17....3P}
}

@ARTICLE{Schneider2021,
       author = {{Schneider}, F.~R.~N. and {Podsiadlowski}, Ph. and {M{\"u}ller}, B.},
        title = "{Pre-supernova evolution, compact-object masses, and explosion properties of stripped binary stars}",
      journal = {\aap},
         year = 2021,
        month = jan,
       volume = {645},
          eid = {A5},
        pages = {A5},
          doi = {10.1051/0004-6361/202039219},
archivePrefix = {arXiv},
       eprint = {2008.08599},
 primaryClass = {astro-ph.SR},
       adsurl = {https://ui.adsabs.harvard.edu/abs/2021A&A...645A...5S}
}

@ARTICLE{Bavera2021,
       author = {{Bavera}, Simone S. and {Fragos}, Tassos and {Zevin}, Michael and {Berry}, Christopher P.~L. and {Marchant}, Pablo and {Andrews}, Jeff J. and {Coughlin}, Scott and {Dotter}, Aaron and {Kovlakas}, Konstantinos and {Misra}, Devina and {Serra-Perez}, Juan G. and {Qin}, Ying and {Rocha}, Kyle A. and {Rom{\'a}n-Garza}, Jaime and {Tran}, Nam H. and {Zapartas}, Emmanouil},
        title = "{The impact of mass-transfer physics on the observable properties of field binary black hole populations}",
      journal = {\aap},
         year = 2021,
        month = mar,
       volume = {647},
          eid = {A153},
        pages = {A153},
          doi = {10.1051/0004-6361/202039804},
archivePrefix = {arXiv},
       eprint = {2010.16333},
 primaryClass = {astro-ph.HE},
       adsurl = {https://ui.adsabs.harvard.edu/abs/2021A&A...647A.153B}
}

@ARTICLE{Mandel2022,
       author = {{Mandel}, Ilya and {Broekgaarden}, Floor S.},
        title = "{Rates of compact object coalescences}",
      journal = {Living Reviews in Relativity},
         year = 2022,
        month = dec,
       volume = {25},
       number = {1},
          eid = {1},
        pages = {1},
          doi = {10.1007/s41114-021-00034-3},
archivePrefix = {arXiv},
       eprint = {2107.14239},
 primaryClass = {astro-ph.HE},
       adsurl = {https://ui.adsabs.harvard.edu/abs/2022LRR....25....1M}
}

@INCOLLECTION{Fornasini2023,
       author = {{Fornasini}, Francesca and {Antoniou}, Vallia and {Dubus}, Guillaume},
        title = "{High-Mass X-ray Binaries}",
    booktitle = {Handbook of X-ray and Gamma-ray Astrophysics},
         year = 2023,
          eid = {143},
        pages = {143},
          doi = {10.1007/978-981-16-4544-0_95-1},
       adsurl = {https://ui.adsabs.harvard.edu/abs/2023hxga.book..143F}
}

@ARTICLE{Romero2023,
       author = {{Romero-Shaw}, Isobel and {Hirai}, Ryosuke and {Bahramian}, Arash and {Willcox}, Reinhold and {Mandel}, Ilya},
        title = "{Rapid population synthesis of black hole high-mass X-ray binaries: implications for binary stellar evolution}",
      journal = {\mnras},
         year = 2023,
        month = sep,
       volume = {524},
       number = {1},
        pages = {245-259},
          doi = {10.1093/mnras/stad1732},
archivePrefix = {arXiv},
       eprint = {2303.05375},
 primaryClass = {astro-ph.HE},
       adsurl = {https://ui.adsabs.harvard.edu/abs/2023MNRAS.524..245R}
}

@ARTICLE{Marchant2024,
       author = {{Marchant}, Pablo and {Bodensteiner}, Julia},
        title = "{The Evolution of Massive Binary Stars}",
      journal = {\araa},
         year = 2024,
        month = sep,
       volume = {62},
       number = {1},
        pages = {21-61},
          doi = {10.1146/annurev-astro-052722-105936},
archivePrefix = {arXiv},
       eprint = {2311.01865},
 primaryClass = {astro-ph.SR},
       adsurl = {https://ui.adsabs.harvard.edu/abs/2024ARA&A..62...21M}
}

@ARTICLE{Vigna2025,
       author = {{Vigna-G{\'o}mez}, Alejandro},
        title = "{The impact of natal kicks on black hole binaries}",
      journal = {\aap},
         year = 2025,
        month = sep,
       volume = {701},
          eid = {L3},
        pages = {L3},
          doi = {10.1051/0004-6361/202556051},
archivePrefix = {arXiv},
       eprint = {2507.07573},
 primaryClass = {astro-ph.HE},
       adsurl = {https://ui.adsabs.harvard.edu/abs/2025A&A...701L...3V}
}

@ARTICLE{Nagarajan2025,
       author = {{Nagarajan}, Pranav and {El-Badry}, Kareem},
        title = "{Mixed Origins: Strong Natal Kicks for Some Black Holes and None for Others}",
      journal = {\pasp},
         year = 2025,
        month = mar,
       volume = {137},
       number = {3},
          eid = {034203},
        pages = {034203},
          doi = {10.1088/1538-3873/adb6d6},
archivePrefix = {arXiv},
       eprint = {2411.16847},
 primaryClass = {astro-ph.GA},
       adsurl = {https://ui.adsabs.harvard.edu/abs/2025PASP..137c4203N}
}

@ARTICLE{Bao2025,
       author = {{Bao}, Yuchen and {Li}, Zhenwei and {Ge}, Hongwei and {Chen}, Xuefei and {Han}, Zhanwen},
        title = "{A Be Star + He Star Binary as an Indicator of a Binary Mass Transfer Phase}",
      journal = {\apj},
         year = 2025,
        month = jul,
       volume = {987},
       number = {2},
          eid = {210},
        pages = {210},
          doi = {10.3847/1538-4357/addfd8},
archivePrefix = {arXiv},
       eprint = {2506.02662},
 primaryClass = {astro-ph.SR},
       adsurl = {https://ui.adsabs.harvard.edu/abs/2025ApJ...987..210B}
}

@ARTICLE{Xu2025,
       author = {{Xu}, X.-T. and {Sch{\"u}rmann}, C. and {Langer}, N. and {Wang}, C. and {Schootemeijer}, A. and {Shenar}, T. and {Ercolino}, A. and {Haberl}, F. and {Hastings}, B. and {Jin}, H. and et al.},
        title = "{Populations of evolved massive binary stars in the Small Magellanic Cloud: I. Predictions from detailed evolution models}",
      journal = {\aap},
         year = 2025,
        month = dec,
       volume = {704},
          eid = {A218},
        pages = {A218},
          doi = {10.1051/0004-6361/202554786},
archivePrefix = {arXiv},
       eprint = {2503.23876},
 primaryClass = {astro-ph.SR},
       adsurl = {https://scixplorer.org/abs/2025A&A...704A.218X}
}

@ARTICLE{Picco2024,
       author = {{Picco}, A. and {Marchant}, P. and {Sana}, H. and {Nelemans}, G.},
        title = "{Forming merging double compact objects with stable mass transfer}",
      journal = {\aap},
         year = 2024,
        month = jan,
       volume = {681},
          eid = {A31},
        pages = {A31},
          doi = {10.1051/0004-6361/202347090},
archivePrefix = {arXiv},
       eprint = {2309.05736},
 primaryClass = {astro-ph.SR},
       adsurl = {https://ui.adsabs.harvard.edu/abs/2024A&A...681A..31P}
}

@BOOK{Tauris2023,
       author = {{Tauris}, Thomas M. and {van den Heuvel}, Edward P.~J.},
        title = "{Physics of Binary Star Evolution. From Stars to X-ray Binaries and Gravitational Wave Sources}",
         year = 2023,
          doi = {10.48550/arXiv.2305.09388},
       adsurl = {https://ui.adsabs.harvard.edu/abs/2023pbse.book.....T}
}

@ARTICLE{deMink2007,
       author = {{de Mink}, S.~E. and {Pols}, O.~R. and {Hilditch}, R.~W.},
        title = "{Efficiency of mass transfer in massive close binaries. Tests from double-lined eclipsing binaries in the SMC}",
      journal = {\aap},
         year = 2007,
        month = jun,
       volume = {467},
       number = {3},
        pages = {1181-1196},
          doi = {10.1051/0004-6361:20067007},
archivePrefix = {arXiv},
       eprint = {astro-ph/0703480},
 primaryClass = {astro-ph},
       adsurl = {https://ui.adsabs.harvard.edu/abs/2007A&A...467.1181D}
}

@ARTICLE{Hut1981,
       author = {{Hut}, P.},
        title = "{Tidal evolution in close binary systems.}",
      journal = {\aap},
         year = 1981,
        month = jun,
       volume = {99},
        pages = {126-140},
       adsurl = {https://ui.adsabs.harvard.edu/abs/1981A&A....99..126H}
}

@ARTICLE{Orosz2009,
       author = {{Orosz}, Jerome A. and {Steeghs}, Danny and {McClintock}, Jeffrey E. and {Torres}, Manuel A.~P. and {Bochkov}, Ivan and {Gou}, Lijun and {Narayan}, Ramesh and {Blaschak}, Michael and {Levine}, Alan M. and {Remillard}, Ronald A. and {Bailyn}, Charles D. and {Dwyer}, Morgan M. and {Buxton}, Michelle},
        title = "{A New Dynamical Model for the Black Hole Binary LMC X-1}",
      journal = {\apj},
         year = 2009,
        month = may,
       volume = {697},
       number = {1},
        pages = {573-591},
          doi = {10.1088/0004-637X/697/1/573},
archivePrefix = {arXiv},
       eprint = {0810.3447},
 primaryClass = {astro-ph},
       adsurl = {https://ui.adsabs.harvard.edu/abs/2009ApJ...697..573O}
}

@ARTICLE{Ramachandran2025,
       author = {{Ramachandran}, V. and {Sander}, A.~A.~C. and {Oskinova}, L.~M. and {Sch{\"o}sser}, E.~C. and {Pauli}, D. and {Hamann}, W.-R. and {Mahy}, L. and {Bernini-Peron}, M. and {Brigitte}, M. and {Kub{\'a}tov{\'a}}, B.},
        title = "{Comprehensive UV and optical spectral analysis of Cygnus X-1: Stellar and wind parameters, abundances, and evolutionary implications}",
      journal = {\aap},
         year = 2025,
        month = jun,
       volume = {698},
          eid = {A37},
        pages = {A37},
          doi = {10.1051/0004-6361/202554184},
archivePrefix = {arXiv},
       eprint = {2504.05885},
 primaryClass = {astro-ph.SR},
       adsurl = {https://ui.adsabs.harvard.edu/abs/2025A&A...698A..37R}
}

@ARTICLE{Shenar2022,
       author = {{Shenar}, Tomer and {Sana}, Hugues and {Mahy}, Laurent and {El-Badry}, Kareem and {Marchant}, Pablo and {Langer}, Norbert and {Hawcroft}, Calum and {Fabry}, Matthias and {Sen}, Koushik and {Almeida}, Leonardo A. and {Abdul-Masih}, Michael and {Bodensteiner}, Julia and {Crowther}, Paul A. and {Gieles}, Mark and {Gromadzki}, Mariusz and {H{\'e}nault-Brunet}, Vincent and {Herrero}, Artemio and {de Koter}, Alex and {Iwanek}, Patryk and {Koz{\l}owski}, Szymon and {Lennon}, Daniel J. and {Ma{\'\i}z Apell{\'a}niz}, Jes{\'u}s and {Mr{\'o}z}, Przemys{\l}aw and {Moffat}, Anthony F.~J. and {Picco}, Annachiara and {Pietrukowicz}, Pawe{\l} and {Poleski}, Rados{\l}aw and {Rybicki}, Krzysztof and {Schneider}, Fabian R.~N. and {Skowron}, Dorota M. and {Skowron}, Jan and {Soszy{\'n}ski}, Igor and {Szyma{\'n}ski}, Micha{\l} K. and {Toonen}, Silvia and {Udalski}, Andrzej and {Ulaczyk}, Krzysztof and {Vink}, Jorick S. and {Wrona}, Marcin},
        title = "{An X-ray-quiet black hole born with a negligible kick in a massive binary within the Large Magellanic Cloud}",
      journal = {Nature Astronomy},
         year = 2022,
        month = jul,
       volume = {6},
        pages = {1085-1092},
          doi = {10.1038/s41550-022-01730-y},
archivePrefix = {arXiv},
       eprint = {2207.07675},
 primaryClass = {astro-ph.HE},
       adsurl = {https://ui.adsabs.harvard.edu/abs/2022NatAs...6.1085S}
}

@ARTICLE{Shenar2022b,
       author = {{Shenar}, T. and {Sana}, H. and {Mahy}, L. and {Ma{\'\i}z Apell{\'a}niz}, J. and {Crowther}, Paul A. and {Gromadzki}, M. and {Herrero}, A. and {Langer}, N. and {Marchant}, P. and {Schneider}, F.~R.~N. and {Sen}, K. and {Soszy{\'n}ski}, I. and {Toonen}, S.},
        title = "{The Tarantula Massive Binary Monitoring. VI. Characterisation of hidden companions in 51 single-lined O-type binaries: A flat mass-ratio distribution and black-hole binary candidates}",
      journal = {\aap},
         year = 2022,
        month = sep,
       volume = {665},
          eid = {A148},
        pages = {A148},
          doi = {10.1051/0004-6361/202244245},
archivePrefix = {arXiv},
       eprint = {2207.07674},
 primaryClass = {astro-ph.SR},
       adsurl = {https://ui.adsabs.harvard.edu/abs/2022A&A...665A.148S}
}

@ARTICLE{Edgar2004,
       author = {{Edgar}, Richard},
        title = "{A review of Bondi-Hoyle-Lyttleton accretion}",
      journal = {\nar},
         year = 2004,
        month = sep,
       volume = {48},
       number = {10},
        pages = {843-859},
          doi = {10.1016/j.newar.2004.06.001},
archivePrefix = {arXiv},
       eprint = {astro-ph/0406166},
 primaryClass = {astro-ph},
       adsurl = {https://ui.adsabs.harvard.edu/abs/2004NewAR..48..843E}
}

@ARTICLE{Kruckow2018,
       author = {{Kruckow}, Matthias U. and {Tauris}, Thomas M. and {Langer}, Norbert and {Kramer}, Michael and {Izzard}, Robert G.},
        title = "{Progenitors of gravitational wave mergers: binary evolution with the stellar grid-based code COMBINE}",
      journal = {\mnras},
         year = 2018,
        month = dec,
       volume = {481},
       number = {2},
        pages = {1908-1949},
          doi = {10.1093/mnras/sty2190},
archivePrefix = {arXiv},
       eprint = {1801.05433},
 primaryClass = {astro-ph.SR},
       adsurl = {https://ui.adsabs.harvard.edu/abs/2018MNRAS.481.1908K}
}

@ARTICLE{Wellstein2001,
       author = {{Wellstein}, S. and {Langer}, N. and {Braun}, H.},
        title = "{Formation of contact in massive close binaries}",
      journal = {\aap},
         year = 2001,
        month = apr,
       volume = {369},
        pages = {939-959},
          doi = {10.1051/0004-6361:20010151},
archivePrefix = {arXiv},
       eprint = {astro-ph/0102244},
 primaryClass = {astro-ph},
       adsurl = {https://ui.adsabs.harvard.edu/abs/2001A&A...369..939W}
}

@ARTICLE{deMink2013,
       author = {{de Mink}, S.~E. and {Langer}, N. and {Izzard}, R.~G. and {Sana}, H. and {de Koter}, A.},
        title = "{The Rotation Rates of Massive Stars: The Role of Binary Interaction through Tides, Mass Transfer, and Mergers}",
      journal = {\apj},
         year = 2013,
        month = feb,
       volume = {764},
       number = {2},
          eid = {166},
        pages = {166},
          doi = {10.1088/0004-637X/764/2/166},
archivePrefix = {arXiv},
       eprint = {1211.3742},
 primaryClass = {astro-ph.SR},
       adsurl = {https://ui.adsabs.harvard.edu/abs/2013ApJ...764..166D}
}

@ARTICLE{Soberman1997,
       author = {{Soberman}, G.~E. and {Phinney}, E.~S. and {van den Heuvel}, E.~P.~J.},
        title = "{Stability criteria for mass transfer in binary stellar evolution.}",
      journal = {\aap},
         year = 1997,
        month = nov,
       volume = {327},
        pages = {620-635},
          doi = {10.48550/arXiv.astro-ph/9703016},
archivePrefix = {arXiv},
       eprint = {astro-ph/9703016},
 primaryClass = {astro-ph},
       adsurl = {https://ui.adsabs.harvard.edu/abs/1997A&A...327..620S}
}

@ARTICLE{Papaloizou1977,
       author = {{Papaloizou}, J. and {Pringle}, J.~E.},
        title = "{Tidal torques on accretion discs in close binary systems.}",
      journal = {\mnras},
         year = 1977,
        month = nov,
       volume = {181},
        pages = {441-454},
          doi = {10.1093/mnras/181.3.441},
       adsurl = {https://ui.adsabs.harvard.edu/abs/1977MNRAS.181..441P}
}

@ARTICLE{Zahn1975,
       author = {{Zahn}, J.-P.},
        title = "{The dynamical tide in close binaries.}",
      journal = {\aap},
         year = 1975,
        month = jul,
       volume = {41},
        pages = {329-344},
       adsurl = {https://ui.adsabs.harvard.edu/abs/1975A&A....41..329Z}
}

@ARTICLE{ElMellah2019,
       author = {{El Mellah}, I. and {Sundqvist}, J.~O. and {Keppens}, R.},
        title = "{Wind Roche lobe overflow in high-mass X-ray binaries. A possible mass-transfer mechanism for ultraluminous X-ray sources}",
      journal = {\aap},
         year = 2019,
        month = feb,
       volume = {622},
          eid = {L3},
        pages = {L3},
          doi = {10.1051/0004-6361/201834543},
archivePrefix = {arXiv},
       eprint = {1810.12937},
 primaryClass = {astro-ph.HE},
       adsurl = {https://ui.adsabs.harvard.edu/abs/2019A&A...622L...3E}
}

@ARTICLE{Hirai2021,
       author = {{Hirai}, Ryosuke and {Mandel}, Ilya},
        title = "{Conditions for accretion disc formation and observability of wind-accreting X-ray binaries}",
      journal = {\pasa},
         year = 2021,
        month = nov,
       volume = {38},
          eid = {e056},
        pages = {e056},
          doi = {10.1017/pasa.2021.53},
archivePrefix = {arXiv},
       eprint = {2108.03774},
 primaryClass = {astro-ph.HE},
       adsurl = {https://ui.adsabs.harvard.edu/abs/2021PASA...38...56H}
}

@ARTICLE{Ivanova2013,
       author = {{Ivanova}, N. and {Justham}, S. and {Chen}, X. and {De Marco}, O. and {Fryer}, C.~L. and {Gaburov}, E. and {Ge}, H. and {Glebbeek}, E. and {Han}, Z. and {Li}, X.-D. and {Lu}, G. and {Marsh}, T. and {Podsiadlowski}, P. and {Potter}, A. and {Soker}, N. and {Taam}, R. and {Tauris}, T.~M. and {van den Heuvel}, E.~P.~J. and {Webbink}, R.~F.},
        title = "{Common envelope evolution: where we stand and how we can move forward}",
      journal = {\aapr},
         year = 2013,
        month = feb,
       volume = {21},
          eid = {59},
        pages = {59},
          doi = {10.1007/s00159-013-0059-2},
archivePrefix = {arXiv},
       eprint = {1209.4302},
 primaryClass = {astro-ph.HE},
       adsurl = {https://ui.adsabs.harvard.edu/abs/2013A&ARv..21...59I}
}

@INPROCEEDINGS{Paczynski1976,
       author = {{Paczynski}, B.},
        title = "{Common Envelope Binaries}",
    booktitle = {Structure and Evolution of Close Binary Systems},
         year = 1976,
       editor = {{Eggleton}, Peter and {Mitton}, Simon and {Whelan}, John},
       series = {IAU Symposium},
       volume = {73},
        month = jan,
        pages = {75},
       adsurl = {https://ui.adsabs.harvard.edu/abs/1976IAUS...73...75P}
}

@ARTICLE{Webbink1984,
       author = {{Webbink}, R.~F.},
        title = "{Double white dwarfs as progenitors of R Coronae Borealis stars and type I supernovae.}",
      journal = {\apj},
         year = 1984,
        month = feb,
       volume = {277},
        pages = {355-360},
          doi = {10.1086/161701},
       adsurl = {https://ui.adsabs.harvard.edu/abs/1984ApJ...277..355W}
}

@ARTICLE{Blaauw1961,
       author = {{Blaauw}, A.},
        title = "{On the origin of the O- and B-type stars with high velocities (the ``run-away'' stars), and some related problems}",
      journal = {\bain},
         year = 1961,
        month = may,
       volume = {15},
        pages = {265},
       adsurl = {https://ui.adsabs.harvard.edu/abs/1961BAN....15..265B}
}

@ARTICLE{Hills1983,
       author = {{Hills}, J.~G.},
        title = "{The effects of sudden mass loss and a random kick velocity produced in a supernova explosion on the dynamics of a binary star of arbitrary orbital eccentricity. Applications to X-ray binaries and to the binarypulsars.}",
      journal = {\apj},
         year = 1983,
        month = apr,
       volume = {267},
        pages = {322-333},
          doi = {10.1086/160871},
       adsurl = {https://ui.adsabs.harvard.edu/abs/1983ApJ...267..322H}
}

@ARTICLE{Kalogera1996,
       author = {{Kalogera}, Vassiliki},
        title = "{Orbital Characteristics of Binary Systems after Asymmetric Supernova Explosions}",
      journal = {\apj},
         year = 1996,
        month = nov,
       volume = {471},
        pages = {352},
          doi = {10.1086/177974},
archivePrefix = {arXiv},
       eprint = {astro-ph/9605186},
 primaryClass = {astro-ph},
       adsurl = {https://ui.adsabs.harvard.edu/abs/1996ApJ...471..352K}
}

@ARTICLE{Tauris1998,
       author = {{Tauris}, T.~M. and {Takens}, R.~J.},
        title = "{Runaway velocities of stellar components originating from disrupted binaries via asymmetric supernova explosions}",
      journal = {\aap},
         year = 1998,
        month = feb,
       volume = {330},
        pages = {1047-1059},
       adsurl = {https://ui.adsabs.harvard.edu/abs/1998A&A...330.1047T}
}

@ARTICLE{Janka2013,
       author = {{Janka}, Hans-Thomas},
        title = "{Natal kicks of stellar mass black holes by asymmetric mass ejection in fallback supernovae}",
      journal = {\mnras},
         year = 2013,
        month = sep,
       volume = {434},
       number = {2},
        pages = {1355-1361},
          doi = {10.1093/mnras/stt1106},
archivePrefix = {arXiv},
       eprint = {1306.0007},
 primaryClass = {astro-ph.SR},
       adsurl = {https://ui.adsabs.harvard.edu/abs/2013MNRAS.434.1355J}
}

@ARTICLE{Heger2003,
       author = {{Heger}, A. and {Fryer}, C.~L. and {Woosley}, S.~E. and {Langer}, N. and {Hartmann}, D.~H.},
        title = "{How Massive Single Stars End Their Life}",
      journal = {\apj},
         year = 2003,
        month = jul,
       volume = {591},
       number = {1},
        pages = {288-300},
          doi = {10.1086/375341},
archivePrefix = {arXiv},
       eprint = {astro-ph/0212469},
 primaryClass = {astro-ph},
       adsurl = {https://ui.adsabs.harvard.edu/abs/2003ApJ...591..288H}
}

@book{Silverman1986,
  author    = {Silverman, Bernard W.},
  title     = {Density Estimation for Statistics and Data Analysis},
  publisher = {Chapman and Hall},
  address   = {London},
  series    = {Monographs on Statistics and Applied Probability},
  year      = {1986}
}

@ARTICLE{Lopez2026,
       author = {{L{\'o}pez Oller}, V{\'\i}ctor and {Liu}, Boyuan and {Mapelli}, Michela and {Rinaldi}, Stefano and {Sgalletta}, Cecilia and {Bodensteiner}, Julia and {Iorio}, Giuliano and {Schupp}, Rebekka},
        title = "{Population synthesis of Be X-ray binaries in the Small Magellanic Cloud: Angular momentum recycling and stable mass transfer}",
      journal = {\aap},
         year = 2026,
        month = oct,
       volume = {714},
          eid = {A202},
        pages = {A202},
          doi = {10.1051/0004-6361/202660706},
       adsurl = {https://ui.adsabs.harvard.edu/abs/2026A&A...714A.202L}
}

@ARTICLE{Harris2009,
       author = {{Harris}, Jason and {Zaritsky}, Dennis},
        title = "{The Star Formation History of the Large Magellanic Cloud}",
      journal = {\aj},
         year = 2009,
        month = nov,
       volume = {138},
       number = {5},
        pages = {1243-1260},
          doi = {10.1088/0004-6256/138/5/1243},
archivePrefix = {arXiv},
       eprint = {0908.1422},
 primaryClass = {astro-ph.CO},
       adsurl = {https://ui.adsabs.harvard.edu/abs/2009AJ....138.1243H}
}

@ARTICLE{Deshmukh2026,
       author = {{Deshmukh}, K. and {Sana}, H. and {Verhamme}, O. and {Willcox}, R. and {Marchant}, P. and {Shenar}, T. and {Backs}, F. and {Janssens}, S. and {Ludwig}, B. and {Mahy}, L. and {Sundqvist}, J.~O. and {Villase{\~n}or}, J.~I.},
        title = "{The Tarantula massive binary monitoring: VII. The nature of the eccentric O + BH binary candidate VFTS 812}",
      journal = {\aap},
         year = 2026,
        month = feb,
       volume = {706},
          eid = {L17},
        pages = {L17},
          doi = {10.1051/0004-6361/202658872},
archivePrefix = {arXiv},
       eprint = {2602.03650},
 primaryClass = {astro-ph.SR},
       adsurl = {https://ui.adsabs.harvard.edu/abs/2026A&A...706L..17D}
}

@ARTICLE{Mahy2022,
       author = {{Mahy}, L. and {Sana}, H. and {Shenar}, T. and {Sen}, K. and {Langer}, N. and {Marchant}, P. and {Abdul-Masih}, M. and {Banyard}, G. and {Bodensteiner}, J. and {Bowman}, D.~M. and {Dsilva}, K. and {Fabry}, M. and {Hawcroft}, C. and {Janssens}, S. and {Van Reeth}, T. and {Eldridge}, C.},
        title = "{Identifying quiescent compact objects in massive Galactic single-lined spectroscopic binaries}",
      journal = {\aap},
         year = 2022,
        month = aug,
       volume = {664},
          eid = {A159},
        pages = {A159},
          doi = {10.1051/0004-6361/202243147},
archivePrefix = {arXiv},
       eprint = {2207.07752},
 primaryClass = {astro-ph.SR},
       adsurl = {https://ui.adsabs.harvard.edu/abs/2022A&A...664A.159M}
}

@ARTICLE{Shenar2024,
       author = {{Shenar}, T. and {Bodensteiner}, J. and {Sana}, H. and {Crowther}, P.~A. and {Lennon}, D.~J. and {Abdul-Masih}, M. and {Almeida}, L.~A. and {Backs}, F. and {Berlanas}, S.~R. and {Bernini-Peron}, M. and {Bestenlehner}, J.~M. and {Bowman}, D.~M. and {Bronner}, V.~A. and {Britavskiy}, N. and {de Koter}, A. and {de Mink}, S.~E. and {Deshmukh}, K. and {Evans}, C.~J. and {Fabry}, M. and {Gieles}, M. and {Gilkis}, A. and {Gonz{\'a}lez-Tor{\`a}}, G. and {Gr{\"a}fener}, G. and {G{\"o}tberg}, Y. and {Hawcroft}, C. and {H{\'e}nault-Brunet}, V. and {Herrero}, A. and {Holgado}, G. and {Janssens}, S. and {Johnston}, C. and {Josiek}, J. and {Justham}, S. and {Kalari}, V.~M. and {Katabi}, Z.~Z. and {Keszthelyi}, Z. and {Klencki}, J. and {Kub{\'a}t}, J. and {Kub{\'a}tov{\'a}}, B. and {Langer}, N. and {Lefever}, R.~R. and {Ludwig}, B. and {Mackey}, J. and {Mahy}, L. and {Ma{\'\i}z Apell{\'a}niz}, J. and {Mandel}, I. and {Maravelias}, G. and {Marchant}, P. and {Menon}, A. and {Najarro}, F. and {Oskinova}, L.~M. and {O'Grady}, A.~J.~G. and {Ovadia}, R. and {Patrick}, L.~R. and {Pauli}, D. and {Pawlak}, M. and {Ramachandran}, V. and {Renzo}, M. and {Rocha}, D.~F. and {Sander}, A.~A.~C. and {Sayada}, T. and {Schneider}, F.~R.~N. and {Schootemeijer}, A. and {Sch{\"o}sser}, E.~C. and {Sch{\"u}rmann}, C. and {Sen}, K. and {Shahaf}, S. and {Sim{\'o}n-D{\'\i}az}, S. and {Stoop}, M. and {Toonen}, S. and {Tramper}, F. and {van Loon}, J. Th. and {Valli}, R. and {van Son}, L.~A.~C. and {Vigna-G{\'o}mez}, A. and {Villase{\~n}or}, J.~I. and {Vink}, J.~S. and {Wang}, C. and {Willcox}, R.},
        title = "{Binarity at LOw Metallicity (BLOeM): A spectroscopic VLT monitoring survey of massive stars in the SMC}",
      journal = {\aap},
         year = 2024,
        month = oct,
       volume = {690},
          eid = {A289},
        pages = {A289},
          doi = {10.1051/0004-6361/202451586},
archivePrefix = {arXiv},
       eprint = {2407.14593},
 primaryClass = {astro-ph.SR},
       adsurl = {https://ui.adsabs.harvard.edu/abs/2024A&A...690A.289S}
}

@ARTICLE{Scherbak2025,
       author = {{Scherbak}, Peter and {Lu}, Wenbin and {Fuller}, Jim},
        title = "{Rapid Binary Mass Transfer: Circumbinary Outflows and Angular Momentum Losses}",
      journal = {\apj},
         year = 2025,
        month = sep,
       volume = {990},
       number = {2},
          eid = {172},
        pages = {172},
          doi = {10.3847/1538-4357/adf067},
archivePrefix = {arXiv},
       eprint = {2505.21264},
 primaryClass = {astro-ph.SR},
       adsurl = {https://ui.adsabs.harvard.edu/abs/2025ApJ...990..172S}
}

@ARTICLE{Tauris2015,
       author = {{Tauris}, Thomas M. and {Langer}, Norbert and {Podsiadlowski}, Philipp},
        title = "{Ultra-stripped supernovae: progenitors and fate}",
      journal = {\mnras},
         year = 2015,
        month = aug,
       volume = {451},
       number = {2},
        pages = {2123-2144},
          doi = {10.1093/mnras/stv990},
archivePrefix = {arXiv},
       eprint = {1505.00270},
 primaryClass = {astro-ph.SR},
       adsurl = {https://ui.adsabs.harvard.edu/abs/2015MNRAS.451.2123T}
}

@ARTICLE{Munoz2019,
       author = {{Mu{\~n}oz}, Diego J. and {Miranda}, Ryan and {Lai}, Dong},
        title = "{Hydrodynamics of Circumbinary Accretion: Angular Momentum Transfer and Binary Orbital Evolution}",
      journal = {\apj},
         year = 2019,
        month = jan,
       volume = {871},
       number = {1},
          eid = {84},
        pages = {84},
          doi = {10.3847/1538-4357/aaf867},
archivePrefix = {arXiv},
       eprint = {1810.04676},
 primaryClass = {astro-ph.HE},
       adsurl = {https://ui.adsabs.harvard.edu/abs/2019ApJ...871...84M}
}

@ARTICLE{Munoz2020,
       author = {{Mu{\~n}oz}, Diego J. and {Lai}, Dong and {Kratter}, Kaitlin and {Miranda}, Ryan},
        title = "{Circumbinary Accretion from Finite and Infinite Disks}",
      journal = {\apj},
         year = 2020,
        month = feb,
       volume = {889},
       number = {2},
          eid = {114},
        pages = {114},
          doi = {10.3847/1538-4357/ab5d33},
archivePrefix = {arXiv},
       eprint = {1910.04763},
 primaryClass = {astro-ph.HE},
       adsurl = {https://ui.adsabs.harvard.edu/abs/2020ApJ...889..114M}
}

@ARTICLE{Dittmann2022,
       author = {{Dittmann}, Alexander J. and {Ryan}, Geoffrey},
        title = "{A survey of disc thickness and viscosity in circumbinary accretion: Binary evolution, variability, and disc morphology}",
      journal = {\mnras},
         year = 2022,
        month = jul,
       volume = {513},
       number = {4},
        pages = {6158-6176},
          doi = {10.1093/mnras/stac935},
archivePrefix = {arXiv},
       eprint = {2201.07816},
 primaryClass = {astro-ph.HE},
       adsurl = {https://ui.adsabs.harvard.edu/abs/2022MNRAS.513.6158D}
}

@ARTICLE{Wang2022,
       author = {{Wang}, Lile and {Li}, Xinyu},
        title = "{Dynamical Effects of Colliding Outflows in Binary Systems}",
      journal = {\apj},
         year = 2022,
        month = jun,
       volume = {932},
       number = {2},
          eid = {108},
        pages = {108},
          doi = {10.3847/1538-4357/ac6ce6},
archivePrefix = {arXiv},
       eprint = {2203.02615},
 primaryClass = {astro-ph.SR},
       adsurl = {https://ui.adsabs.harvard.edu/abs/2022ApJ...932..108W}
}

@ARTICLE{Lai2023,
       author = {{Lai}, Dong and {Mu{\~n}oz}, Diego J.},
        title = "{Circumbinary Accretion: From Binary Stars to Massive Binary Black Holes}",
      journal = {\araa},
         year = 2023,
        month = aug,
       volume = {61},
        pages = {517-560},
          doi = {10.1146/annurev-astro-052622-022933},
archivePrefix = {arXiv},
       eprint = {2211.00028},
 primaryClass = {astro-ph.HE},
       adsurl = {https://ui.adsabs.harvard.edu/abs/2023ARA&A..61..517L}
}

@ARTICLE{Mapelli2026,
       author = {{Mapelli}, Michela and {Sgalletta}, Cecilia and {M{\"u}ller-Horn}, Johanna and {Iorio}, Giuliano and {Rinaldi}, Stefano and {Burt}, Christian and {Mar{\'\i}n Pina}, Daniel and {Romagnolo}, Amedeo},
        title = "{The role of accretion efficiency, natal kicks, and angular momentum transport in the formation of the Gaia black holes}",
      journal = {\aap},
         year = 2026,
        month = sep,
       volume = {713},
          eid = {A58},
        pages = {A58},
          doi = {10.1051/0004-6361/202660419},
archivePrefix = {arXiv},
       eprint = {2604.12839},
 primaryClass = {astro-ph.HE},
       adsurl = {https://ui.adsabs.harvard.edu/abs/2026A&A...713A..58M}
}

@ARTICLE{VignaGomez2024,
       author = {{Vigna-G{\'o}mez}, Alejandro and {Willcox}, Reinhold and {Tamborra}, Irene and {Mandel}, Ilya and {Renzo}, Mathieu and {Wagg}, Tom and {Janka}, Hans-Thomas and {Kresse}, Daniel and {Bodensteiner}, Julia and {Shenar}, Tomer and {Tauris}, Thomas M.},
        title = "{Constraints on Neutrino Natal Kicks from Black-Hole Binary VFTS 243}",
      journal = {\prl},
         year = 2024,
        month = may,
       volume = {132},
       number = {19},
          eid = {191403},
        pages = {191403},
          doi = {10.1103/PhysRevLett.132.191403},
archivePrefix = {arXiv},
       eprint = {2310.01509},
 primaryClass = {astro-ph.HE},
       adsurl = {https://ui.adsabs.harvard.edu/abs/2024PhRvL.132s1403V}
}

@ARTICLE{Doran2013,
       author = {{Doran}, E.~I. and {Crowther}, P.~A. and {de Koter}, A. and {Evans}, C.~J. and {McEvoy}, C. and {Walborn}, N.~R. and {Bastian}, N. and {Bestenlehner}, J.~M. and {Gr{\"a}fener}, G. and {Herrero}, A. and {K{\"o}hler}, K. and {Ma{\'\i}z Apell{\'a}niz}, J. and {Najarro}, F. and {Puls}, J. and {Sana}, H. and {Schneider}, F.~R.~N. and {Taylor}, W.~D. and {van Loon}, J. Th. and {Vink}, J.~S.},
        title = "{The VLT-FLAMES Tarantula Survey. XI. A census of the hot luminous stars and their feedback in 30 Doradus}",
      journal = {\aap},
         year = 2013,
        month = oct,
       volume = {558},
          eid = {A134},
        pages = {A134},
          doi = {10.1051/0004-6361/201321824},
archivePrefix = {arXiv},
       eprint = {1308.3412},
 primaryClass = {astro-ph.SR},
       adsurl = {https://ui.adsabs.harvard.edu/abs/2013A&A...558A.134D}
}

@ARTICLE{MillerJones2021,
       author = {{Miller-Jones}, James C.~A. and {Bahramian}, Arash and {Orosz}, Jerome A. and {Mandel}, Ilya and {Gou}, Lijun and {Maccarone}, Thomas J. and {Neijssel}, Coenraad J. and {Zhao}, Xueshan and {Zi{\'o}{\l}kowski}, Janusz and {Reid}, Mark J. and {Uttley}, Phil and {Zheng}, Xueying and {Byun}, Do-Young and {Dodson}, Richard and {Grinberg}, Victoria and {Jung}, Taehyun and {Kim}, Jeong-Sook and {Marcote}, Benito and {Markoff}, Sera and {Rioja}, Mar{\'\i}a J. and {Rushton}, Anthony P. and {Russell}, David M. and {Sivakoff}, Gregory R. and {Tetarenko}, Alexandra J. and {Tudose}, Valeriu and {Wilms}, Joern},
        title = "{Cygnus X-1 contains a 21-solar mass black hole{\textemdash}Implications for massive star winds}",
      journal = {Science},
         year = 2021,
        month = mar,
       volume = {371},
       number = {6533},
        pages = {1046-1049},
          doi = {10.1126/science.abb3363},
archivePrefix = {arXiv},
       eprint = {2102.09091},
 primaryClass = {astro-ph.HE},
       adsurl = {https://ui.adsabs.harvard.edu/abs/2021Sci...371.1046M}
}

@ARTICLE{Orosz2011,
       author = {{Orosz}, Jerome A. and {McClintock}, Jeffrey E. and {Aufdenberg}, Jason P. and {Remillard}, Ronald A. and {Reid}, Mark J. and {Narayan}, Ramesh and {Gou}, Lijun},
        title = "{The Mass of the Black Hole in Cygnus X-1}",
      journal = {\apj},
         year = 2011,
        month = dec,
       volume = {742},
       number = {2},
          eid = {84},
        pages = {84},
          doi = {10.1088/0004-637X/742/2/84},
archivePrefix = {arXiv},
       eprint = {1106.3689},
 primaryClass = {astro-ph.HE},
       adsurl = {https://ui.adsabs.harvard.edu/abs/2011ApJ...742...84O}
}

@ARTICLE{Mirabel2003,
       author = {{Mirabel}, I. F{\'e}lix and {Rodrigues}, Irapuan},
        title = "{Formation of a Black Hole in the Dark}",
      journal = {Science},
         year = 2003,
        month = may,
       volume = {300},
       number = {5622},
        pages = {1119-1121},
          doi = {10.1126/science.1083451},
archivePrefix = {arXiv},
       eprint = {astro-ph/0305205},
 primaryClass = {astro-ph},
       adsurl = {https://ui.adsabs.harvard.edu/abs/2003Sci...300.1119M}
}

@ARTICLE{Wong2012,
       author = {{Wong}, Tsing-Wai and {Valsecchi}, Francesca and {Fragos}, Tassos and {Kalogera}, Vassiliki},
        title = "{Understanding Compact Object Formation and Natal Kicks. III. The Case of Cygnus X-1}",
      journal = {\apj},
         year = 2012,
        month = mar,
       volume = {747},
       number = {2},
          eid = {111},
        pages = {111},
          doi = {10.1088/0004-637X/747/2/111},
archivePrefix = {arXiv},
       eprint = {1107.5585},
 primaryClass = {astro-ph.HE},
       adsurl = {https://ui.adsabs.harvard.edu/abs/2012ApJ...747..111W}
}

@ARTICLE{Evans2011,
       author = {{Evans}, C.~J. and {Taylor}, W.~D. and {H{\'e}nault-Brunet}, V. and {Sana}, H. and {de Koter}, A. and {Sim{\'o}n-D{\'\i}az}, S. and {Carraro}, G. and {Bagnoli}, T. and {Bastian}, N. and {Bestenlehner}, J.~M. and {Bonanos}, A.~Z. and {Bressert}, E. and {Brott}, I. and {Campbell}, M.~A. and {Cantiello}, M. and {Clark}, J.~S. and {Costa}, E. and {Crowther}, P.~A. and {de Mink}, S.~E. and {Doran}, E. and {Dufton}, P.~L. and {Dunstall}, P.~R. and {Friedrich}, K. and {Garcia}, M. and {Gieles}, M. and {Gr{\"a}fener}, G. and {Herrero}, A. and {Howarth}, I.~D. and {Izzard}, R.~G. and {Langer}, N. and {Lennon}, D.~J. and {Ma{\'\i}z Apell{\'a}niz}, J. and {Markova}, N. and {Najarro}, F. and {Puls}, J. and {Ramirez}, O.~H. and {Sab{\'\i}n-Sanjuli{\'a}n}, C. and {Smartt}, S.~J. and {Stroud}, V.~E. and {van Loon}, J. Th. and {Vink}, J.~S. and {Walborn}, N.~R.},
        title = "{The VLT-FLAMES Tarantula Survey. I. Introduction and observational overview}",
      journal = {\aap},
         year = 2011,
        month = jun,
       volume = {530},
          eid = {A108},
        pages = {A108},
          doi = {10.1051/0004-6361/201116782},
archivePrefix = {arXiv},
       eprint = {1103.5386},
 primaryClass = {astro-ph.SR},
       adsurl = {https://ui.adsabs.harvard.edu/abs/2011A&A...530A.108E}
}

@ARTICLE{Almeida2017,
       author = {{Almeida}, L.~A. and {Sana}, H. and {Taylor}, W. and {Barb{\'a}}, R. and {Bonanos}, A.~Z. and {Crowther}, P. and {Damineli}, A. and {de Koter}, A. and {de Mink}, S.~E. and {Evans}, C.~J. and {Gieles}, M. and {Grin}, N.~J. and {H{\'e}nault-Brunet}, V. and {Langer}, N. and {Lennon}, D. and {Lockwood}, S. and {Ma{\'\i}z Apell{\'a}niz}, J. and {Moffat}, A.~F.~J. and {Neijssel}, C. and {Norman}, C. and {Ram{\'\i}rez-Agudelo}, O.~H. and {Richardson}, N.~D. and {Schootemeijer}, A. and {Shenar}, T. and {Soszy{\'n}ski}, I. and {Tramper}, F. and {Vink}, J.~S.},
        title = "{The Tarantula Massive Binary Monitoring. I. Observational campaign and OB-type spectroscopic binaries}",
      journal = {\aap},
         year = 2017,
        month = feb,
       volume = {598},
          eid = {A84},
        pages = {A84},
          doi = {10.1051/0004-6361/201629844},
archivePrefix = {arXiv},
       eprint = {1610.03500},
 primaryClass = {astro-ph.SR},
       adsurl = {https://ui.adsabs.harvard.edu/abs/2017A&A...598A..84A}
}

@ARTICLE{Licquia2015,
       author = {{Licquia}, Timothy C. and {Newman}, Jeffrey A.},
        title = "{Improved Estimates of the Milky Way's Stellar Mass and Star Formation Rate from Hierarchical Bayesian Meta-Analysis}",
      journal = {\apj},
         year = 2015,
        month = jun,
       volume = {806},
       number = {1},
          eid = {96},
        pages = {96},
          doi = {10.1088/0004-637X/806/1/96},
archivePrefix = {arXiv},
       eprint = {1407.1078},
 primaryClass = {astro-ph.GA},
       adsurl = {https://ui.adsabs.harvard.edu/abs/2015ApJ...806...96L}
}

@ARTICLE{Atri2019,
       author = {{Atri}, P. and {Miller-Jones}, J.~C.~A. and {Bahramian}, A. and {Plotkin}, R.~M. and {Jonker}, P.~G. and {Nelemans}, G. and {Maccarone}, T.~J. and {Sivakoff}, G.~R. and {Deller}, A.~T. and {Chaty}, S. and {Torres}, M.~A.~P. and {Horiuchi}, S. and {McCallum}, J. and {Natusch}, T. and {Phillips}, C.~J. and {Stevens}, J. and {Weston}, S.},
        title = "{Potential kick velocity distribution of black hole X-ray binaries and implications for natal kicks}",
      journal = {\mnras},
         year = 2019,
        month = nov,
       volume = {489},
       number = {3},
        pages = {3116-3134},
          doi = {10.1093/mnras/stz2335},
archivePrefix = {arXiv},
       eprint = {1908.07199},
 primaryClass = {astro-ph.HE},
       adsurl = {https://ui.adsabs.harvard.edu/abs/2019MNRAS.489.3116A}
}

@ARTICLE{vandenHeuvel2017,
       author = {{van den Heuvel}, E.~P.~J. and {Portegies Zwart}, S.~F. and {de Mink}, S.~E.},
        title = "{Forming short-period Wolf-Rayet X-ray binaries and double black holes through stable mass transfer}",
      journal = {\mnras},
         year = 2017,
        month = nov,
       volume = {471},
       number = {4},
        pages = {4256-4264},
          doi = {10.1093/mnras/stx1430},
archivePrefix = {arXiv},
       eprint = {1701.02355},
 primaryClass = {astro-ph.SR},
       adsurl = {https://ui.adsabs.harvard.edu/abs/2017MNRAS.471.4256V}
}

@ARTICLE{Marchant2021,
       author = {{Marchant}, Pablo and {Pappas}, Kaliro{\"e} M.~W. and {Gallegos-Garcia}, Monica and {Berry}, Christopher P.~L. and {Taam}, Ronald E. and {Kalogera}, Vicky and {Podsiadlowski}, Philipp},
        title = "{The role of mass transfer and common envelope evolution in the formation of merging binary black holes}",
      journal = {\aap},
         year = 2021,
        month = jun,
       volume = {650},
          eid = {A107},
        pages = {A107},
          doi = {10.1051/0004-6361/202039992},
archivePrefix = {arXiv},
       eprint = {2103.09243},
 primaryClass = {astro-ph.SR},
       adsurl = {https://ui.adsabs.harvard.edu/abs/2021A&A...650A.107M}
}

@ARTICLE{Bodensteiner2020,
       author = {{Bodensteiner}, J. and {Shenar}, T. and {Mahy}, L. and {Fabry}, M. and {Marchant}, P. and {Abdul-Masih}, M. and {Banyard}, G. and {Bowman}, D.~M. and {Dsilva}, K. and {Frost}, A.~J. and {Hawcroft}, C. and {Reggiani}, M. and {Sana}, H.},
        title = "{Is HR 6819 a triple system containing a black hole?. An alternative explanation}",
      journal = {\aap},
         year = 2020,
        month = sep,
       volume = {641},
          eid = {A43},
        pages = {A43},
          doi = {10.1051/0004-6361/202038682},
archivePrefix = {arXiv},
       eprint = {2006.10770},
 primaryClass = {astro-ph.SR},
       adsurl = {https://ui.adsabs.harvard.edu/abs/2020A&A...641A..43B}
}

@ARTICLE{ElBadry2021,
       author = {{El-Badry}, Kareem and {Quataert}, Eliot},
        title = "{A stripped-companion origin for Be stars: clues from the putative black holes HR 6819 and LB-1}",
      journal = {\mnras},
         year = 2021,
        month = apr,
       volume = {502},
       number = {3},
        pages = {3436-3455},
          doi = {10.1093/mnras/stab285},
archivePrefix = {arXiv},
       eprint = {2006.11974},
 primaryClass = {astro-ph.SR},
       adsurl = {https://ui.adsabs.harvard.edu/abs/2021MNRAS.502.3436E}
}

@ARTICLE{MandelMuller2020,
       author = {{Mandel}, Ilya and {M{\"u}ller}, Bernhard},
        title = "{Simple recipes for compact remnant masses and natal kicks}",
      journal = {\mnras},
         year = 2020,
        month = dec,
       volume = {499},
       number = {3},
        pages = {3214-3221},
          doi = {10.1093/mnras/staa3043},
archivePrefix = {arXiv},
       eprint = {2006.08360},
 primaryClass = {astro-ph.HE},
       adsurl = {https://ui.adsabs.harvard.edu/abs/2020MNRAS.499.3214M}
}

@ARTICLE{Klencki2021,
       author = {{Klencki}, Jakub and {Nelemans}, Gijs and {Istrate}, Alina G. and {Chruslinska}, Martyna},
        title = "{It has to be cool: Supergiant progenitors of binary black hole mergers from common-envelope evolution}",
      journal = {\aap},
         year = 2021,
        month = jan,
       volume = {645},
          eid = {A54},
        pages = {A54},
          doi = {10.1051/0004-6361/202038707},
archivePrefix = {arXiv},
       eprint = {2006.11286},
 primaryClass = {astro-ph.SR},
       adsurl = {https://ui.adsabs.harvard.edu/abs/2021A&A...645A..54K}
}

@ARTICLE{Janssens2022,
       author = {{Janssens}, S. and {Shenar}, T. and {Sana}, H. and {Faigler}, S. and {Langer}, N. and {Marchant}, P. and {Mazeh}, T. and {Sch{\"u}rmann}, C. and {Shahaf}, S.},
        title = "{Uncovering astrometric black hole binaries with massive main-sequence companions with Gaia}",
      journal = {\aap},
         year = 2022,
        month = feb,
       volume = {658},
          eid = {A129},
        pages = {A129},
          doi = {10.1051/0004-6361/202141866},
archivePrefix = {arXiv},
       eprint = {2111.06427},
 primaryClass = {astro-ph.SR},
       adsurl = {https://ui.adsabs.harvard.edu/abs/2022A&A...658A.129J}
}

@ARTICLE{Brandt1995,
       author = {{Brandt}, Niel and {Podsiadlowski}, Philipp},
        title = "{The effects of high-velocity supernova kicks on the orbital properties and sky distributions of neutron-star binaries}",
      journal = {\mnras},
         year = 1995,
        month = may,
       volume = {274},
       number = {2},
        pages = {461-484},
          doi = {10.1093/mnras/274.2.461},
       adsurl = {https://ui.adsabs.harvard.edu/abs/1995MNRAS.274..461B}
}

@ARTICLE{Boco2026,
       author = {{Boco}, Lumen and {Bosi}, Michele and {Sgalletta}, Cecilia and {Romagnolo}, Amedeo and {Mapelli}, Michela},
        title = "{Can current models predict the local black hole merger rate?}",
      journal = {\aap},
         year = 2026,
        month = oct,
       volume = {714},
          eid = {A466},
        pages = {A466},
          doi = {10.1051/0004-6361/202661221},
archivePrefix = {arXiv},
       eprint = {2606.02725},
 primaryClass = {astro-ph.HE},
       adsurl = {https://ui.adsabs.harvard.edu/abs/2026A&A...714A.466B}
}

@ARTICLE{Shariat2026,
       author = {{Shariat}, Cheyanne and {El-Badry}, Kareem and {Naoz}, Smadar},
        title = "{A concordance model of neutron star kicks}",
      journal = {arXiv e-prints},
         year = 2026,
        month = oct,
          eid = {arXiv:2610.04005},
        pages = {arXiv:2610.04005},
          doi = {10.48550/arXiv.2610.04005},
archivePrefix = {arXiv},
       eprint = {2610.04005},
 primaryClass = {astro-ph.HE},
       adsurl = {https://ui.adsabs.harvard.edu/abs/2026arXiv261004005S}
}

@ARTICLE{MullerHorn2026,
  author = {{M{\"u}ller-Horn}, J. and {Rix}, H.-W. and {Shahaf}, S. and {Pennell}, B. and {Zari}, E. and {Ram{\'\i}rez-Tannus}, M.~C. and {Farah}, A. and {Essick}, R. and {Villase{\~n}or}, J.~I. and {Blanton}, M.~R. and {Fern{\'a}ndez-Trincado}, J.~G. and {Kollmeier}, J.~A. and {Lam}, C. and {Maltsev}, K. and {Roman-Lopes}, A. and {Schneider}, D.~P. and {Tkachenko}, A.},
  title = "{An upper limit on Galactic OB+black hole binaries from SDSS-V}",
  journal = {arXiv e-prints},
  year = 2026,
  month = oct,
  eid = {arXiv:2610.17253},
  pages = {arXiv:2610.17253},
  archivePrefix = {arXiv},
  eprint = {2610.17253},
  primaryClass = {astro-ph.SR},
  adsurl = {https://ui.adsabs.harvard.edu/abs/2026arXiv261017253M}
}

@ARTICLE{Klencki2020,
       author = {{Klencki}, Jakub and {Nelemans}, Gijs and {Istrate}, Alina G. and {Pols}, Onno},
        title = "{Massive donors in interacting binaries: effect of metallicity}",
      journal = {\aap},
         year = 2020,
        month = jun,
       volume = {638},
          eid = {A55},
        pages = {A55},
          doi = {10.1051/0004-6361/202037694},
archivePrefix = {arXiv},
       eprint = {2004.00628},
 primaryClass = {astro-ph.SR},
       adsurl = {https://scixplorer.org/abs/2020A&A...638A..55K}
}

@ARTICLE{Klencki2022,
       author = {{Klencki}, Jakub and {Istrate}, Alina and {Nelemans}, Gijs and {Pols}, Onno},
        title = "{Partial-envelope stripping and nuclear-timescale mass transfer from evolved supergiants at low metallicity}",
      journal = {\aap},
         year = 2022,
        month = jun,
       volume = {662},
          eid = {A56},
        pages = {A56},
          doi = {10.1051/0004-6361/202142701},
archivePrefix = {arXiv},
       eprint = {2111.10271},
 primaryClass = {astro-ph.SR},
       adsurl = {https://scixplorer.org/abs/2022A&A...662A..56K}
}

@ARTICLE{Ge2024,
       author = {{Ge}, Hongwei and {Tout}, Christopher A. and {Chen}, Xuefei and {Wang}, Song and {Xiong}, Jianping and {Zhang}, Lifu and {Li}, Zhenwei and {Liu}, Qingzhong and {Han}, Zhanwen},
        title = "{Adiabatic Mass Loss in Binary Stars. V. Effects of Metallicity and Nonconservative Mass Transfer{\textemdash}Application in High Mass X-Ray Binaries}",
      journal = {\apj},
         year = 2024,
        month = nov,
       volume = {975},
       number = {2},
          eid = {254},
        pages = {254},
          doi = {10.3847/1538-4357/ad7ea6},
archivePrefix = {arXiv},
       eprint = {2408.16350},
 primaryClass = {astro-ph.SR},
       adsurl = {https://scixplorer.org/abs/2024ApJ...975..254G}
}

@ARTICLE{Sen2026,
       author = {{Sen}, Koushik and {Renzo}, Mathieu and {Jin}, Harim and {Langer}, Norbert and {Schootemeijer}, Abel and {Villase{\~n}or}, Jaime I. and {Mahy}, Laurent and {Grichener}, Aldana and {Shah}, Neev and {Wang}, Chen and et al.},
        title = "{Interacting Binaries on the Main Sequence as In Situ Tracers of Mass-transfer Efficiency and Stability}",
      journal = {\apj},
         year = 2026,
        month = mar,
       volume = {1000},
       number = {1},
          eid = {2},
        pages = {2},
          doi = {10.3847/1538-4357/ae40fc},
archivePrefix = {arXiv},
       eprint = {2511.15347},
 primaryClass = {astro-ph.SR},
       adsurl = {https://scixplorer.org/abs/2026ApJ..1000....2S}
}

@ARTICLE{janssens2026candidatesobbh,
       author = {{Janssens}, S. and {Sana}, H. and {Vrancken}, J. and {Deshmukh}, K. and {Ludwig}, B. and {Pauli}, D. and {Tak{\'a}cs}, D. and {Mahy}, L. and {Varga}, V.},
        title = "{A Gaia DR4 catalogue of candidate OB + black hole binaries}",
      journal = {arXiv e-prints},
         year = 2026,
        month = dec,
          eid = {arXiv:2612.10109},
        pages = {arXiv:2612.10109},
archivePrefix = {arXiv},
       eprint = {2612.10109},
 primaryClass = {astro-ph.SR},
       adsurl = {https://scixplorer.org/abs/2026arXiv261210109J}
}

@ARTICLE{GaiaMazeh2026,
       author = {{Gaia Collaboration} and {Mazeh}, T. and {Panuzzo}, P. and {Holl}, B. and {El-Badry}, K. and {Babusiaux}, C. and {Bastian}, U. and {Binnenfeld}, A. and {Eyer}, L. and {Jorissen}, A. and et al.},
        title = "{Gaia Data Release 4: Dormant black holes discovered in binaries}",
      journal = {arXiv e-prints},
         year = 2026,
        month = dec,
          eid = {arXiv:2612.04279},
        pages = {arXiv:2612.04279},
          doi = {10.48550/arXiv.2612.04279},
archivePrefix = {arXiv},
       eprint = {2612.04279},
 primaryClass = {astro-ph.SR},
       adsurl = {https://scixplorer.org/abs/2026arXiv261204279G}
}

@ARTICLE{VivancoCadiz2026,
       author = {{Vivanco C{\'a}diz}, Felipe and {Artale}, M. Celeste and {Masetti}, Nicola and {Escobar}, Gaston and {Iorio}, Giuliano and {Kumar}, Ankit and {Liu}, Boyuan and {Mapelli}, Michela},
        title = "{Linking high-mass X-ray binaries to binary compact object mergers in Milky Way-like galaxies}",
      journal = {arXiv e-prints},
         year = 2026,
        month = aug,
          eid = {arXiv:2608.23945},
        pages = {arXiv:2608.23945},
          doi = {10.48550/arXiv.2608.23945},
archivePrefix = {arXiv},
       eprint = {2608.23945},
 primaryClass = {astro-ph.HE},
       adsurl = {https://scixplorer.org/abs/2026arXiv260823945V}
}

@ARTICLE{DashwoodBrown2026,
       author = {{Dashwood Brown}, Cordelia and {Gandhi}, Poshak and {Knigge}, Christian and {Zhao}, Yue and {Charles}, Phil and {Breivik}, Katelyn and {Nuchvanichakul}, Pornisara and {Malu}, Siddharth},
        title = "{Natal Kicks of Compact Binaries: II. Neutron-star and black-hole systems share similar kick distributions}",
      journal = {arXiv e-prints},
         year = 2026,
        month = nov,
          eid = {arXiv:2611.14680},
        pages = {arXiv:2611.14680},
          doi = {10.48550/arXiv.2611.14680},
archivePrefix = {arXiv},
       eprint = {2611.14680},
 primaryClass = {astro-ph.HE},
       adsurl = {https://scixplorer.org/abs/2026arXiv261114680D}
}

@ARTICLE{Zhao2023,
       author = {{Zhao}, Yue and {Gandhi}, Poshak and {Dashwood Brown}, Cordelia and {Knigge}, Christian and {Charles}, Phil A. and {Maccarone}, Thomas J. and {Nuchvanichakul}, Pornisara},
        title = "{Evidence for mass-dependent peculiar velocities in compact object binaries: towards better constraints on natal kicks}",
      journal = {\mnras},
         year = 2023,
        month = oct,
       volume = {525},
       number = {1},
        pages = {1498-1519},
          doi = {10.1093/mnras/stad2226},
archivePrefix = {arXiv},
       eprint = {2307.06430},
 primaryClass = {astro-ph.HE},
       adsurl = {https://scixplorer.org/abs/2023MNRAS.525.1498Z}
}

@ARTICLE{Nuchvanichakul2025,
       author = {{Nuchvanichakul}, Pornisara and {Gandhi}, Poshak and {Knigge}, Christian and {Zhao}, Yue and {Irawati}, Puji and {Wannawichian}, Suwicha and {Brown}, Cordelia Dashwood},
        title = "{Further evidence for natal kick segregation by spectral type in high-mass X-ray binaries}",
      journal = {\mnras},
         year = 2025,
        month = oct,
       volume = {543},
       number = {2},
        pages = {1705-1726},
          doi = {10.1093/mnras/staf1506},
archivePrefix = {arXiv},
       eprint = {2509.10221},
 primaryClass = {astro-ph.HE},
       adsurl = {https://scixplorer.org/abs/2025MNRAS.543.1705N}
}

@ARTICLE{Kushnir2017,
       author = {{Kushnir}, Doron and {Zaldarriaga}, Matias and {Kollmeier}, Juna A. and {Waldman}, Roni},
        title = "{Dynamical tides reexpressed}",
      journal = {\mnras},
         year = 2017,
        month = may,
       volume = {467},
       number = {2},
        pages = {2146-2149},
          doi = {10.1093/mnras/stx255},
archivePrefix = {arXiv},
       eprint = {1605.03810},
 primaryClass = {astro-ph.SR},
       adsurl = {https://scixplorer.org/abs/2017MNRAS.467.2146K}
}

@ARTICLE{Qin2018,
       author = {{Qin}, Y. and {Fragos}, T. and {Meynet}, G. and {Andrews}, J. and {S{\o}rensen}, M. and {Song}, H.~F.},
        title = "{The spin of the second-born black hole in coalescing binary black holes}",
      journal = {\aap},
         year = 2018,
        month = aug,
       volume = {616},
          eid = {A28},
        pages = {A28},
          doi = {10.1051/0004-6361/201832839},
archivePrefix = {arXiv},
       eprint = {1802.05738},
 primaryClass = {astro-ph.SR},
       adsurl = {https://scixplorer.org/abs/2018A&A...616A..28Q}
}

@ARTICLE{Yoon2010,
       author = {{Yoon}, S.-C. and {Woosley}, S.~E. and {Langer}, N.},
        title = "{Type Ib/c Supernovae in Binary Systems. I. Evolution and Properties of the Progenitor Stars}",
      journal = {\apj},
         year = 2010,
        month = dec,
       volume = {725},
       number = {1},
        pages = {940-954},
          doi = {10.1088/0004-637X/725/1/940},
archivePrefix = {arXiv},
       eprint = {1004.0843},
 primaryClass = {astro-ph.SR},
       adsurl = {https://scixplorer.org/abs/2010ApJ...725..940Y}
}

\clearpage

\appendix

\section{Preferred population without the number-count constraint}
\label{app:without-count}

\begin{figure*}[!htbp]
\centering
\includegraphics[width=0.91\textwidth,height=0.82\textheight,keepaspectratio]{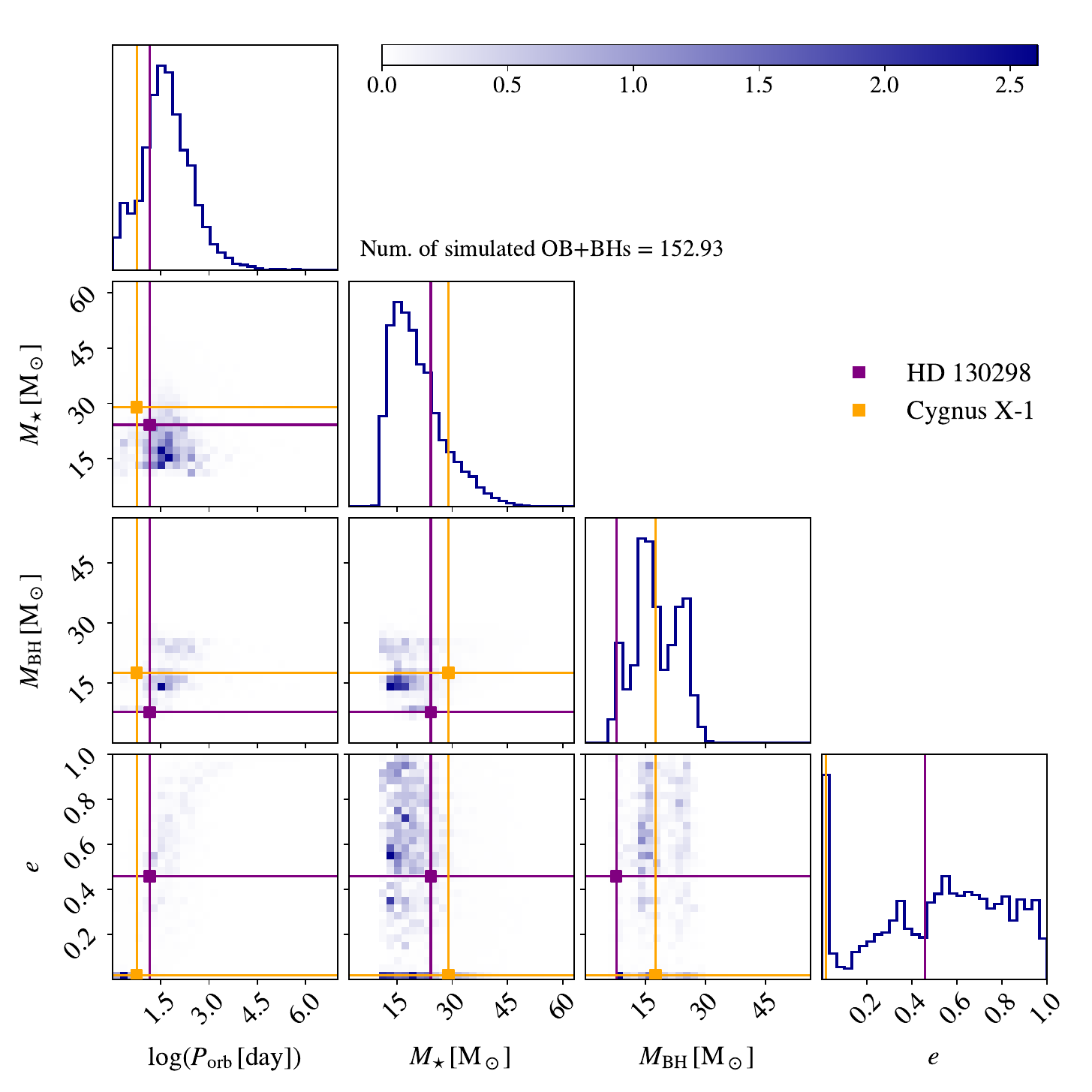}
\caption{Observable MW population of the highest-likelihood model, which is preferred when the 30~Doradus number-count constraint is not imposed. Plot conventions follow Figure~\ref{fig:count-mw}. The expected number of observable systems is $152.93$.}
\label{fig:without-mw}
\end{figure*}

\begin{figure*}[!htbp]
\centering
\includegraphics[width=0.91\textwidth,height=0.82\textheight,keepaspectratio]{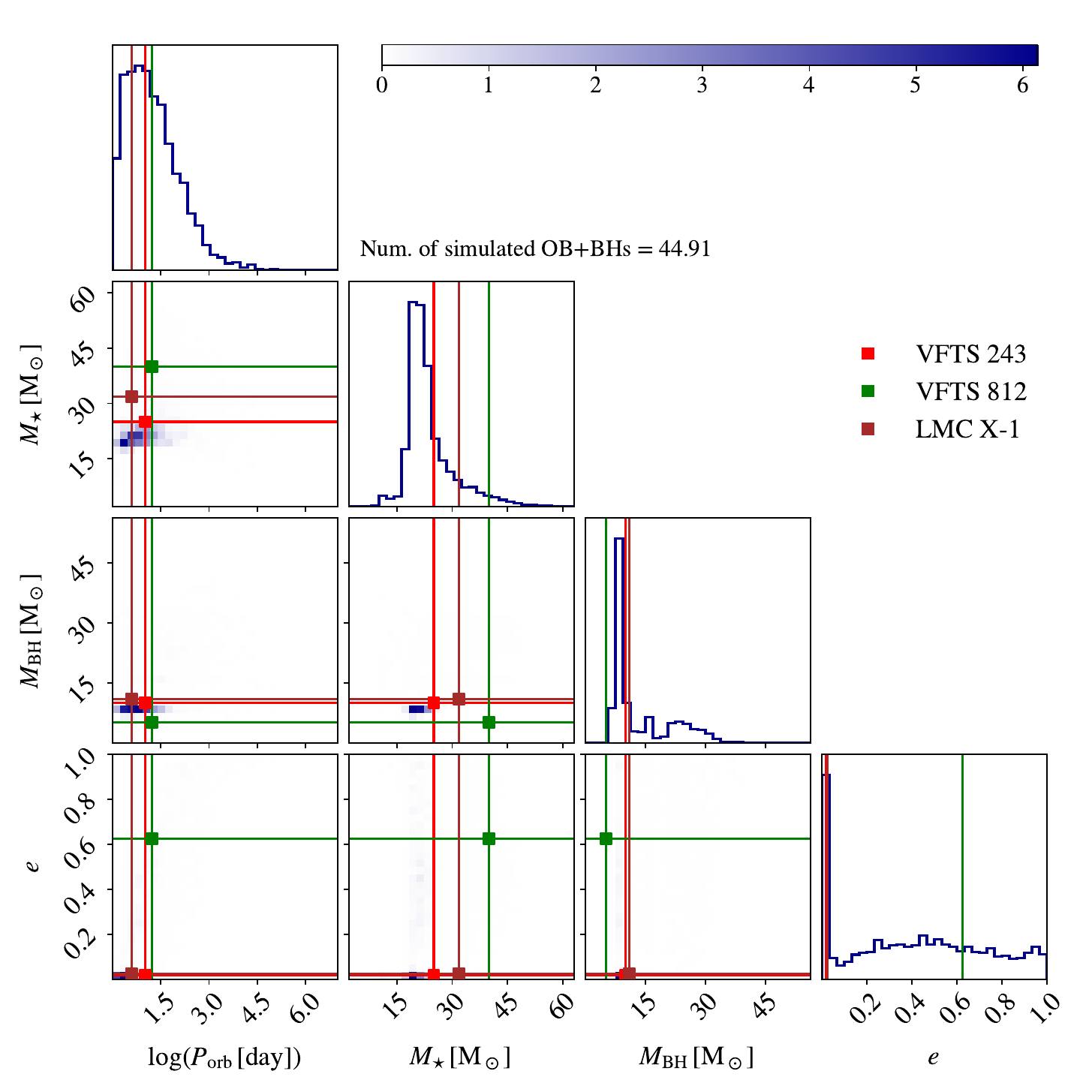}
\caption{Observable LMC population of the highest-likelihood model. Plot conventions follow Figure~\ref{fig:count-lmc}. The expected number of observable systems is $44.91$.}
\label{fig:without-lmc}
\end{figure*}

\begin{figure*}[!htbp]
\centering
\includegraphics[width=0.91\textwidth,height=0.82\textheight,keepaspectratio]{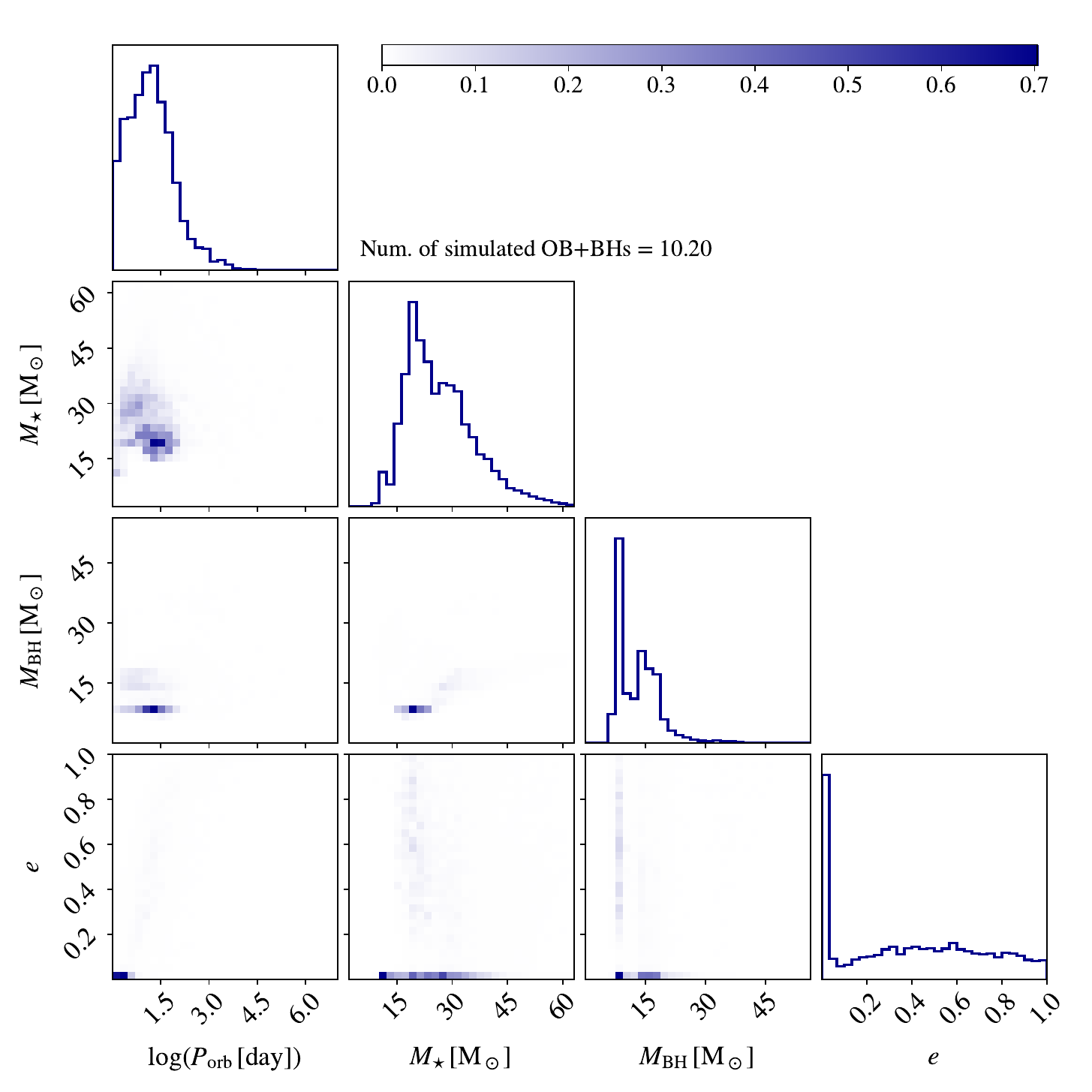}
\caption{Observable SMC population of the highest-likelihood model. Plot conventions follow Figure~\ref{fig:count-smc}. The expected number of observable systems is $10.20$.}
\label{fig:without-smc}
\end{figure*}

Figures~\ref{fig:without-mw},~\ref{fig:without-lmc} and~\ref{fig:without-smc} show the observable MW, LMC and SMC populations of the highest-likelihood model, which adopts \citetalias{Moe_DiStefano2017} initial conditions, $f_{\rm MT}=0.6$, isotropic re-emission, elimination of the surplus accretor angular momentum, $\alpha_{\rm CE}=10^{-20}$, and DM25 natal kicks. These distributions are distinct from those of the overall best-fitting model in Figures~\ref{fig:count-mw},~\ref{fig:count-lmc} and~\ref{fig:count-smc}. The model passes all five individual consistency tests, but its predicted 30~Doradus count of approximately nine exceeds the number-count constraint of Equation~\eqref{eq:count-cut}. Its MW distributions broadly resemble those of the overall best-fitting model, despite the different initial population and angular-momentum treatment, illustrating the degeneracy discussed in Section~\ref{subsec:discussion-am}.

\section{Additional synthetic analogues}
\label{app:tracks}

\begin{figure*}[!htbp]
\centering
\begin{minipage}{0.49\textwidth}
\includegraphics[width=\linewidth]{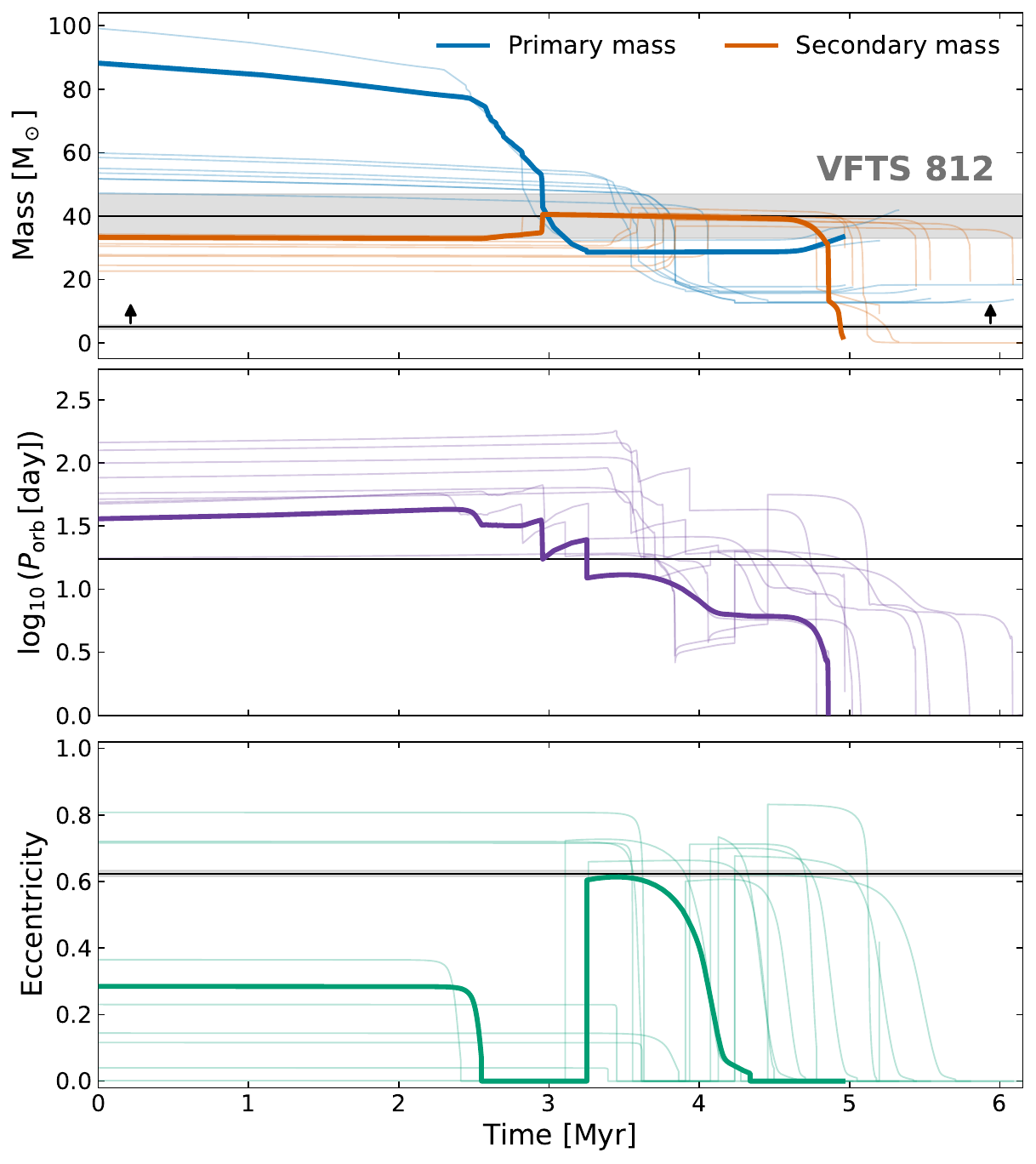}
\end{minipage}\hfill
\begin{minipage}{0.49\textwidth}
\includegraphics[width=\linewidth]{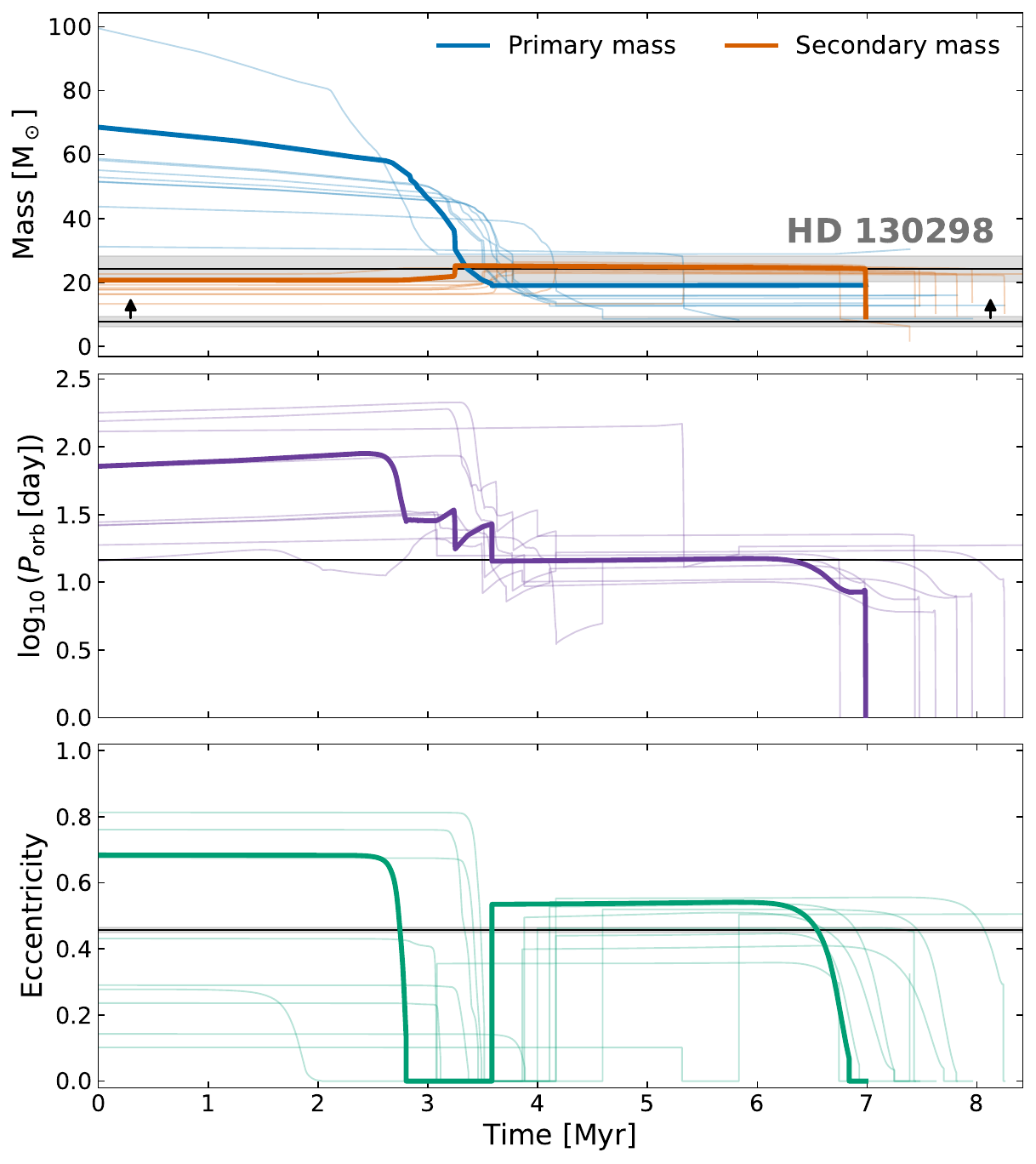}
\end{minipage}
\caption{Synthetic analogues of the eccentric candidates VFTS~812 (left) and HD~130298 (right) in the overall best-fitting model. Conventions follow Figure~\ref{fig:representative-tracks}. Arrows in the mass panels indicate the lower limits on the companion masses, which do not enter the analogue selection.}
\label{fig:tracks-eccentric}
\end{figure*}

\begin{figure}[!htbp]
\centering
\includegraphics[width=\columnwidth]{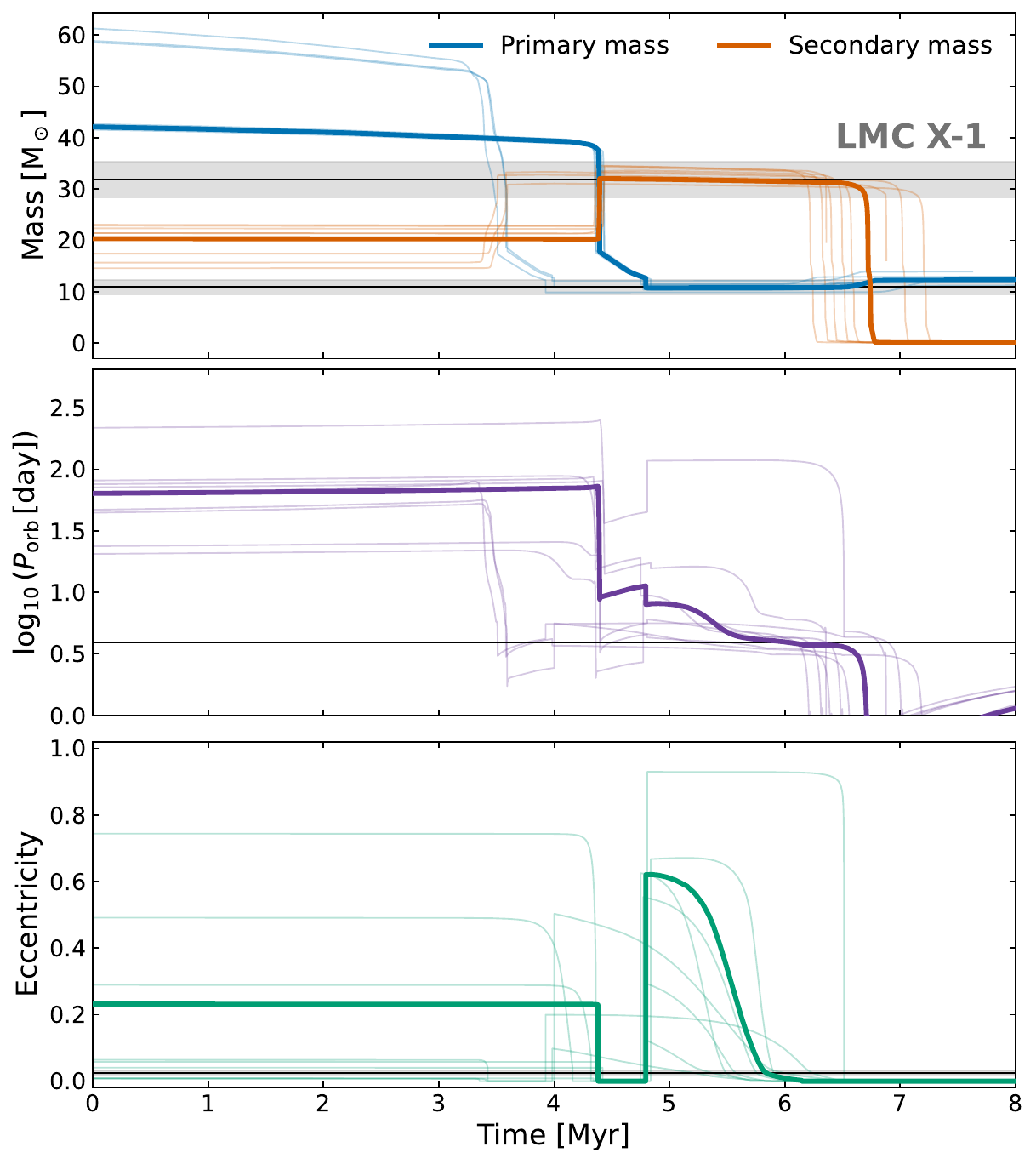}
\caption{Synthetic analogues of LMC~X-1 in the overall best-fitting model, with the same conventions as Figure~\ref{fig:representative-tracks}. All four tabulated properties enter the analogue selection.}
\label{fig:track-lmcx1}
\end{figure}

Figures~\ref{fig:tracks-eccentric} and \ref{fig:track-lmcx1} complement Figure~\ref{fig:representative-tracks} with the synthetic analogues of the remaining three observed systems in the overall best-fitting model. The analogues of the two candidates are selected with orbital period, OB-star mass, and eccentricity; the candidate companion-mass limits are displayed but do not enter the selection; analogues of LMC~X-1 are selected with all four properties. All closest analogues follow the pattern of Section~\ref{subsec:orbital-evolution}: stable first mass transfer that grows the secondary and contracts the orbit, followed by BH formation and post-collapse tidal evolution.

In the closest VFTS~812 analogue, a binary of about $88$ and $33\,\msun$ starts at $P_{\rm orb}\approx36$~d with $e\approx0.3$. Tides circularize the orbit at about $2.5$~Myr, as the primary expands, and winds remove about $40\%$ of the primary mass before a short episode of stable mass transfer at about $3$~Myr grows the secondary from about $33$ to $40\,\msun$ and contracts the orbit to about $17$~d. Winds from the stripped primary then widen the orbit to about $25$~d before it collapses, at about $3.25$~Myr, into a BH of about $29\,\msun$. The kick leaves $e\approx0.6$ at $P_{\rm orb}\approx12$~d, so the eccentricity and OB-star mass remain close to the observed values, at a somewhat shorter period, for about $0.6$~Myr. Tides then circularize the orbit within about $1$~Myr of collapse, shortening the period to about $6$~d, and a second mass-transfer episode, from the OB star onto the BH, ends the OB+BH phase shortly before $5$~Myr. The closest HD~130298 analogue follows a similar sequence. A binary of about $69$ and $21\,\msun$ starts at $P_{\rm orb}\approx72$~d with $e\approx0.7$; tides circularize the orbit at about $2.8$~Myr, shortening the period to about $30$~d, and after strong wind mass loss from the primary, stable mass transfer at about $3.2$~Myr grows the secondary from about $22$ to $25\,\msun$ and contracts the orbit from about $34$ to $18$~d. Collapse at about $3.6$~Myr leaves a BH of about $19\,\msun$ and $e\approx0.53$ at $P_{\rm orb}\approx14.5$~d, close to the observed values, for about $3$~Myr before the orbit circularizes at about $6.8$~Myr. In both analogues the BH mass is well above the observational lower limit, which does not enter the selection. In the closest LMC~X-1 analogue, the orbit contracts from about $60$ to $9$~d during the first transfer, acquires $e\approx0.6$ at collapse, and circularizes within about $1$~Myr at $P_{\rm orb}\approx4$~d, close to the observed period. These sequences should be interpreted together with the limitations in Section~\ref{subsec:caveats}.

\section{BH-companion fraction in the MW and the SMC}
\label{app:companion-fraction}

\begin{figure*}[!htbp]
\centering
\begin{minipage}{0.49\textwidth}
\centering
\includegraphics[width=\linewidth]{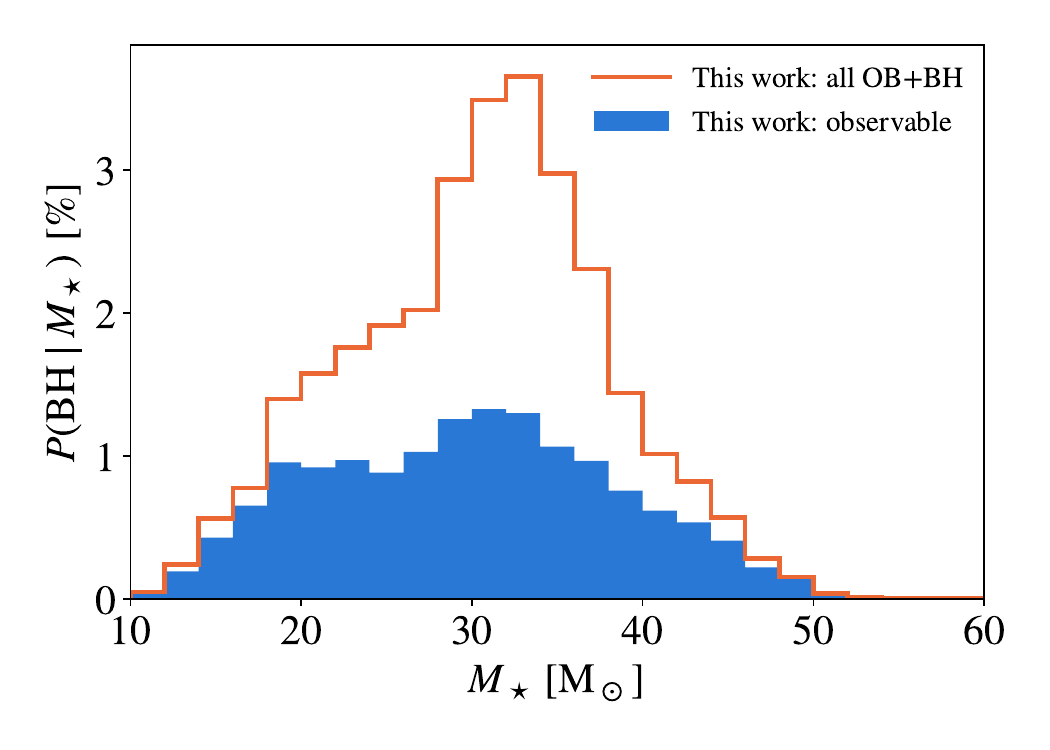}
\end{minipage}\hfill
\begin{minipage}{0.49\textwidth}
\centering
\includegraphics[width=\linewidth]{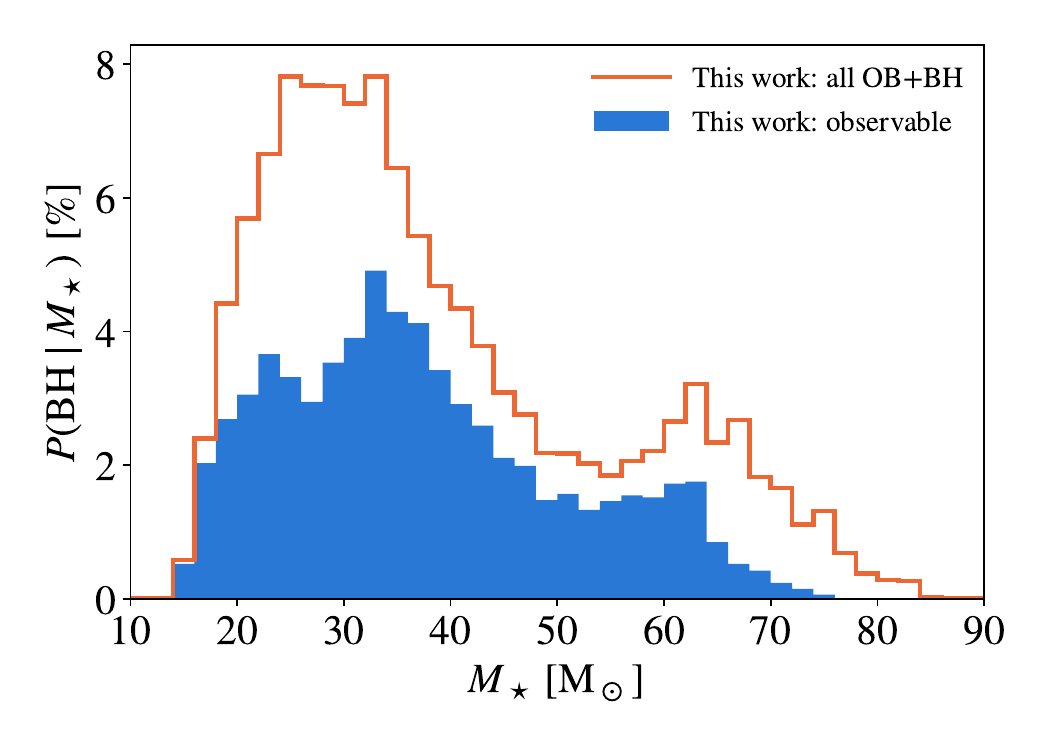}
\end{minipage}
\caption{As Figure~\ref{fig:companion-fraction} but for the MW (left) and SMC (right) populations of the overall best-fitting model. The orange lines include all OB+BH binaries, and the blue histograms only the observable ones. The prediction of \citet{Langer2020} refers to the LMC and is therefore not shown.}
\label{fig:companion-fraction-mw-smc}
\end{figure*}

Figure~\ref{fig:companion-fraction-mw-smc} shows the equivalent of Figure~\ref{fig:companion-fraction} for the MW and SMC populations of the overall best-fitting model.

In the MW, the fraction for all OB+BH binaries is below $0.6\%$ for $M_\star\lesssim16\,\msun$, rises to $1.4$--$2.0\%$ between $18$ and $28\,\msun$, peaks at about $3.7\%$ at $32$--$34\,\msun$, and falls below $1\%$ above about $42\,\msun$. It is therefore lower than in the LMC above about $18\,\msun$, with a narrower peak at higher OB-star masses, although it is slightly larger below $16\,\msun$. The observable fraction is about $0.9$--$1.0\%$ between $18$ and $28\,\msun$ and peaks at about $1.3\%$ at $28$--$34\,\msun$. Between $20$ and $50\,\msun$, the selection cuts retain about $35$--$90\%$ of the OB+BH binaries, compared with $20$--$55\%$ in the LMC, consistent with the heavier BHs of the MW population (Section~\ref{subsec:with-count}), which make the mass-ratio cut less restrictive.

In the SMC, the fraction for all OB+BH binaries rises steeply between $14$ and $20\,\msun$, stays at $7.4$--$7.8\%$ between $24$ and $34\,\msun$, and exceeds $3\%$ throughout $18$--$46\,\msun$. It does not decline monotonically at higher masses: after a minimum of $1.8\%$ at $54$--$56\,\msun$, it rises to a secondary maximum of $3.2\%$ at $62$--$64\,\msun$, falls below $1\%$ above $76\,\msun$, and vanishes above $86\,\msun$, the upper end of the predicted distribution. The observable fraction peaks at $4.9\%$ at $32$--$34\,\msun$. Between $20$ and $50\,\msun$ it retains $38$--$76\%$ of the intrinsic fraction, but this share falls to at most $36\%$ above $64\,\msun$ and $14\%$ above $70\,\msun$, and no observable system has $M_\star>76\,\msun$. Both selection cuts that involve the companion become more restrictive at high OB-star masses: $q_{\star}>1/3$ requires $M_{\rm BH}>21$--$25\,\msun$ for $M_\star=64$--$76\,\msun$, and at fixed period and BH mass, $K_{\star}$ decreases as $(M_\star+M_{\rm BH})^{-2/3}$ (see Equation~\ref{eq:radial-velocity}).

Together with Figure~\ref{fig:companion-fraction}, the three environments show that the fraction of OB stars with a BH companion increases toward lower metallicity: its peak rises from about $3.7\%$ in the MW to $6.8\%$ in the LMC and $7.8\%$ in the SMC, and the range of OB-star masses with fractions above $3\%$ widens from $30$--$34\,\msun$ to $20$--$44\,\msun$ and $18$--$46\,\msun$. This trend is consistent with the weaker wind-driven widening of the orbits at lower metallicity (see Section~\ref{subsec:orbital-evolution}), which leaves more compact pre-collapse binaries that survive BH formation more easily, although differences in stellar structure and star-formation history also contribute.

\section{Intrinsic OB+BH populations}
\label{app:intrinsic}

\begin{figure*}[!htbp]
\centering
\includegraphics[width=0.91\textwidth,height=0.82\textheight,keepaspectratio]{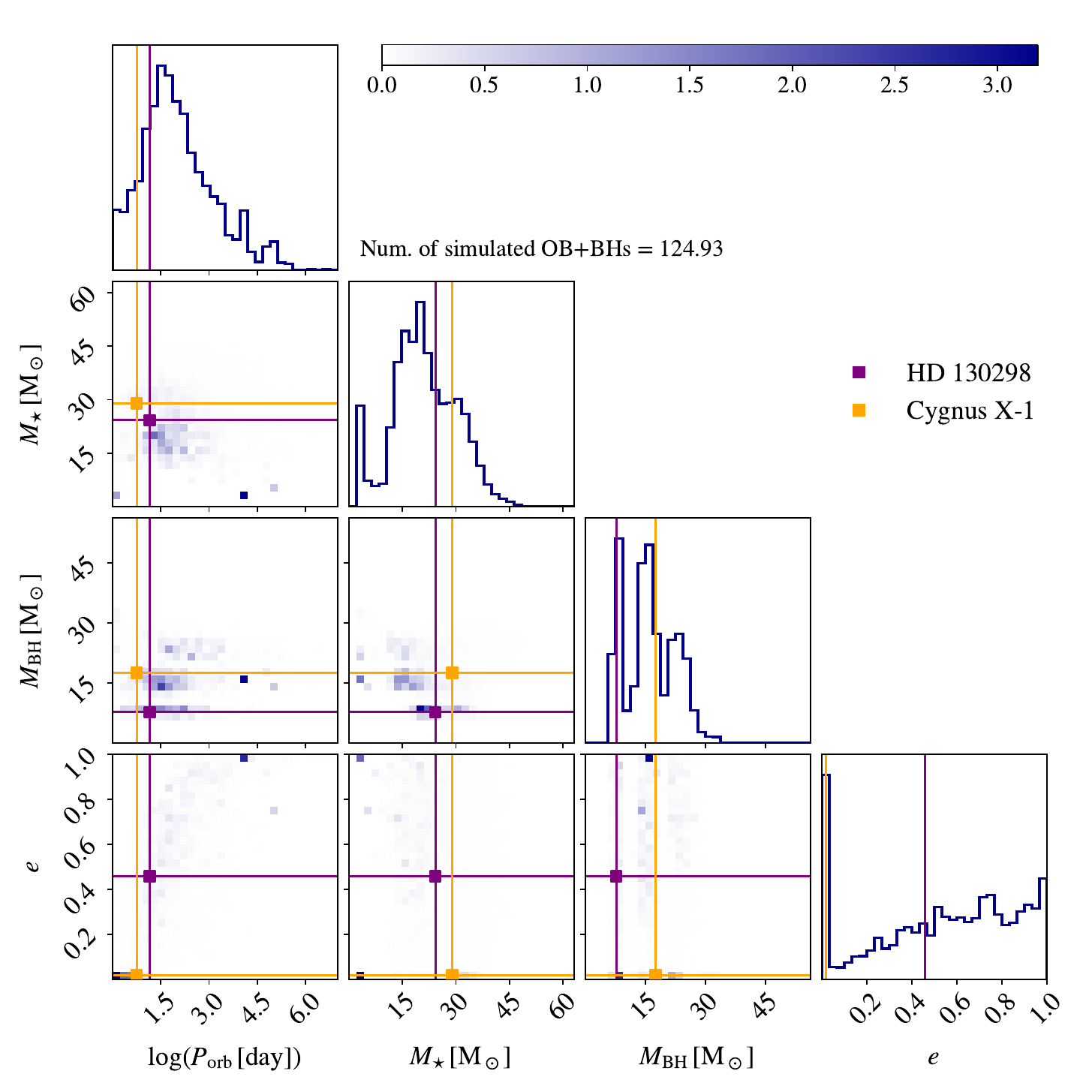}
\caption{Intrinsic MW population of the overall best-fitting model: all OB+BH binaries with $M_\star\geq2\,\msun$, before the cuts of Equation~\eqref{eq:selection}. Plot conventions follow Figure~\ref{fig:count-mw}. The expected number of systems is $124.93$.}
\label{fig:intrinsic-mw}
\end{figure*}

\begin{figure*}[!htbp]
\centering
\includegraphics[width=0.91\textwidth,height=0.82\textheight,keepaspectratio]{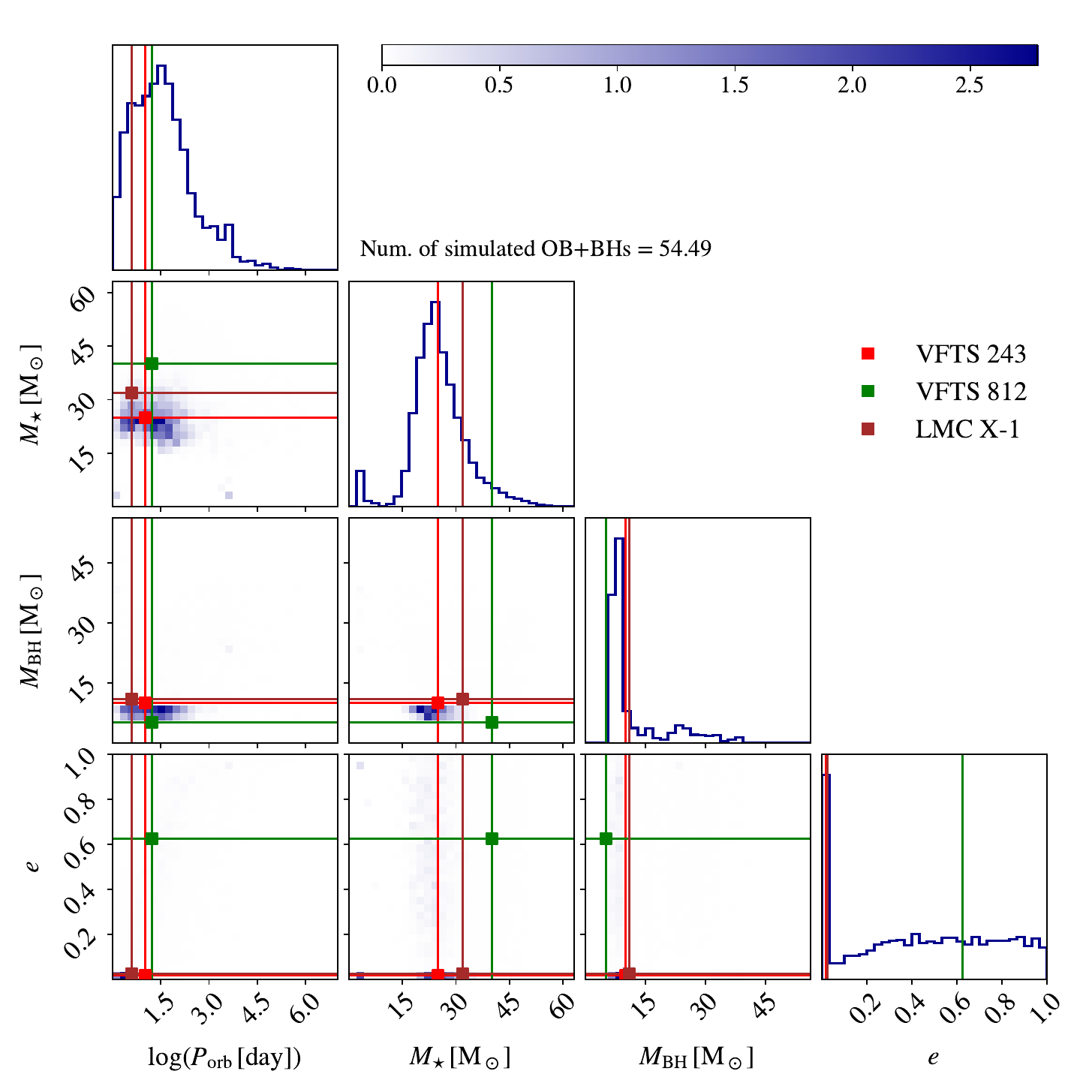}
\caption{As Figure~\ref{fig:intrinsic-mw}, for the LMC. The expected number of systems is $54.49$.}
\label{fig:intrinsic-lmc}
\end{figure*}

\begin{figure*}[!htbp]
\centering
\includegraphics[width=0.91\textwidth,height=0.82\textheight,keepaspectratio]{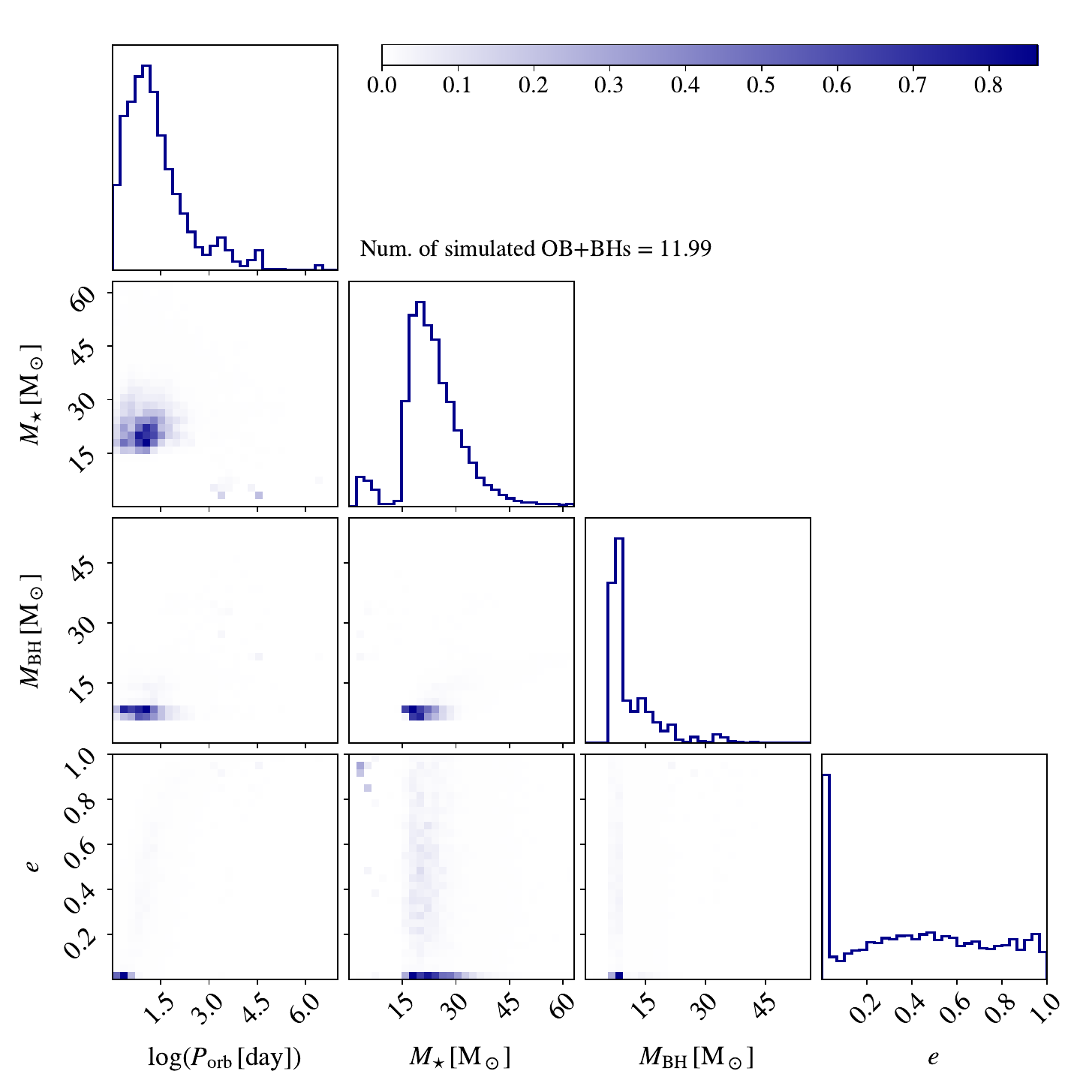}
\caption{As Figure~\ref{fig:intrinsic-mw}, for the SMC; no observed systems are shown. The expected number of systems is $11.99$.}
\label{fig:intrinsic-smc}
\end{figure*}

The observable populations in Figures~\ref{fig:count-mw}, \ref{fig:count-lmc}, and \ref{fig:count-smc} include the cuts of Equation~\eqref{eq:selection}, which approximate the selection of the spectroscopic searches that found the adopted systems. Surveys with a different sensitivity, such as BLOeM \citep{Shenar2024}, require the population before these cuts, to which their own selection can be applied. Figures~\ref{fig:intrinsic-mw}--\ref{fig:intrinsic-smc} show these intrinsic populations for the overall best-fitting model.

The intrinsic populations require one further restriction. In some synthetic binaries, stable mass transfer from the main-sequence companion onto the BH, or onto a neutron star that later collapses into a BH, continues until the companion has lost almost all its mass, while \sevn still classifies it as a main-sequence star with effective temperature above $10^4$~K. These remnants carry most of the population weight: $73\%$, $87\%$, and $92\%$ of the MW, LMC, and SMC systems defined in Section~\ref{subsubsec:selection} have $M_\star<2\,\msun$, with $M_\star\approx0.01$--$0.08\,\msun$ in the LMC (5th to 95th percentile). They are not OB stars: a main-sequence star needs about $2\,\msun$ or more to reach $T_{\rm eff}=10^4$~K, and objects below about $0.08\,\msun$ cannot sustain hydrogen burning. We therefore restrict the intrinsic populations to $M_\star\geq2\,\msun$, the minimum initial secondary mass of our simulations (see Section~\ref{subsubsec:initial-conditions}). None of the excluded systems passes the cuts of Equation~\eqref{eq:selection}, so the observable populations are unaffected.

With this restriction, the intrinsic populations contain $124.93$, $54.49$, and $11.99$ systems in the MW, LMC, and SMC, of which $54\%$, $34\%$, and $54\%$ pass the cuts of Equation~\eqref{eq:selection}. The cuts act mainly on the orbital period and the BH mass. The velocity cut removes most wide binaries: systems with $P_{\rm orb}>100$~d make up $45\%$, $28\%$, and $19\%$ of the intrinsic populations but $31\%$, $18\%$, and $10\%$ of the observable ones, and about one fifth of the intrinsic MW systems have $P_{\rm orb}>10^3$~d. The median period therefore decreases from $73$, $29$, and $14$~d to $43$, $20$, and $10$~d. Both the velocity and the mass-ratio cut also favor more massive BHs: BHs below $10\,\msun$ make up $24\%$, $70\%$, and $63\%$ of the intrinsic systems but $9\%$, $53\%$, and $56\%$ of the observable ones. The mass cut removes the $9\%$, $3\%$, and $5\%$ of systems with $2\leq M_\star/\msun<10$. In contrast, the eccentricity distribution is almost unchanged: nearly circular systems, with $e<0.03$, make up $12$--$17\%$ of the intrinsic populations and $9$--$19\%$ of the observable ones, and systems with $e>0.4$ make up $54$--$69\%$ and $50$--$70\%$, respectively. The dominance of eccentric systems is therefore a property of the model populations rather than a consequence of the adopted cuts. A survey able to detect smaller semi-amplitudes and to identify companions at lower mass ratios would mainly add wider binaries and lighter BHs, without changing the balance between circular and eccentric systems.

\end{document}